\documentclass{article}
\usepackage[nonatbib, singleblind, preprint]{arxiv} %
\usepackage{blindtext}
\usepackage{tikz}
\usetikzlibrary{positioning}
\usepackage{soul}
\usepackage{xcolor}
\usepackage{mathtools}
\usepackage{tabularx}
\usepackage{siunitx}
\usepackage{subcaption}
\usepackage{bm}
\usepackage{algorithm}
\usepackage{algpseudocode}
\usepackage{upgreek}
\usepackage[square,sort,comma,authoryear,round]{natbib}
\usepackage{multirow}
\usepackage{makecell}
\usepackage{graphicx}
\usepackage{amssymb}
\usepackage{amsthm}
\usepackage{amsmath}
\usepackage{longtable}
\usepackage{booktabs}
\usepackage[utf8]{inputenc}
\usepackage{varioref}
\usepackage{pdflscape}
\usepackage[T1]{fontenc}
\usepackage{enumitem}
\usepackage{tcolorbox}
\usepackage{adjustbox}
\usepackage{pbox}
\usepackage{appendix}
\usepackage{url}
\usepackage{arydshln} 
\usepackage{placeins} 
\usepackage{array}
\usepackage{threeparttable}
\usepackage{circuitikz}
\usepackage{tikz}
\usetikzlibrary{positioning, fit, arrows.meta, backgrounds}
\usepackage{xltabular}   
\usepackage{caption}
\usepackage{hyperref}
\usepackage{cleveref}

\newcolumntype{L}{>{\raggedright\arraybackslash}X}
\newcommand{\chg}[1]{\textcolor{black}{#1}}
\algnewcommand{\LineComment}[1]{\Statex \hspace{\algorithmicindent}\(\triangleright\) \textit{#1}}

\newcolumntype{L}{>{\raggedright\arraybackslash}X}

\graphicspath{{images/}}

\providecommand{\keywords}[1]
{
  \small	
  \textbf{\textit{Keywords---}} #1
}

\makeatletter
\newcommand{\printfnsymbol}[1]{%
  \textsuperscript{\@fnsymbol{#1}}%
}
\makeatother

\newif\ifshowtodos
\showtodostrue
\ifshowtodos
  \newcommand{\TODO}[1]{{\color{red}\textbf{[TODO:} #1\textbf{]}}}
  \newcommand{\NOTE}[1]{{\color{blue}\textbf{[Note:} #1\textbf{]}}}
\else
  \newcommand{\TODO}[1]{}
  \newcommand{\NOTE}[1]{}
\fi
\urldef{\reliefurl}\url{https://reliefweb.int/disasters?advanced-search=%28TY4611%29_%28DA20260101-20261024%29&page=0}

\ifshowtodos
  
\else
  
\fi

\usepackage{etoolbox}
\makeatletter
\patchcmd{\@maketitle}
  {\begin{tabular}[t]{c}\bf\rule{\z@}{24\p@}\@author\end{tabular}}
  {\makebox[\textwidth][c]{\parbox[t]{\dimexpr\textwidth+4cm}{\centering
     \begin{tabular}[t]{c}\bf\rule{\z@}{24\p@}\@author\end{tabular}}}}
  {}{\PackageWarning{arxiv-patch}{Author patch failed}}
\makeatother

\title{
Ambulance Dispatching Under Urban Flooding: An integrated simulation framework and MIP-Inspired Sequential Heuristic
}

\author{%
  Yunxuan Li\\
  Technical University of Denmark\\
  Denmark\\
  \texttt{s232900@student.dtu.dk}
  \And
  Miguel Costa\thanks{Corresponding author.}\\
  Department of Technology, Management and Economics\\
  Technical University of Denmark\\
  Denmark\\
  \texttt{migcos@dtu.dk}
  \And
  Serio Agriesti\\
  Department of Civil Engineering and Management\\
  University of Twente\\
  The Netherlands\\
  \texttt{serio.agriesti@utwente.nl}
  \And
  Francisco C. Pereira\\
  Department of Technology, Management and Economics\\
  Technical University of Denmark\\
  Denmark\\
  \texttt{camara@dtu.dk}
}

\begin{document}

\maketitle
\begin{abstract}
Urban flooding severely disrupts road networks, undermining the operational assumptions on which emergency medical service (EMS) dispatching is built. As longer response times reduce patient survival, these disruptions carry wide societal implications. While robust dispatching has been widely studied, the impact of flooding has received far less attention, as it can only be assessed with tools that jointly model flood propagation and the routing constraints it creates. In this paper, we extend an integrated flood-transport simulator with time-dependent flood dynamics and a MIP-inspired sequential dispatching heuristic, and apply it to Copenhagen (Denmark). Rainfall is fed into a flooding model that produces delays and closures across the city. Each incoming emergency request is  then framed as a three-stage time-minimization problem enforcing vehicle availability while flood-induced travel times are considered and unfeasible routes discarded. 
At current demand levels, the share of calls reached within 15 minutes drops from 100\% without rain to 96.3\% over the day for a 1000-year event, and to 91.8\% during peak flooding, when up to 7.3\% of calls are cut off from the network. Under a surge in emergency calls, secondary closures caused by abandoned vehicles can amplify these impacts to the point of service breakdown. Climate adaptation measures mitigate service degradation. For example, for a 100-year event under increased demand levels, pervious concrete raises the share of calls reached within 15 minutes from 88.8\% to 93.5\%. Our framework reveals structural network vulnerabilities that dispatching algorithms cannot resolve alone, and supports the evaluation of adaptation strategies with emergency services in mind.
\end{abstract}


\section{Introduction}
Due to the climate crisis, urban flooding has become one of the most disruptive natural hazards for cities and, specifically, the transportation network \citep{miller2017impacts}. The phenomenon is not limited to a specific country or region, but is instead widespread. Up to 27\% of road and rail networks globally is exposed to at least one climate hazard, with 7.5\% being potentially vulnerable to extreme flooding events \citep{koks2019global}. In 2026 alone, multiple extreme weather events have caused billions in damage from Nepal to Georgia, Thailand and Kenya, to name a few\footnote{\reliefurl.}. Extreme events are not the only source of disruption, as more common and less intense events can disrupt the normal functioning of a city, with shallow flood water levels reducing traffic speeds \citep{pregnolato2017impact}. As water levels increase, these can constrain road capacity \citep{watson2022systematic} and create ``basin'' road links, making them untraversable \citep{pregnolato2017impact}. As a whole, this can result in travel delays and trip cancellations \cite{yin2016shangai}, or cutting specific urban areas or neighborhoods from the rest of the network, making destinations and populations unreachable. 

For emergency medical services (EMS) this poses a significant challenge with severe consequences, as increased ambulance response time is negatively associated with patient survival \citep{pell2001effect}. Flood-induced reductions in road accessibility undermine conventional dispatch assumptions of stable, static travel conditions \citep{he2022mobility, salvo2025enhancing}, thus contributing to higher mortality rates during flooding events. While most existing work on ambulance dispatch operates under static or quasi-static network assumptions \citep{Becker2023DynamicRelocation}, few works have tackled the problem of emergency response dispatching under flood-related disrupted conditions. \citet{liang2025emsflooding}, for example, provides an adapted shortest path algorithm for dynamic dispatching of fire fighting units. It adopts the lowest recorded speeds during rainfall and congestion-aware routing, as fire fighter vehicles do not enjoy the same freedom of maneuver as EMS. \citet{yan2020rl} designs an SVM solution to predict the spatial distribution of requests during a hurricane and then applies reinforcement learning to dispatch rescue teams. The authors then formulated an optimization problem to include road segment passability, defined as a function of the traffic flow rates during an extreme event. In \citep{yi2026pois}, a rainstorm-flood model is used to design flooding scenarios from rain maps, using the Chicago hyetograph method. Water depth is then used as a binary function to map accessible and inaccessible roads, leaving intermediate effects (e.g., increased travel times) unexplored. In \citep{tsang2020calgary}, predicted and historic flood events are translated in water depth through elevation mapping and drainage values. These are then used to calculate driving speeds as a quadratic function of the water depth. Finally, areas that become unreachable due to flooding are identified in a case study of Calgary. An MILP algorithm is developed in \cite{wang2023dl} and combined with deep reinforcement learning to allocate resources under storm surge inundations, but no mitigation or adaptation actions are simulated. Finally, \cite{adrang2020optimization} formulate a bi-objective MILP that minimizes both response time and cost, it does so by solving multiple randomly generated scenarios representing natural disasters.

Together, these studies measure flood impacts on the road network as exogenous and make use of pre-computed inputs (binary closures, fixed speed reductions, or randomly generated disruption scenarios) rather than as a result of flood simulations to model how rainfall distributes across the network, recovery functions to frame how delays are reabsorbed with time, and routing algorithms to predict how EMS vehicles will travel the flooded network.  
This is, for the most part, because of the challenging nature of integrating highly detailed information about water height evolution at the road level and performing a comprehensive transport response simulation during rainfall events. For example, while \citet{GLENIS2018272} design CityCAT for detailed continuous flood evolution, they do not explore its integration with transport or other urban systems. \citet{pregnolato2016assessing} uses CityCAT to measure floods' impacts at the road level, measuring traffic flows and possible delays, but focus only on main roads, leaving the vast majority of the road network unexplored. Other works embedded flood scenarios in traffic models to capture congestion spill-over beyond the inundated area \citep{kasmalkar2020floods, dong2020integrated, costa2024maat, costa2026artificial}, but, again, either focus on a subset of existing roads or on discrete scenario assessments. As a whole, this entails that integrated frameworks of flood propagation and traffic modeling is rare and seldom used to test EMS dispatching algorithms. On the other hand, effects of possible interventions on the network state itself remain underexplored, with only \citet{pregnolato2016assessing, costa2026artificial} exploring possible adaptation actions for minimizing floods' impacts on transportation systems. An integrated simulation framework such as the one presented in this paper allows one to assess the effects of different strategic actions on EMS dispatching. These actions are commonly adopted preventive and mitigating measures such as adding water accumulation points across the network (e.g. bioretention planters, soakaways, storage tanks \citep{cuaran2015design, stovinRetrofitSuDSCost2007}) or modifying the road pavement to allow for a faster water discharge (e.g. porous asphalt, pervious concrete, permeable or grid pavers \citep{permeable2015permeable}). To the authors' knowledge, no integrated simulation framework has been developed and employed to assess the impact of these measures on EMS vehicles dispatching in flooding scenarios. 

In this work, we focus on presenting an integrated simulation framework that couples flood propagation and EMS dispatching. We model the former by adapting the integrated pluvial flooding and traffic simulator from  \citet{costa2024maat, costa2026artificial} to allow continuous rainfall dynamics that affect water levels over time. For the latter, we design a MIP-inspired sequential heuristic that couples network-level flood disruption with EMS vehicle availability and service constraints. We then couple these two components to assess the effects of long-term strategic choices (i.e. climate adaptation solutions) on the service time of the emergency service. The main contributions of this work are as follows: 
\begin{itemize}
    \item  An integrated simulation framework coupling pluvial flooding propagation and EMS dispatching;
    \item A sequential EMS heuristic to assign emergency vehicles to emerging requests while accounting for network-level water depth and disrupted travel times;
    \item Application of our framework to a case study in Copenhagen, Denmark, enabling a spatial analysis of flood-derived impacts, determining system capacity threshold, and identifying overtime and dispatching failures to under-served areas;
    \item Assessment of the impacts of adaptation scenarios (i.e. preventive and mitigating actions) on EMS dispatch and system-wide performance. 
\end{itemize}

We structure the article as follows. After this introductory and background section, we present our methodology in Section~\ref{sec:methods}, including our Copenhagen case study. Results are then presented in Section~\ref{sec:results} and discussed in Section~\ref{sec:discussion}. Finally, Section~\ref{sec:conclusions} concludes the work and presents possible directions for future research.

\section{Methodology}
\label{sec:methods}

\begin{figure*}[htb]
    \centering
    \resizebox{0.98\linewidth}{!}{%
    \begin{tikzpicture}[
        node distance=0.9cm and 0.9cm,
        >={Stealth[length=2.5mm]},
        box/.style={draw, line width=0.75pt, minimum height=1.5cm, text width=3.2cm,
                    align=center, font=\small\bfseries},
        existing/.style={box, fill=gray!8},
        new/.style={box, fill=blue!12, line width=1.5pt},
        arr/.style={->, line width=0.75pt},
    ]

    \node[existing] (rain) {Rainfall Projection\\Model};
    \node[existing, right=of rain] (flood) {Flood Model};
    \node[existing, right=of flood] (transport) {Transport Simulation};

    \node[new, right=1.8cm of transport] (ems) {EMS Dispatch};

    \draw[arr] (rain) -- (flood);
    \draw[arr] (flood) -- (transport);
    \draw[arr] (transport) -- (ems);

    \begin{scope}[on background layer]
        \node[draw, line width=1.5pt, rounded corners=2pt, inner sep=10pt,
              fit=(rain)(flood)(transport)] (env) {};
    \end{scope}
    \node[anchor=south west, font=\small] (envlbl) at (env.north west)
        {\textbf{MAAT Environment} \citep{costa2026artificial}};

    \begin{scope}[on background layer]
        \node[draw, line width=2.25pt, inner sep=10pt,
              fit=(env)(envlbl)(ems)] (fw) {};
    \end{scope}
    \node[anchor=south east, font=\small\bfseries] at (fw.north east) {Proposed Framework};

    \node[existing, minimum height=0.4cm, text width=0.5cm, anchor=north west] (l1)
        at ([yshift=-0.4cm]fw.south west) {};
    \node[right=0.1cm of l1, font=\small] (t1) {Original MAAT module};
    \node[new, minimum height=0.4cm, text width=0.5cm, right=0.6cm of t1] (l2) {};
    \node[right=0.1cm of l2, font=\small] {New component};

    \end{tikzpicture}
    }
    \caption{Overview of the proposed framework. We build on the environment component of MAAT's integrated assessment model \citep{costa2026artificial}, consisting of a rainfall projection model, a flood model, and a transport simulation model. We adapt how flood impacts are propagated from the flood model to the transport simulation so that road disruptions evolve over time with flood dynamics, and couple the environment with a new EMS dispatch component.}
    \label{fig:met_iam}
\end{figure*}
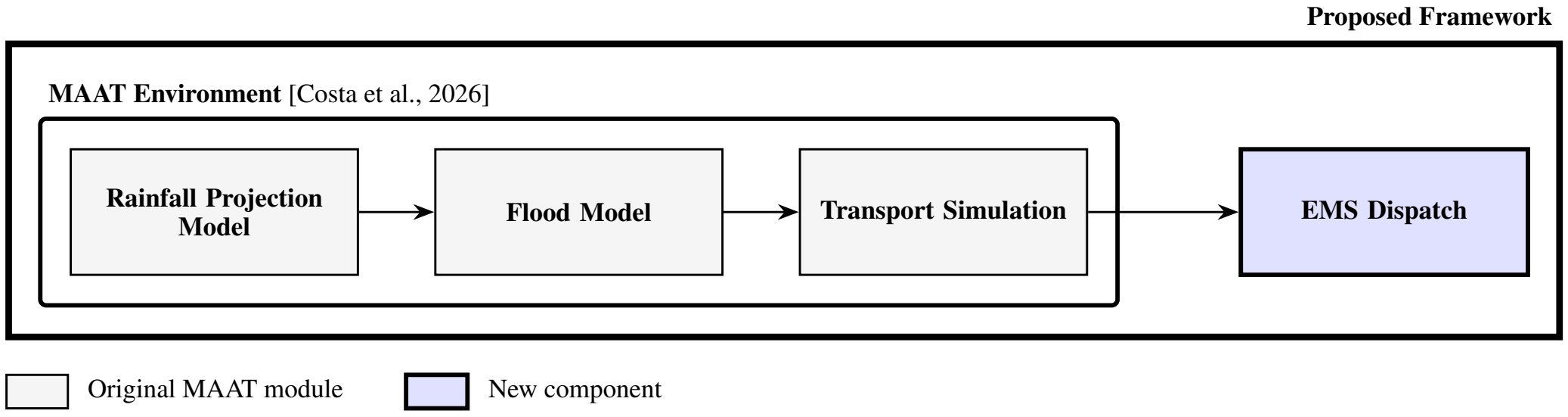

In this work, we adapted a previously developed integrated flood and transport simulator as the basis for our framework. \citet{costa2024maat, costa2026artificial}'s simulator (MAAT) is an integrated assessment model composed of multiple components to assess climate change adaptation measures over long-term scenarios. We used the main environment component of MAAT, which consists of three modules: a rainfall projection model, a flood model, and a transport simulation model. We then adapted how floods impact transportation systems to allow for flood-derived temporal dynamics and designed and incorporated a new EMS dispatch component within the overall framework, as shown in Figure~\ref{fig:met_iam}. We now detail each of these components and our Copenhagen case study.

\subsection{Rainfall and Flood Modeling}

We modeled pluvial (rainfall-derived) flooding with varying precipitation intensities corresponding to historical return periods \citep{dmi2023klimaatlas}. In addition to the selected rain events, we considered a baseline scenario without any precipitation, serving as a control scenario.

\begin{figure}[t]
    \begin{minipage}[b]{.5\textwidth}
        \centering
        \includegraphics[trim={0 0 5cm 8cm},clip, width=.99\textwidth]{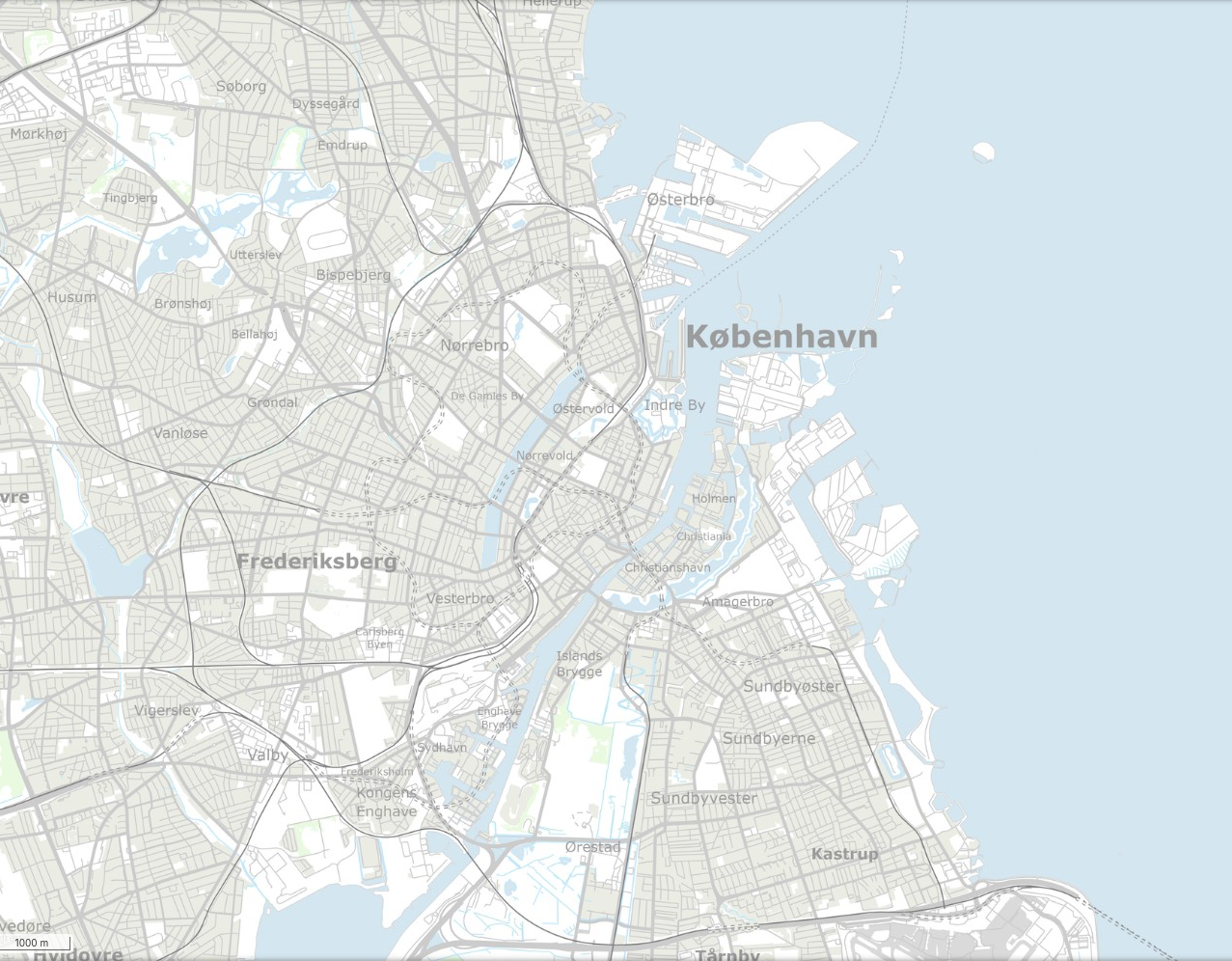} \\
        \small a) Precipitation: 0 mm \\
    \end{minipage} 
    \begin{minipage}[b]{.5\textwidth}
        \centering
        \includegraphics[trim={0 0 5cm 8cm},clip, width=.99\textwidth]{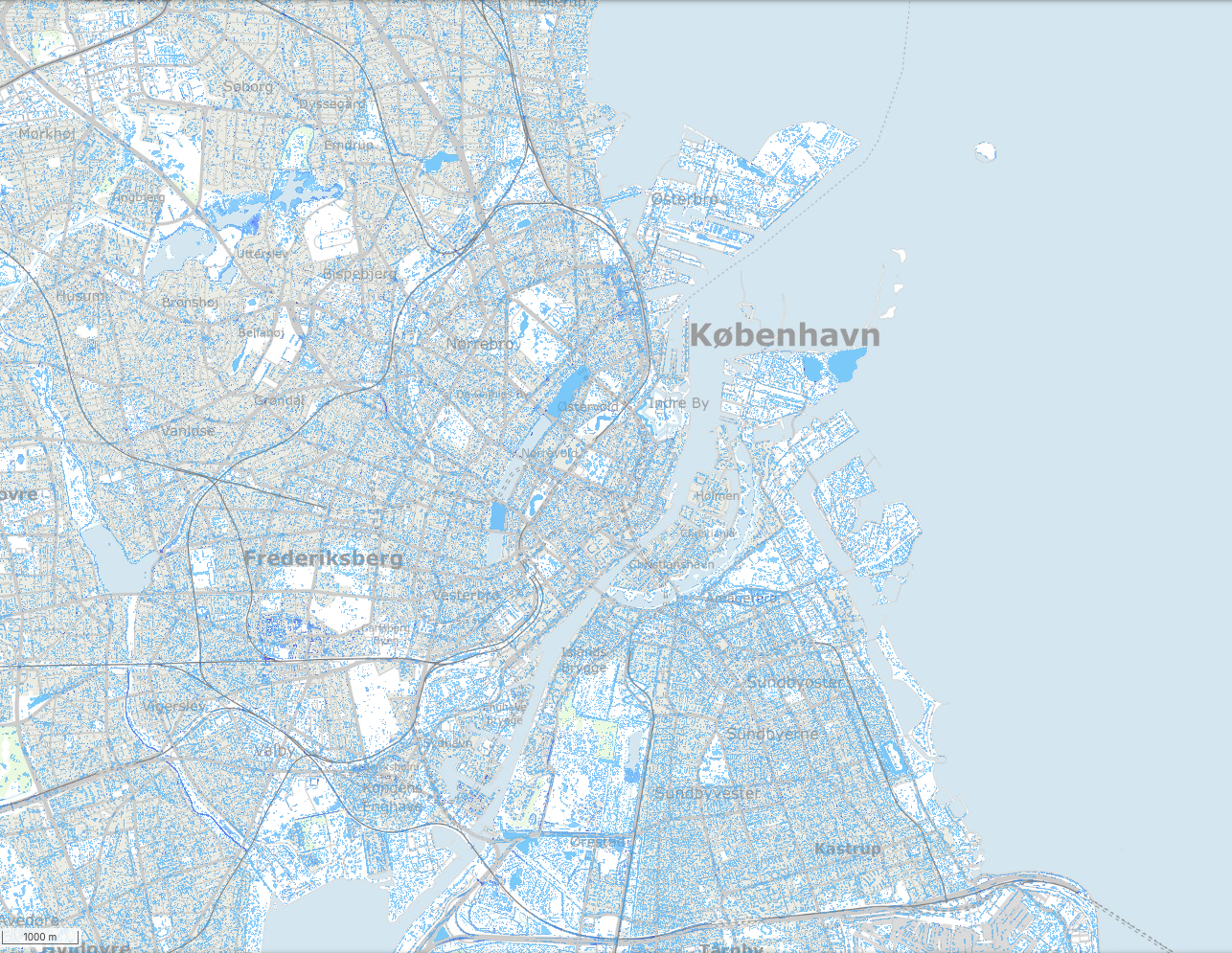} \\
        \small b) Precipitation: 20 mm \\
    \end{minipage} \\
    \begin{minipage}[b]{.5\textwidth}
        \centering
        \includegraphics[trim={0 0 5cm 8cm},clip, width=.99\textwidth]{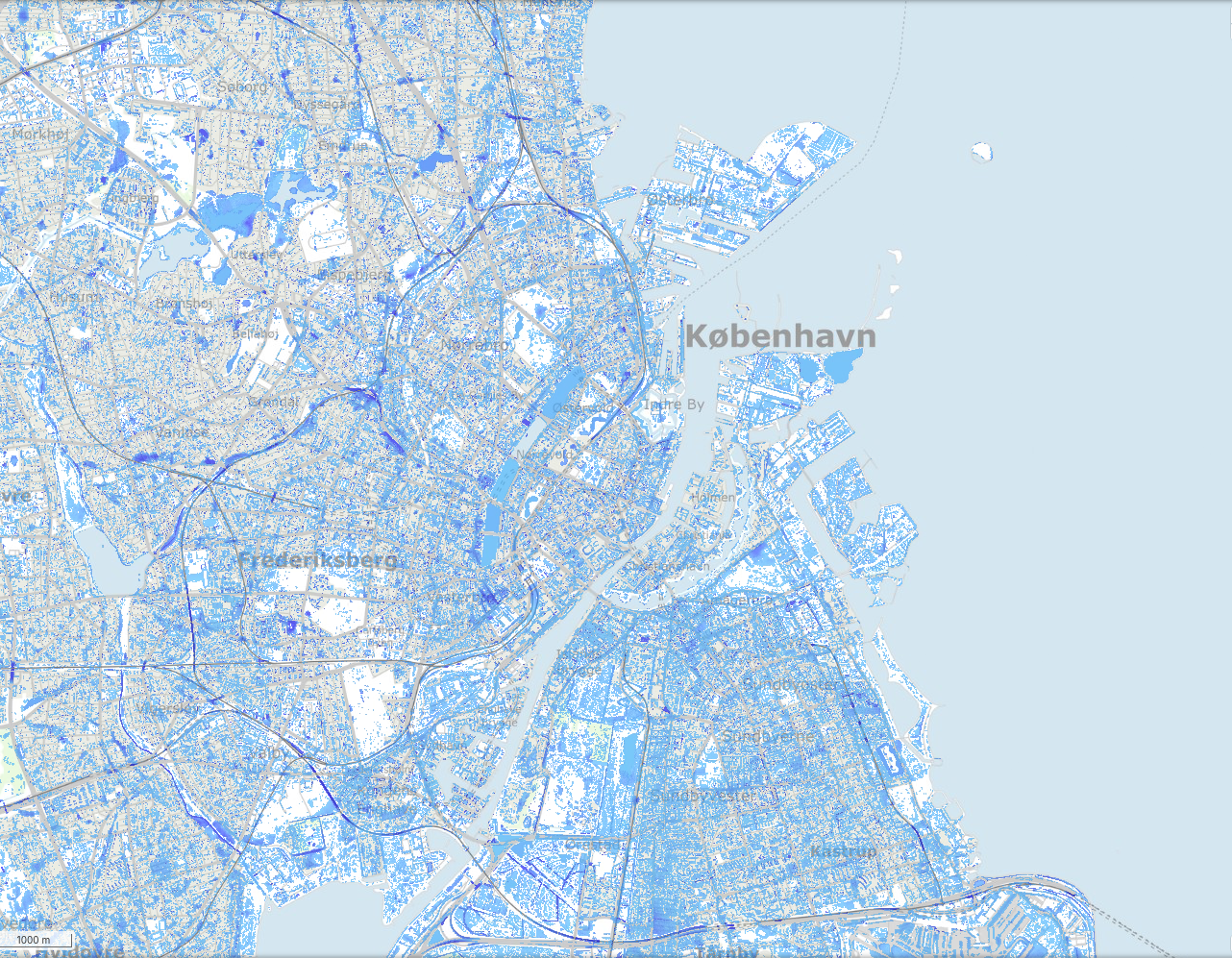} \\
        \small c) Precipitation: 60 mm \\
    \end{minipage} 
    \begin{minipage}[b]{.5\textwidth}
        \centering
        \includegraphics[trim={0 0 5cm 8cm},clip, width=.99\textwidth]{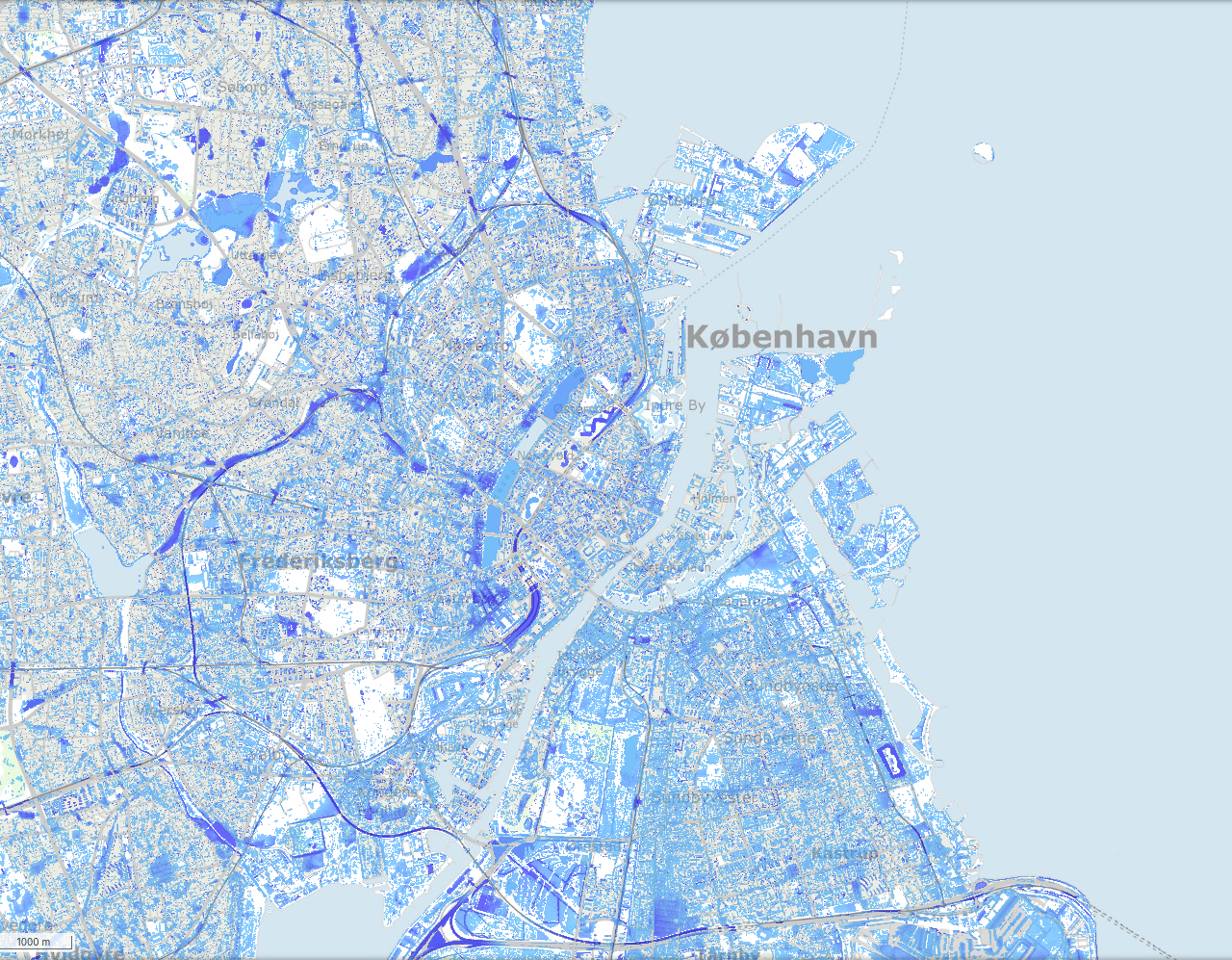} \\
        \small d) Precipitation: 100 mm \\
    \end{minipage}
    \caption{Simulated rain events and corresponding flash flood maps in Copenhagen, Denmark. Flood maps were generated and retrieved using SCALGO Live \citep{scalgo}.}
    \label{fig:scalgo_flood_maps}
\end{figure}

For a given rainfall event, we simulated pluvial flood events in Copenhagen using SCALGO Live \citep{scalgo}, a tool widely used by authorities and planners in Denmark for watershed delineation. SCALGO Live is a static, data-driven flood model for mapping rainwater flows. It is based on a digital elevation model (Danish National Elevation Model, Danmarks Højdemodel, \citet{danishelevationmodel}) with horizontal resolution of 0.4 meters. SCALGO Live assumes uniform rainfall and computes flow paths, accumulation, and ponding based on topography, buildings, and infiltration and sewer systems via heuristic functions \citep{scalgoRainfallRunoffModelFlood2023}. \autoref{fig:scalgo_flood_maps} shows three simulated rain events and the corresponding cumulative flood maps in Copenhagen. However, despite being widely used for planning purposes, SCALGO's flood maps are static and only map the standing water left by a rain event of a given depth once the runoff has been routed and water has settled, neglecting the temporal dynamics of flooding and recovery, which are central for time-critical services such as emergency medical response.

Previous studies on resilience-oriented recovery have represented the recovery of flooded or damaged road networks through prescribed restoration processes. For example, these have used a fixed restoration rate over a 24-hour target period \citep{serdar2023resilience}, or a S-shaped recovery curve across damaged infrastructure \citep{wu2023transportation}. Rather than prescribing a recovery curve, we derive the temporal evolution of flooding, including its recovery, from the set of SCALGO Live flood maps. Each rain event is represented by a 4-hour Chicago design storm \citep{keifer1957synthetic}, with the rainfall peak placed, as typically done, at 37.5\% of the storm duration and the total depth given by the return period of the event. During the storm, the flood state at time $t$ is represented by the flood map corresponding to the rainfall accumulated until $t$. Since each map already accounts for infiltration and sewer drainage during the event \citep{scalgoRainfallRunoffModelFlood2023}, no further losses are applied. After the rain stops (after the 4-hour duration), water stored on road surfaces is assumed to drain at a constant rate $D$, representing the recovering capacity of the sewer system and infiltration. We set $D = 8$\,mm/h, which approximately corresponds to the performance of Danish sewer systems, as these typically start to surcharge at rainfall depths of 30--35mm over 4 hours \citep{scalgoRainfallRunoffModelFlood2023}. 
Depending on the event, the road network fully recovers between approximately 2.5 and 12 hours after. We present additional details on the rainfall and flood modelling in \autoref{app:rainfall_flooding_details}.

\subsection{Transport Simulation}

To simulate normal traffic conditions, we began by retrieving the road network from  OpenStreetMap\footnote{OpenStreetMap, 2024: Available at: \url{https://www.openstreetmap.org/}} (OSM - pertaining to July 7$^{th}$, 2024) for the road transport network in Copenhagen using \textsc{osmnx} \citep{boeing2024modeling}. Data covering the Copenhagen and Frederiksberg municipalities was retrieved. The municipality of Frederiksberg is located as an enclave within the city of Copenhagen and thus we choose to include it in our analysis. OSM urban road network data has previously been explored and been found to be adequately represented \citep{barrington2017world}. Data retrieved is formulated as a directed graph $G = (N, E)$, where $N$ is the set of road intersections and critical locations (nodes), and $E$ is the set of directed road segments, which contains road-specific information, such as, speed limits, number of lanes, or type of surface. 

Next, we computed baseline travel times for each road segment (edges) based on its length and maximum allowed speed. For the baseline scenario (without rainfall and flood), travel speed is considered to be equal to the segment's speed limit, which depends on the road classification (e.g., 110 km/h for motorways, 50 km/h for urban roads, and 30 km/h for minor streets). To account for how water impacts travel, we then mapped the accumulated water in each road to reduced travel speeds, i.e., travel speed depends on the water level at each road. For this, we used the depth-disruption function from \citet{pregnolato2017impact}. In short, this function considers travel speed is maximum when water depth is at 0 meters. Then, travel speed decays as water depth increases until depth is 0.3 meters, height at which vehicles begin to stall, making the road untraversable. In the end, these reduced travel times are used to simulate how ambulances can move through Copenhagen.

\subsection{The EMS dispatching algorithm}
The adopted dispatching algorithm has been designed to allocate ambulances from a limited pool of vehicles to incoming requests. It relies on travel conditions evolving in discrete time steps and reflecting both the initial flooding conditions and their evolution in time. When a request is received, the dispatching algorithm produces a decision based on the current availability of vehicles, station capacity constraints, and vehicle travel times across available routes. In the following, we detail the implementation of the EMS dispatching algorithm.

\subsubsection{Preliminaries}
Before describing the dispatching algorithm, we describe the adopted notation. \autoref{tab:sets_indices} summarizes the used sets and indices. Next, \autoref{tab:parameters} reports the parameters that the EMS dispatching algorithm relies upon to assign vehicles to requests.

{\small
\begin{xltabular}{\textwidth}{@{}>{\raggedright\arraybackslash}p{2.6cm} >{\raggedright\arraybackslash}p{2.4cm} L L@{}}
\caption{Sets, indices, and decision variables of the \chg{nearest-ambulance dispatch model}.}
\label{tab:sets_indices} \\
\toprule
\textbf{Symbol} & \textbf{Name} & \textbf{Description} & \textbf{Key properties / notes} \\
\midrule
\endfirsthead

\multicolumn{4}{@{}l}{\small\itshape Table \thetable{} -- continued from previous page} \\
\toprule
\textbf{Symbol} & \textbf{Name} & \textbf{Description} & \textbf{Key properties / notes} \\
\midrule
\endhead

\midrule
\multicolumn{4}{r@{}}{\small\itshape Continued on next page} \\
\endfoot

\bottomrule
\endlastfoot

$i \in R$ & Emergency requests & Requests arriving sequentially over time\chg{, at uniformly random times and road nodes} & \chg{Handled in order of arrival; a request that cannot be reached waits in a queue}; each served at most once \\
\addlinespace
$v \in V$ & Ambulances & Vehicles available in the system & Each tied to a home rescue station; executes one task at a time \\
\addlinespace
$s \in S$ & Ambulance stations & Bases for vehicles & \chg{$C_s$ ambulances based at $s$}; departure point and default return location \\
\addlinespace
$h \in H$ & \chg{Receiving hospitals} & Patient transport destinations\chg{: 24-hour emergency departments and the trauma centre} & \chg{The nearest by driving time is chosen}; no capacity constraints \\
\addlinespace
$n \in N$ & Network nodes & Nodes of the road network & \chg{Requests and facilities are snapped to the largest strongly connected part of the dry network} \\
\addlinespace
\chg{$(u,w) \in E$} & \chg{Road arcs} & \chg{Directed road segments of the network} & \chg{One-way streets are also included in the reverse direction, at $\phi$ times the travel time} \\
\addlinespace
$t \in \mathbb{R}_{\geq 0}$ & Continuous time index & NA & NA \\
\addlinespace
\chg{$\theta \in \Theta$} & \chg{Travel-time slots} & \chg{15-min intervals of the day; $\theta(t)$ is the slot containing time $t$} & \chg{Arc travel times are constant within a slot; each segment uses the slot in which it starts} \\
\addlinespace
$k \in K = \{A, B, C\}$ & Routing segments & Three-stage structure of a dispatch task & A: \chg{dispatch position} $\rightarrow$ request; B: request $\rightarrow$ \chg{nearest receiving} hospital; C: hospital $\rightarrow$ \chg{home} station\chg{, interruptible} \\
\addlinespace
\chg{$V(t) \subseteq V$} & \chg{Free ambulances} & \chg{Ambulances not on a call at time $t$, i.e.\ $t \ge t^{\mathrm{free}}_v$} & \chg{Includes ambulances driving back to their station} \\
\addlinespace
\chg{$\mathcal{Q}(t) \subseteq R$} & \chg{Waiting requests} & \chg{Requests that no free ambulance could reach yet, oldest first} & \chg{Retried when an ambulance becomes free and at every slot change} \\
\addlinespace
\chg{$x_{i,v} \in \{0,1\}$} & \chg{Dispatch variable} & \chg{$x_{i,v}=1$ if ambulance $v$ is dispatched to request $i$, 0 otherwise} & \chg{Hospital and routes follow from $v$ and the dispatch time} \\
\addlinespace
\chg{$y_i$} & \chg{Request outcome} & \chg{$y_i \in \{$served, no route to hospital, no route to scene$\}$} & \chg{``No route to scene'': cut off by flooding} \\
\end{xltabular}
}


{\small
\begin{xltabular}{\textwidth}{@{}>{\raggedright\arraybackslash}p{3.0cm} L >{\raggedright\arraybackslash}p{2.3cm}@{}}
\caption{Parameters of the \chg{nearest-ambulance dispatch model}.}
\label{tab:parameters} \\
\toprule
\textbf{Symbol} & \textbf{Description} & \textbf{Value / notes} \\
\midrule
\endfirsthead

\multicolumn{3}{@{}l}{\small\itshape Table \thetable{} -- continued from previous page} \\
\toprule
\textbf{Symbol} & \textbf{Description} & \textbf{Value / notes} \\
\midrule
\endhead

\midrule
\multicolumn{3}{r@{}}{\small\itshape Continued on next page} \\
\endfoot

\bottomrule
\endlastfoot

\multicolumn{3}{@{}l}{\textit{Requests and resources}} \\
\addlinespace[2pt]
$t_i$ & Arrival time of request $i$; \chg{response times are measured from $t_i$, so they include any waiting} & -- \\
\addlinespace
\chg{$n_i$} & \chg{Road node of request $i$} & -- \\
\addlinespace
$C_s$ & \chg{Number of ambulances based at station $s$} & \chg{1--13 per station} \\
\addlinespace
$\eta_{v,s} \in \{0,1\}$ & Vehicle--station association: 1 if station $s$ is the home station of vehicle $v$ & Binary \\
\addlinespace
\chg{$t^{\mathrm{free}}_v$} & \chg{Time vehicle $v$ becomes free for a new dispatch: end of the hospital handover, or departure from the scene if no hospital can be reached; the return trip is excluded} & -- \\
\addlinespace
$t^{\mathrm{return}}_v$ & Planned \chg{arrival time of vehicle $v$ at its home station} (if a return \chg{route} exists) & -- \\
\addlinespace
\chg{$P^{C}_v = (m_1, \dots, m_K),\ t_{v,m}$} & \chg{Planned return route of vehicle $v$: the sequence of nodes $m$ from the hospital to its home station, and the planned time $t_{v,m}$ at which $v$ reaches each node; $t^{\mathrm{return}}_v = t_{v,m_K}$} & -- \\
\addlinespace
\chg{$n_v(t),\ \lambda_v(t)$} & \chg{Dispatch position of $v$ at time $t$ and the time needed before it leaves from there: the station node and related access time; otherwise the next node on its return route, the time to reach it, plus $\rho_v(t)\,T^{\mathrm{int}}$} & -- \\
\addlinespace
\chg{$\rho_v(t) \in \{0,1\}$} & \chg{1 if $v$ is called off its return route ($t^{\mathrm{free}}_v < t < t^{\mathrm{return}}_v$); 0 at the station or at the moment the handover ends} & Binary \\
\midrule

\multicolumn{3}{@{}l}{\textit{\chg{Network and travel times}}} \\
\addlinespace[2pt]
\chg{$T_{u,w}(\theta)$} & \chg{Travel time of arc $(u,w)$ in slot $\theta$, from its length and the speed function of the water depth; $\infty$ if the arc is impassable (flooded or, in the spillover experiments, blocked by abandoned cars)} & \chg{s, at least 1 s} \\
\addlinespace
\chg{$\Delta$} & \chg{Length of a travel-time slot} & \chg{15 min} \\
\addlinespace
\chg{$\phi$} & \chg{Travel-time factor for driving against a one-way street} & \chg{1.5} \\
\addlinespace
\chg{$d_\theta(a,b)$} & \chg{Fastest-path travel time from node $a$ to node $b$ with arc times $T_{u,w}(\theta)$; $\infty$ if no route exists} & -- \\
\addlinespace
\chg{$a_s,\ a_h$} & \chg{Access time between a station or hospital and its nearest network node: straight-line distance at 30 km/h} & \chg{Facilities more than 1500 m from the network are excluded} \\
\addlinespace
$T^{A}_{i,v},\ T^{B}_{i,h},\ T^{C}_{v}$ & Travel times of segments A, B, and C\chg{: $T^{A}_{i,v} = \lambda_v(t) + d_{\theta(t)}(n_v(t), n_i)$ at dispatch time $t$; $T^{B}_{i,h} = d_{\theta(t^{\mathrm{leave}}_i)}(n_i, h) + a_h$; $T^{C}_v$ is the fastest path from the hospital to the home station in slot $\theta(t^{\mathrm{free}}_v)$} & -- \\
\addlinespace
\chg{$t^{\mathrm{disp}}_i,\ t^{\mathrm{scene}}_i,$} \newline \chg{$t^{\mathrm{leave}}_i,\ t^{\mathrm{hosp}}_i$} & \chg{Dispatch time, arrival at the scene, departure from the scene and arrival at the hospital of request $i$; the slot of each segment's start time sets its travel times} & -- \\
\addlinespace
$T^{\mathrm{service}}$ & Constant on-site service time (patient preparation and stabilization) & 300 s \\
\addlinespace
$T^{\mathrm{handover}}$ & Constant patient handover time at the hospital & 300 s \\
\addlinespace
$T^{\mathrm{int}}$ & Return interruption penalty incurred when a new request interrupts the return journey of the ambulance\chg{; not applied at the station or the hospital} & \chg{180 s} \\
\midrule

\multicolumn{3}{@{}l}{\textit{\chg{Response target and waiting}}} \\
\addlinespace[2pt]
\chg{$T^{\mathrm{target}}$} & \chg{Response-time target, from call to arrival at the scene ($t^{\mathrm{scene}}_i - t_i$); used only to count on-time requests, not as a dispatch constraint} & 900 s \\
\addlinespace
\chg{$T^{\mathrm{cut}}$} & \chg{Maximum wait of a request that cannot be reached by a free ambulance or from a station before it is recorded as cut off} & \chg{900 s} \\
\addlinespace
\chg{$\delta^{\mathrm{base}}_i(t) \in \{0,1\}$} & \chg{1 if request $i$ can be reached from at least one station at time $t$: $\min_{s} d_{\theta(t)}(s, n_i) < \infty$} & Binary \\
\end{xltabular}
}

\subsubsection{The Dispatching Heuristic}
We formulated our problem as follows. We assume that vehicles depart from their current location (corresponding to their base station or, for a vehicle returning to its station, a point on its return route), travel to emergency request locations, transport patients to a hospital, and return to their origin stations. The dispatching algorithm assigns to each new request the ambulances that can reach it the soonest in terms of travel time, under constraints that include:
\begin{itemize}
    \item vehicle availability; and
    \item routing feasibility within the time-dependent network.
\end{itemize}
The dispatching algorithm does not impose any response-time constraint and instead operates by queueing unserved requests, with the queue queried at each 15 min interval. Once a request $i$ is assigned to a vehicle $v$, the service time is segmented to isolate different phases: travelling from the vehicle's origin to the location of $i$ (Stage A) and travelling from the request location to $h$ (Stage B). Afterwards, an emergency vehicle returns to its station if no other request is assigned it in the meantime.
This can be mathematically described as follows:
$$\chg{v^*_i = \arg\min_{v \in \mathcal{V}(t)} T^{A}_{i,v}(t), \qquad h^*_i = \arg\min_{h \in \mathcal{H}} T^{B}_{i,h},}$$
where 
$\mathcal{R}$, $\mathcal{V}$, and $\mathcal{H}$ denote the sets of requests, vehicles, and hospitals, respectively, and $\mathcal{V}(t)$ the vehicles free at dispatch time $t$. $x_{i,v} \in \{0,1\}$ and is 1 if request $i$ is assigned to $v$. The travel time for $v$ to $i$ is denoted by $T^{A}_{i,v}$ and includes access times to the request. 
Requests are generated directly at nodes of the road network. The fixed on-site service duration is given by the constant $T^{\text{service}}$, and the driving time for $v$ to travel from the pickup location of $i$ to $h$ corresponds to $T^{B}_{i,h}$.

Requests are processed sequentially upon arrival, updating vehicle availability, positions, and the applicable 15-minute travel-time slot. Stage A finds the shortest feasible path to the request site; Stage B finds the shortest feasible path to a hospital. A candidate is discarded if it cannot reach the request:
\begin{equation}
\chg{x_{i,v} \le \mathbf{1}\left(T^{A}_{i,v} < \infty\right),
\quad \forall i \in \mathcal{R},\ \forall v \in \mathcal{V}.}
\label{eq:con_reachability_all}
\end{equation}

A vehicle still returning to station may be redeployed mid-route, for example to serve a queueing request. If no vehicle can reach the request, it is cut off (deleted from the queue) after 15 minutes.
The designed dispatching algorithm achieves a 100\% service rate within 15 minutes from the time the request is received, as will be shown in Section~\ref{sec:results}. This is broadly aligned with the time thresholds defined by the responsible bodies in the Copenhagen capital region \citep{region2021dk, benchmark2024dk}, validating the performance of the EMS dispatching algorithm and its role within the MAAT experiments. The full dispatching pseudoalgorithm is reported in~\autoref{app:dispatch_algorithm}. The dispatching algorithm is subject to the following routing, temporal and operational constraints to discard unfeasible EMS schedules (\autoref{tab:constraints}).

\begingroup
\footnotesize
\setlength{\tabcolsep}{3pt}
\renewcommand{\arraystretch}{1.3}
\begin{longtable}{>{\raggedright\arraybackslash}p{0.15\textwidth} >{\raggedright\arraybackslash}p{0.41\textwidth} >{\raggedright\arraybackslash}p{0.25\textwidth} >{\raggedright\arraybackslash}p{0.12\textwidth}}
\caption{Summary of the constraints \chg{and rules} of the \chg{nearest-ambulance dispatch model}.}
\label{tab:constraints}\\
\toprule
\textbf{Constraint} & \textbf{Equation} & \textbf{What it enforces} & \textbf{Applies to} \\
\midrule
\endfirsthead
\multicolumn{4}{l}{\textit{Table \thetable{} (continued)}}\\
\toprule
\textbf{Constraint} & \textbf{Equation} & \textbf{What it enforces} & \textbf{Applies to} \\
\midrule
\endhead
\midrule
\multicolumn{4}{r}{\textit{Continued on next page}}\\
\endfoot
\bottomrule
\endlastfoot

Single-service rule &
$\sum_{\chg{v \in V}} \chg{x_{i,v}} \le 1, \quad \forall i \in R$ &
Each request is served at \chg{most} once &
\chg{All requests} \\

\chg{Request outcome} &
\chg{$y_i = $ served if $\sum_v x_{i,v} = 1$ and $\min_h T^{B}_{i,h} < \infty$; no route to hospital if $\sum_v x_{i,v} = 1$ and $\min_h T^{B}_{i,h} = \infty$; no route to scene otherwise} &
\chg{Every request ends with one of three outcomes} &
\chg{All requests} \\

Availability at dispatch time &
\chg{$x_{i,v} \le \mathbf{1}\left(t^{\mathrm{disp}}_i \ge t^{\mathrm{free}}_{v}\right)$, \ $t^{\mathrm{disp}}_i \ge t_i$}, \newline
$\forall i \in R,\ \forall \chg{v \in V}$ &
\chg{An ambulance can be dispatched only once it is free; ambulances driving back to their station are free} &
\chg{All requests} \\

No parallel tasks &
\chg{$x_{i,v} + x_{j,v} \le 1$}, \newline
\chg{$\forall i \neq j,\ \forall v :\ [t^{\mathrm{disp}}_i, t^{\mathrm{free}}_v(i)) \cap [t^{\mathrm{disp}}_j, t^{\mathrm{free}}_v(j)) \neq \emptyset$} &
One vehicle cannot serve two requests with overlapping service intervals &
\chg{All requests} \\

\chg{Nearest-ambulance rule} &
\chg{$x_{i,v^*} = 1$ with $v^* = \arg\min_{v \in V(t)} T^{A}_{i,v}(t)$, if $T^{A}_{i,v^*}(t) < \infty$} &
\chg{The free ambulance with the shortest time to the scene is sent} &
\chg{New and retried requests} \\

\chg{Queueing policy} &
\chg{$i \to \mathcal{Q}(t)$ if $T^{A}_{i,v}(t) = \infty \ \forall v \in V(t)$ or $V(t) = \emptyset$} &
\chg{The request waits. An ambulance that becomes free takes the oldest waiting request it can reach; at every slot change, all waiting requests are retried, oldest first, with all free ambulances} &
\chg{Waiting requests} \\

\chg{Cut-off rule} &
\chg{If $\delta^{\mathrm{base}}_i(t_i) = 0$: $i$ waits at most until $t_i + T^{\mathrm{cut}}$; the limit is lifted if $\delta^{\mathrm{base}}_i(t) = 1$ at a later slot change} &
\chg{A request that cannot be reached in time or still waiting at the end of the day are recorded as ``no route to scene''} &
\chg{Waiting requests} \\

Three-segment structure &
A: \chg{dispatch position $n_v(t)$} $\rightarrow$ request; \newline
B: request $\rightarrow$ \chg{nearest receiving} hospital; \newline
C: hospital $\rightarrow$ \chg{home} station &
Each \chg{dispatch} has three legs\chg{, each a fastest path}; C can be interrupted and does not affect task completion &
\chg{All requests} \\

Reachability \chg{of the segments} &
\chg{$x_{i,v} \le \mathbf{1}\left(T^{A}_{i,v} < \infty\right)$}, \newline
$\forall i \in R,\ \forall \chg{v \in V}$ &
\chg{Only segment A must be reachable. If no hospital can be reached, the outcome is ``no route to hospital'' and the ambulance is free when it leaves the scene. If segment C is unreachable, the ambulance waits at the hospital} &
\chg{All requests} \\

\chg{Hospital selection} &
\chg{$h^*_i = \arg\min_{h \in H} T^{B}_{i,h}$} &
\chg{The patient is taken to the receiving hospital with the shortest driving time} &
\chg{Routing} \\

\chg{Segment timing} &
\chg{A uses $\theta(t^{\mathrm{disp}}_i)$, B uses $\theta(t^{\mathrm{leave}}_i)$, C uses $\theta(t^{\mathrm{free}}_v)$} &
\chg{Each segment uses the network state of the slot in which it starts} &
\chg{Routing} \\

Mandatory service times &
$T^{\text{service}} = 300\ \text{s},$ \ $T^{\text{handover}} = 300\ \text{s}$; \newline
\chg{$t^{\mathrm{leave}}_i = t^{\mathrm{scene}}_i + T^{\mathrm{service}}$, \ $t^{\mathrm{free}}_v = t^{\mathrm{hosp}}_i + T^{\mathrm{handover}}$} &
Fixed on-site service and hospital handover durations &
\chg{All requests} \\

Return interruption penalty &
$T^{\text{int}} = \chg{180}\ \text{s}$\chg{, added to $\lambda_v(t)$ if $\rho_v(t) = 1$} &
Delay incurred when a returning vehicle is reassigned &
\chg{All requests} \\

\chg{Response-time target} &
\chg{On time if $t^{\mathrm{scene}}_i - t_i \le T^{\mathrm{target}} = 900$ s} &
\chg{Performance indicator only; requests cut off count as late} &
\chg{Evaluation} \\

\chg{One-way streets} &
\chg{$T_{w,u}(\theta) = \phi\, T_{u,w}(\theta)$, $\phi = 1.5$, for each one-way arc $(u,w)$} &
\chg{Ambulances may drive against one-way streets, more slowly} &
\chg{Routing} \\

\end{longtable}
\endgroup

\section{Experiments and results}
\label{sec:results}

\subsection{Experimental setup}
We apply our framework to a case study in Copenhagen, Denmark. Copenhagen was chosen as a case study as it is considered to be vulnerable to flooding. Already in 2011, for example, Copenhagen was hit by an extreme rainfall event (cloudburst) that peaked at 134 mm of rain, the highest 24 hours rainfall in the previous 55 years \citep{dr2011skybrud}. 

\begin{figure}[h]
    \centering
    \includegraphics[trim={0 2cm 0 3cm},clip,width=\textwidth]{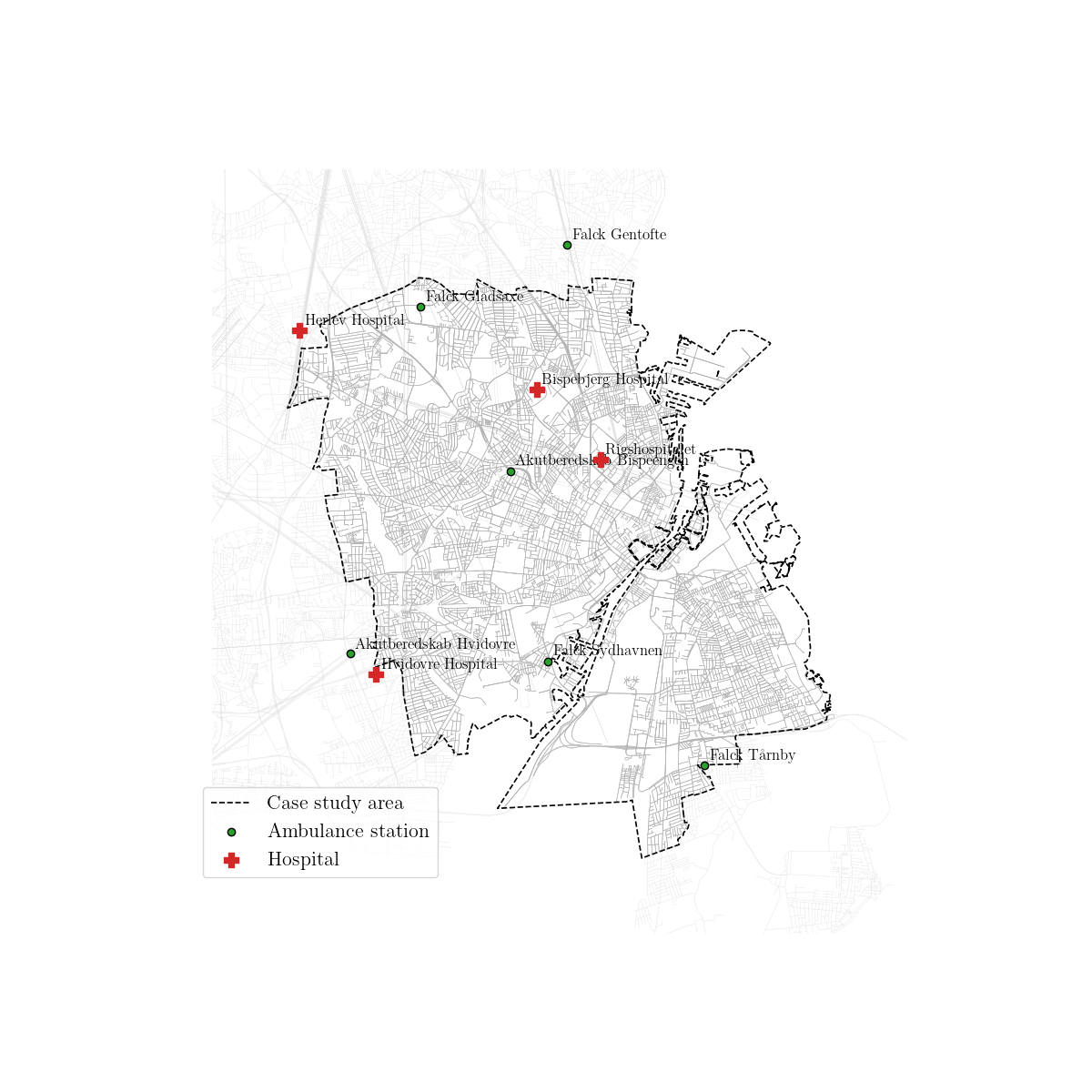}
    \vspace{-65pt}
    \caption{Emergency medical service infrastructure within the study area. Four hospitals and six ambulance stations can serve emergency requests within our case study.}
    \label{fig:s_and_h}
\end{figure}

In our experiments, data from the years 2025--2026 has been used. Hospital and ambulance station locations are obtained from OpenStreetMap and the Capital Region of Denmark (\textit{Region Hovedstaden}\footnote{\url{https://www.regionh.dk/english/healthcare-services}}) EMS operational data. \autoref{fig:s_and_h} shows hospital and ambulance station locations. A fleet of 34 vehicles (based on the most recent information from Copenhagen Emergency Medical Services \citep{CEMS2024}) is available for dispatching. Public information specifies that, on average, 6.7--6.9 ambulances are dispatched per hour to serve urgent requests \citep{udvalget2010status, regionh2015ambulance}.

We assume a simulation horizon covering sixteen hours (e.g., 08:00--00:00). The first four hours correspond to active rainfall and consequent flooding while the remaining hours model a period of gradual recovery. 
Experiments are conducted across four rainfall events with varying return periods (1-, 10-, 100-, and 1000-years corresponding to 20, 40, 64, and 96\,mm) and five demand scenarios (8, 16, 32, 48, 64 emergency requests per hour) arriving with a random uniform distribution within the 08:00--00:00 window. All five demand scenarios are similar or exceed the baseline (6.9 requests per hour) to stress-test operational capacity under flood disruptions and an expected increase in demand. Emergency request locations are sampled uniformly through Copenhagen. 

Each scenario combination (rainfall, demand, and adaptation scenario) is run ten times with different seeds to account for in-scenario stochasticity, and we report averages over the ten runs. We measure EMS system performance using the following metrics:
\begin{itemize}
    \item calls reached within 15 minutes (share of all emergency calls at which an ambulance arrives within 15 minutes of the call)
    \item mean response time (average time between the emergency call and the arrival of the ambulance at the scene, over the calls that can be reached)
    \item 90th-percentile response time (response time within which 90\% of the reachable calls are served)
    \item mean time from call to hospital (average time between the emergency call and the patient's arrival at a receiving hospital)
    \item calls waiting for an ambulance (share of reachable calls for which no ambulance was free when the call arrived, so the call had to wait until an ambulance was free to respond to the call)
    \item calls cut off (share of calls whose location could not be reached by an ambulance)
    \item patients without a route to hospital (average number of patients who were reached but could not be transported to any receiving hospital)
    \item mean driving distance (average distance driven per ambulance from receiving a dispatch call until reaching a hospital)
\end{itemize}

15 minutes was chosen as the operational threshold based on official data from the capital region \citep{region2021dk}. Few hypotheses were made when defining the experimental scenarios. First, the requests were designed to be issued at similar rates through the day. This allows us to isolate, in the following sections, the effects of the adaptation measures when flooding scenarios are compared to the baseline case (in which 8 requests per hour are issued and thus the service is not at or above capacity). To hypothesize a certain peaking distribution (e.g. a Poisson one) would have made the results a function of the time of the day at which the peak is actually reached, especially for requests per hour scenarios that already model a huge increase in emergency calls due to flooding (e.g. the 64 per hour scenarios). As data about the peak in requests during a flooding event was not available, we avoided making any assumption in this Section. Still, for completeness, we report the results for the same flooding scenarios subject to a Poisson-based distribution of requests in Appendix~\ref{app:poisson_distribution}. The second hypothesis concerns the spatial distribution of the requests, considered uniform in the main experiments but tied to population values in Appendix~\ref{app:population_distribution}. Once again we favored a uniform distribution to an hypothesis for the validation of which few data are available. Indeed, the spatial distribution of the requests is function of the time of the day, day of the week and season, among others (e.g. at midday during a working day, the workplace distribution may be more indicative than the population distribution). The results in the Appendix are meant to complement the main experiments described in this section and verify that whether the identified patterns are not impacted by the hypotheses.

\subsection{Performance across rainfall scenarios}

\begin{figure}[t!]
    \centering
    \begin{minipage}{0.49\textwidth}
        \centering 
        \includegraphics[trim={5.5cm 5.5cm 7cm 5.5cm},clip,width=\textwidth]{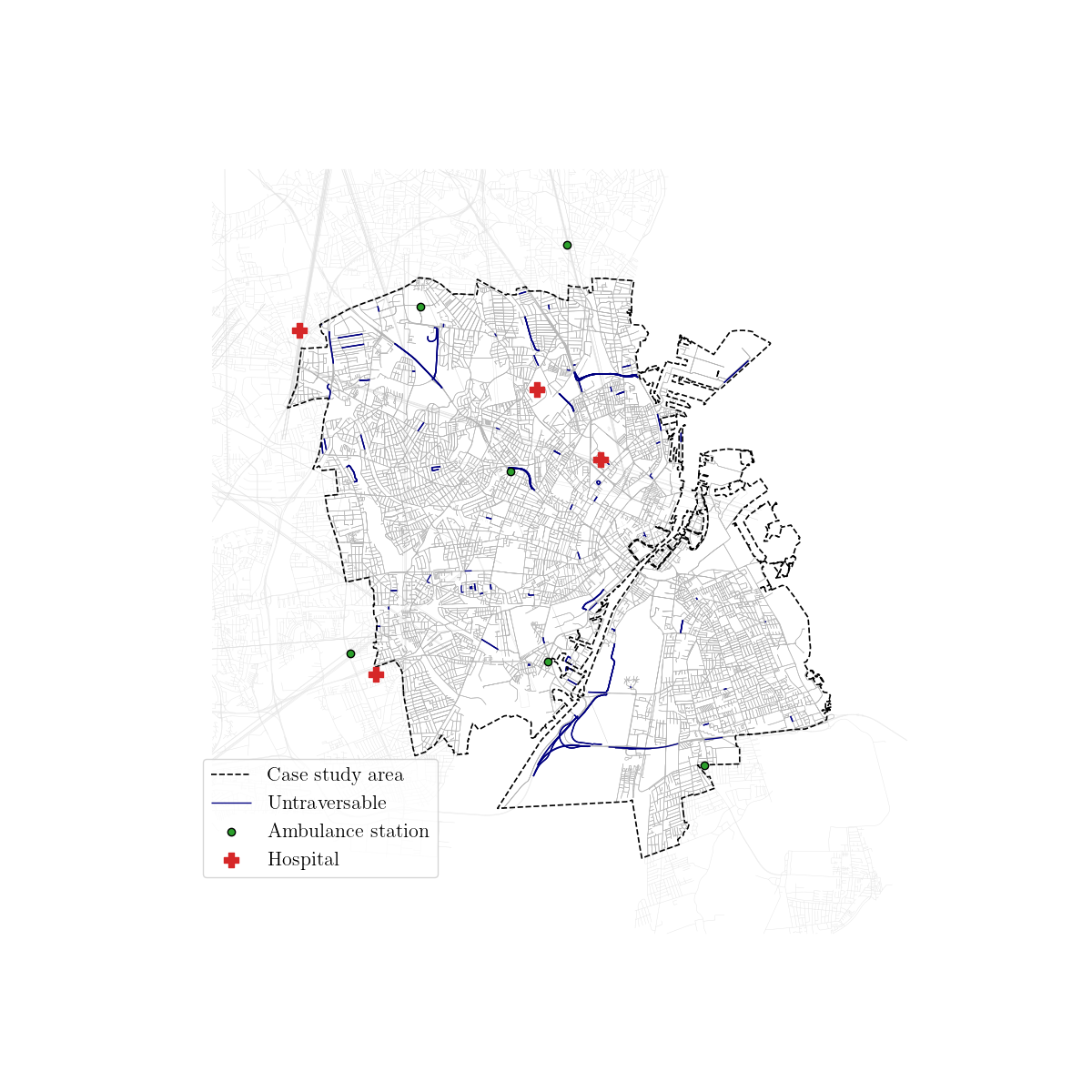}\\
        (a) 1-year
    \end{minipage}
    \hfill
    \begin{minipage}{0.49\textwidth}
        \centering
        \includegraphics[trim={5.5cm 5.5cm 7cm 5.5cm},clip,width=\textwidth]{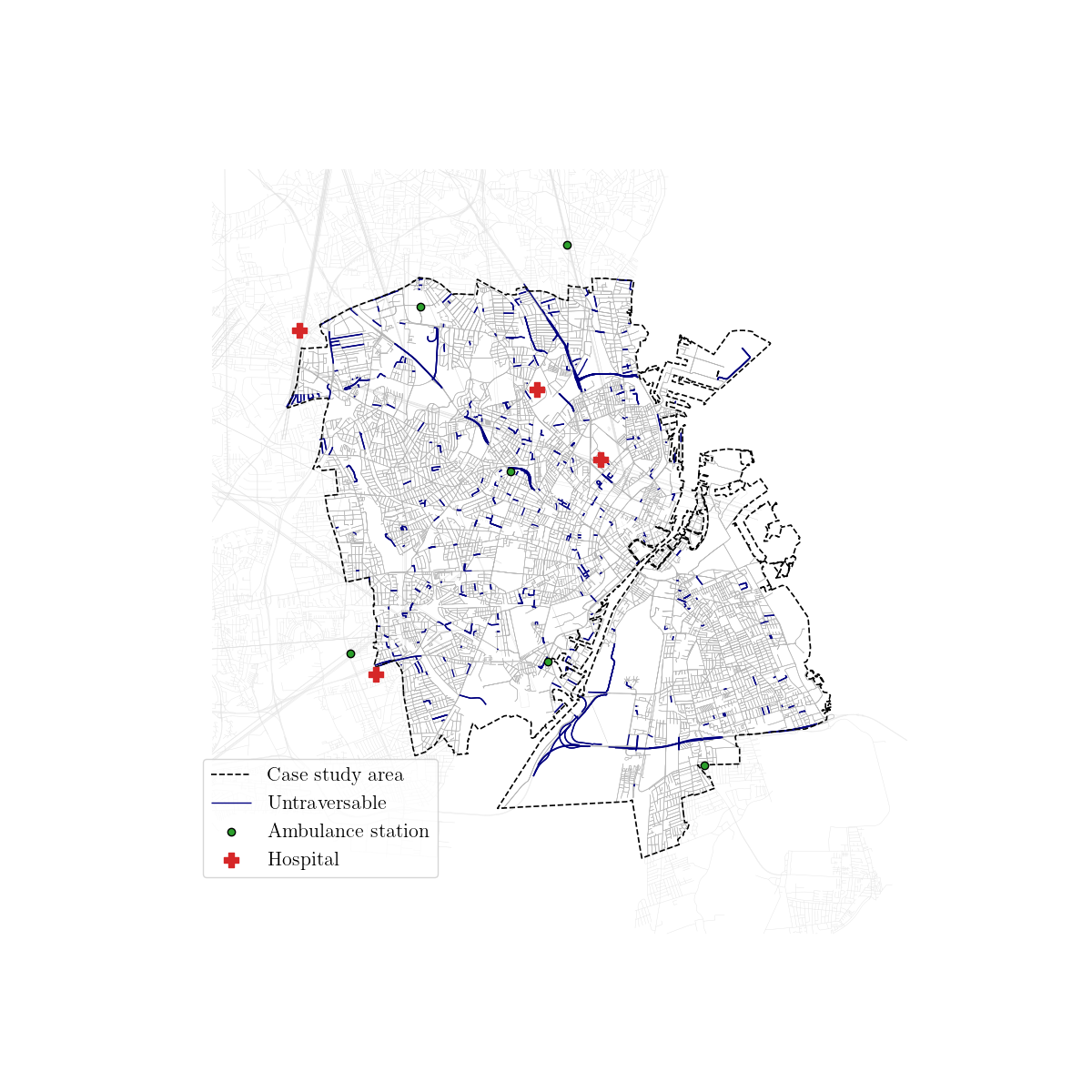}\\
        (b) 10-year
    \end{minipage}
    \hfill
    \vspace{12pt}
    \begin{minipage}{0.49\textwidth}
        \centering
        \includegraphics[trim={5.5cm 5.5cm 7cm 5.5cm},clip,width=\textwidth]{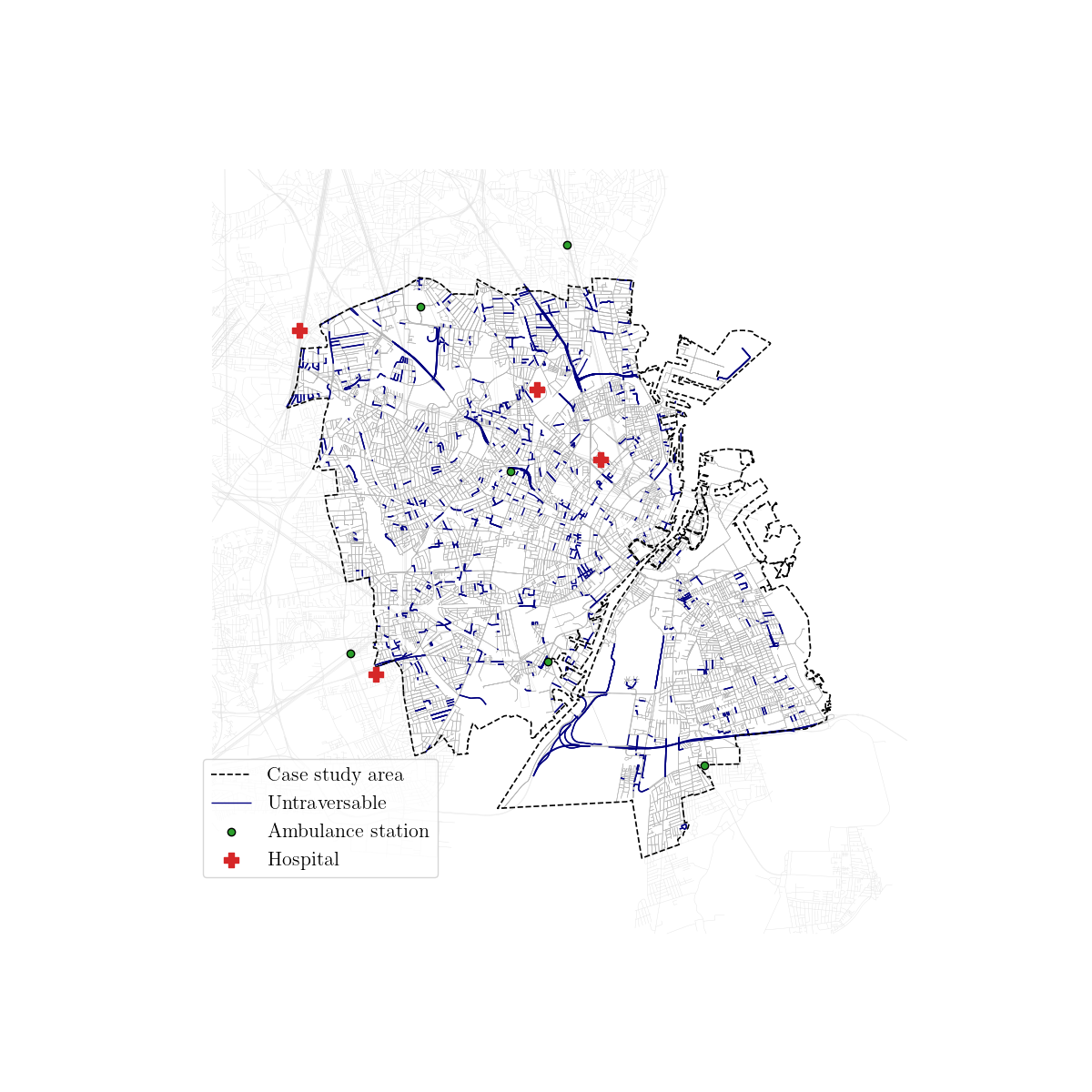}\\
        (c) 100-year
    \end{minipage}
    \hfill
    \begin{minipage}{0.49\textwidth}
        \centering
        \includegraphics[trim={5.5cm 5.5cm 7cm 5.5cm},clip,width=\textwidth]{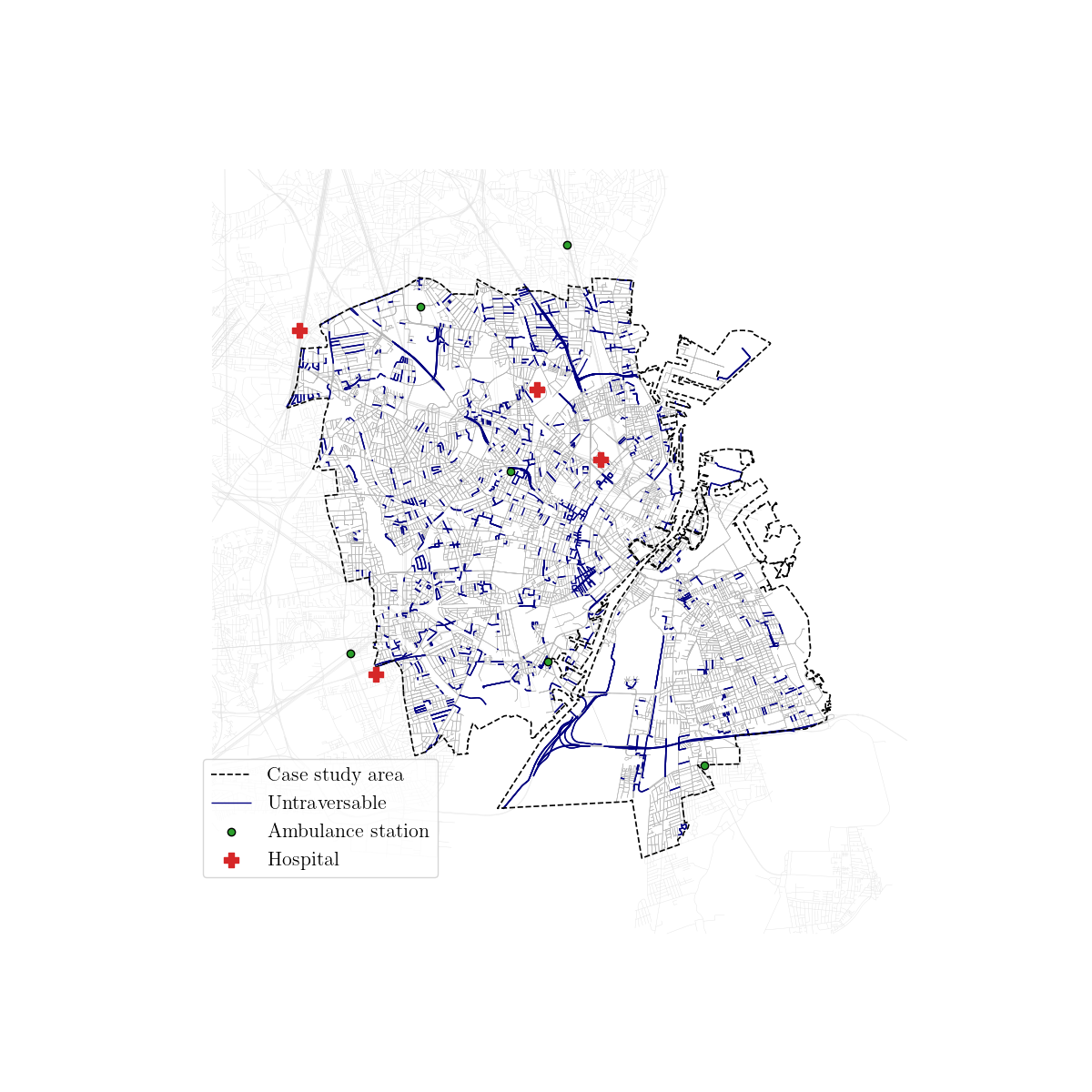}\\
        (d) 1000-year
    \end{minipage}
    \caption{Untraversable roads (flooded to the point where ambulances cannot use the road) for the four rainfall scenarios (1-, 10-, 100-, and 1000-year events) at peak flooding.}
    \label{fig:untraversable_roads_map}


    
\end{figure}

We first analyze EMS performance over the four rainfall events corresponding to 1, 10, 100, and 1000-year events in Copenhagen, with no set of adaptation measures implemented. \autoref{fig:untraversable_roads_map} maps hospitals and ambulance station locations and roads that are untraversable (i.e., roads which ambulances cannot use while reaching request locations, delivering individuals to hospitals, and returning to their respective station) at the event's peak flooding, defined as the time interval during which the average water depth is at its peak. A segment is considered untraversable or fully flooded when the water depth reaches 30 cm. For the 1-year event, out of 3,437 km of road, about 118 km are fully flooded. This increases to 272, 427, and 559 km for the 10, 100, and 1000-year events, respectively. As time passes, roads begin to recover (i.e., water levels decrease). For the 1-year event, less than 1 km of road is fully flooded by 14:23. For the 10, 100, and 1000-year events, this occurs at 16:53, 19:53, and 23:53, respectively.

\begin{table}[t!]
\centering
    \caption{Emergency medical service performance by rainfall events, at 8 emergency calls per hour. Values are means over 10 runs $\pm$ standard deviation.}
    \label{tab:ems_base_case}
    {\small
    \begin{tabular}{lrrrrr}
    \toprule
     & \multicolumn{5}{c}{\textbf{Rainfall event}} \\
    \cmidrule(lr){2-6}
    & \textbf{No flood} & \textbf{1-year} & \textbf{10-year} & \textbf{100-year} & \textbf{1000-year} \\
    \midrule
    \midrule
    Reached within 15 min (\%) & 100.00{\footnotesize\,$\pm$\,0.00} & 99.84{\footnotesize\,$\pm$\,0.33} & 99.22{\footnotesize\,$\pm$\,0.82} & 98.59{\footnotesize\,$\pm$\,0.72} & 96.33{\footnotesize\,$\pm$\,1.61} \\
    Mean response time (min) & 4.05{\footnotesize\,$\pm$\,0.08} & 4.10{\footnotesize\,$\pm$\,0.08} & 4.26{\footnotesize\,$\pm$\,0.13} & 4.51{\footnotesize\,$\pm$\,0.18} & 4.96{\footnotesize\,$\pm$\,0.19} \\
    P90 response time (min) & 6.29{\footnotesize\,$\pm$\,0.17} & 6.35{\footnotesize\,$\pm$\,0.20} & 6.66{\footnotesize\,$\pm$\,0.29} & 7.03{\footnotesize\,$\pm$\,0.40} & 7.77{\footnotesize\,$\pm$\,0.49} \\
    Time from call to hospital (min) & 15.02{\footnotesize\,$\pm$\,0.29} & 15.10{\footnotesize\,$\pm$\,0.27} & 15.47{\footnotesize\,$\pm$\,0.28} & 16.14{\footnotesize\,$\pm$\,0.33} & 17.08{\footnotesize\,$\pm$\,0.38} \\
    Waiting for an ambulance (\%) & 0.00{\footnotesize\,$\pm$\,0.00} & 0.00{\footnotesize\,$\pm$\,0.00} & 0.00{\footnotesize\,$\pm$\,0.00} & 0.16{\footnotesize\,$\pm$\,0.34} & 0.00{\footnotesize\,$\pm$\,0.00} \\
    Cut off by flooding (\%) & 0.00{\footnotesize\,$\pm$\,0.00} & 0.16{\footnotesize\,$\pm$\,0.33} & 0.70{\footnotesize\,$\pm$\,0.86} & 1.33{\footnotesize\,$\pm$\,0.74} & 3.28{\footnotesize\,$\pm$\,1.76} \\
    Patients without a route to hospital & 0.0{\footnotesize\,$\pm$\,0.0} & 0.0{\footnotesize\,$\pm$\,0.0} & 0.1{\footnotesize\,$\pm$\,0.3} & 0.1{\footnotesize\,$\pm$\,0.3} & 0.2{\footnotesize\,$\pm$\,0.4} \\
    Mean driving distance (km) & 7.59{\footnotesize\,$\pm$\,0.26} & 7.61{\footnotesize\,$\pm$\,0.25} & 7.80{\footnotesize\,$\pm$\,0.25} & 8.20{\footnotesize\,$\pm$\,0.24} & 8.65{\footnotesize\,$\pm$\,0.29} \\
    \bottomrule
    \end{tabular}
    }
    
\end{table}

\autoref{tab:ems_base_case} describes the performance of EMS at a demand of 8 emergency calls per hour (similar to known levels of demand). Without rain, all calls are reached within 15 minutes, with a mean response time of 4.1 minutes and a mean time from call to hospital of 15 minutes. As expected, the impact of flooding increases with the intensity of the rainfall event. For the 1-year event, all indicators remain within one standard deviation of the control (no rain) scenario. For the 1000-year event, the share of calls reached within 15 minutes decreases to 96.3\%, mean response times increasing to 5 minutes, and the mean time from call to hospital increasing to 17.1 minutes. 3.3\% of calls cannot be reached. It should be highlighted how the 1000-year event is still smaller in intensity than what was recorded in 2011 \cite{dr2011skybrud} and thus quite realistic in practice. Still, \autoref{tab:ems_base_case} only gives a general overview as its metrics are averaged over our simulation horizon, thus possibly flattening the resulting indicators and potentially hiding localized EMS failures. \autoref{tab:ems_10to14h} (top) reports the same results during the peak flood hours (i.e., 10:00--14:00). It can be seen how, in this period, EMS fails to reach multiple requests within the 15 min threshold (i.e., in $\sim$4\% of cases for a 100-year event). The same trend is reflected in response times (about 40\% increase in the 1000-year event compared to the "no flood" baseline) and times from call to hospital (up by about 23\%). The uniform degradation across metrics confirms that the conditions in peak flood far exceed the daily disruption caused by the rainfall. It also emerges how, even with base demand of emergency calls, some requests are structurally cut off from the network, signaling that expanding the fleet of vehicles or adopting different dispatching algorithms may not improve the overall service performance. Hospitals are also situated in zones that remain accessible through the events, even in peak flooding, as the metric "patients without a route to hospital" shows in \autoref{tab:ems_10to14h}. Based on these results, we can conclude that the only way to ensure coverage across the whole network is through mitigating actions, as will be reported in Section~\ref{sec:actions_results}.

\begin{table}[t!]
\centering
\caption{
Emergency medical service performance by rainfall events during 10:00--14:00, at 8 and 64 emergency calls per hour. Values are means over 10 runs $\pm$ standard deviation.
}
\label{tab:ems_10to14h}
{\small
\begin{tabular}{lrrrrr}
\toprule
 & \multicolumn{5}{c}{Rainfall event} \\
\cmidrule(lr){2-6}
Indicator & No flood & 1-year & 10-year & 100-year & 1000-year \\
\midrule
\multicolumn{6}{l}{\textit{\textbf{8 calls/h}}} \\
Reached within 15 min (\%) & 100.00{\footnotesize\,$\pm$\,0.00} & 100.00{\footnotesize\,$\pm$\,0.00} & 97.53{\footnotesize\,$\pm$\,2.57} & 95.70{\footnotesize\,$\pm$\,2.59} & 91.75{\footnotesize\,$\pm$\,2.94} \\
Mean response time (min) & 4.01{\footnotesize\,$\pm$\,0.20} & 4.20{\footnotesize\,$\pm$\,0.24} & 4.68{\footnotesize\,$\pm$\,0.23} & 5.16{\footnotesize\,$\pm$\,0.38} & 5.60{\footnotesize\,$\pm$\,0.48} \\
P90 response time (min) & 6.12{\footnotesize\,$\pm$\,0.43} & 6.31{\footnotesize\,$\pm$\,0.40} & 7.01{\footnotesize\,$\pm$\,0.37} & 7.57{\footnotesize\,$\pm$\,0.72} & 8.27{\footnotesize\,$\pm$\,0.86} \\
Time from call to hospital (min) & 15.03{\footnotesize\,$\pm$\,0.68} & 15.36{\footnotesize\,$\pm$\,0.68} & 16.43{\footnotesize\,$\pm$\,0.73} & 17.66{\footnotesize\,$\pm$\,0.84} & 18.42{\footnotesize\,$\pm$\,0.94} \\
Waiting for an ambulance (\%) & 0.00{\footnotesize\,$\pm$\,0.00} & 0.00{\footnotesize\,$\pm$\,0.00} & 0.00{\footnotesize\,$\pm$\,0.00} & 0.00{\footnotesize\,$\pm$\,0.00} & 0.00{\footnotesize\,$\pm$\,0.00} \\
Cut off by flooding (\%) & 0.00{\footnotesize\,$\pm$\,0.00} & 0.00{\footnotesize\,$\pm$\,0.00} & 2.16{\footnotesize\,$\pm$\,2.67} & 3.91{\footnotesize\,$\pm$\,2.93} & 7.34{\footnotesize\,$\pm$\,3.88} \\
Patients without a route to hospital & 0.0{\footnotesize\,$\pm$\,0.0} & 0.0{\footnotesize\,$\pm$\,0.0} & 0.1{\footnotesize\,$\pm$\,0.3} & 0.1{\footnotesize\,$\pm$\,0.3} & 0.1{\footnotesize\,$\pm$\,0.3} \\
Mean driving distance (km) & 7.61{\footnotesize\,$\pm$\,0.58} & 7.71{\footnotesize\,$\pm$\,0.56} & 8.30{\footnotesize\,$\pm$\,0.60} & 9.03{\footnotesize\,$\pm$\,0.62} & 9.35{\footnotesize\,$\pm$\,0.56} \\
\midrule
\multicolumn{6}{l}{\textit{\textbf{64 calls/h}}} \\
Reached within 15 min (\%) & 94.93{\footnotesize\,$\pm$\,2.53} & 93.19{\footnotesize\,$\pm$\,2.96} & 85.12{\footnotesize\,$\pm$\,7.62} & 76.39{\footnotesize\,$\pm$\,11.26} & 71.69{\footnotesize\,$\pm$\,12.51} \\
Mean response time (min) & 7.88{\footnotesize\,$\pm$\,0.69} & 8.16{\footnotesize\,$\pm$\,0.67} & 9.62{\footnotesize\,$\pm$\,1.29} & 11.02{\footnotesize\,$\pm$\,1.73} & 11.20{\footnotesize\,$\pm$\,2.09} \\
P90 response time (min) & 13.29{\footnotesize\,$\pm$\,1.24} & 13.70{\footnotesize\,$\pm$\,1.40} & 15.66{\footnotesize\,$\pm$\,2.00} & 17.73{\footnotesize\,$\pm$\,2.88} & 17.81{\footnotesize\,$\pm$\,3.27} \\
Time from call to hospital (min) & 18.79{\footnotesize\,$\pm$\,0.87} & 19.20{\footnotesize\,$\pm$\,0.83} & 21.43{\footnotesize\,$\pm$\,1.45} & 23.49{\footnotesize\,$\pm$\,1.84} & 23.88{\footnotesize\,$\pm$\,2.26} \\
Waiting for an ambulance (\%) & 8.65{\footnotesize\,$\pm$\,8.76} & 9.99{\footnotesize\,$\pm$\,9.21} & 20.09{\footnotesize\,$\pm$\,15.24} & 33.80{\footnotesize\,$\pm$\,22.74} & 33.74{\footnotesize\,$\pm$\,27.20} \\
Cut off by flooding (\%) & 0.00{\footnotesize\,$\pm$\,0.00} & 0.00{\footnotesize\,$\pm$\,0.00} & 1.59{\footnotesize\,$\pm$\,0.99} & 3.75{\footnotesize\,$\pm$\,1.46} & 7.08{\footnotesize\,$\pm$\,1.18} \\
Patients without a route to hospital & 0.0{\footnotesize\,$\pm$\,0.0} & 0.0{\footnotesize\,$\pm$\,0.0} & 0.1{\footnotesize\,$\pm$\,0.3} & 0.7{\footnotesize\,$\pm$\,1.3} & 0.7{\footnotesize\,$\pm$\,1.1} \\
Mean driving distance (km) & 9.23{\footnotesize\,$\pm$\,0.59} & 9.34{\footnotesize\,$\pm$\,0.57} & 10.33{\footnotesize\,$\pm$\,0.80} & 11.29{\footnotesize\,$\pm$\,0.72} & 11.43{\footnotesize\,$\pm$\,0.91} \\
\bottomrule
\end{tabular}}
\end{table}

\begin{figure}[tbp]
    \centering
    \includegraphics[width=\textwidth]{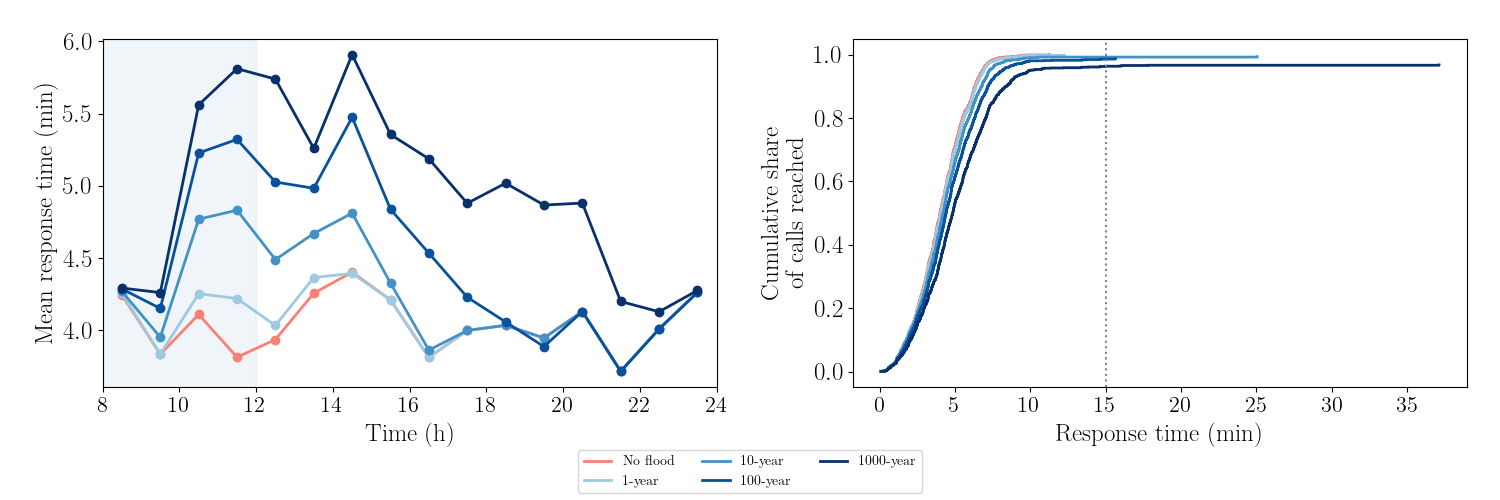}
    \caption{Ambulance response times in Copenhagen during 4-hour design storms of different return periods compared against a no-flooding baseline. On the left, mean response times by hour of the call, for calls that could be reached; on the right, cumulative share of calls reached within a given response time. The dotted line marks the 15-minute response target.}
    \label{fig:response_times_default_demand}
\end{figure}

\autoref{fig:response_times_default_demand} (left) shows how flooding affects ambulance response over the day so that the recovery trends may also be analyzed. On the dry network, mean response time varies between 3.7 and 4.4 min throughout the day. Flooding increases response times with the largest delays occurring between 10:00 and 13:00. At this moment, mean response times of reachable requests exceed the no-flood baseline by up to 0.2, 0.7, 1.1 and 1.6 min for the 1-, 10-, 100- and 1000-year events. As water on the roads begins to drain and roads recover, response times start to decrease. Response times return to baseline level by about 14:00 for the 1-year event, 17:00 for the 10-year event and 18:00 for the 100-year event. For the 1000-year event, they stay 0.7--1.5 min above baseline until about 23:00, approximately eleven hours after it stopped raining. 

\subsection{Varying demand levels (number of requests)}

So far, we have analysed flooding impacts on EMS performance for demand levels (number of requests) similar to those experienced during a normal day. However, intense precipitation and flooding can cause an increase in requests due to an increase in injuries during the flood, traffic accidents, and medical emergencies among people who are stranded, as was the case for the 2011 Copenhagen Cloudburst event which saw an increase in requests \citep{kobenhavns2011evalueringsrapport}. To test how the EMS system would cope with such a surge, we repeated the above simulations with the call rate raised from 8 calls per hour to 16, 32, 48 and 64 calls per hour.

\begin{figure}[t!]
    \centering
    \includegraphics[width=0.8\textwidth]{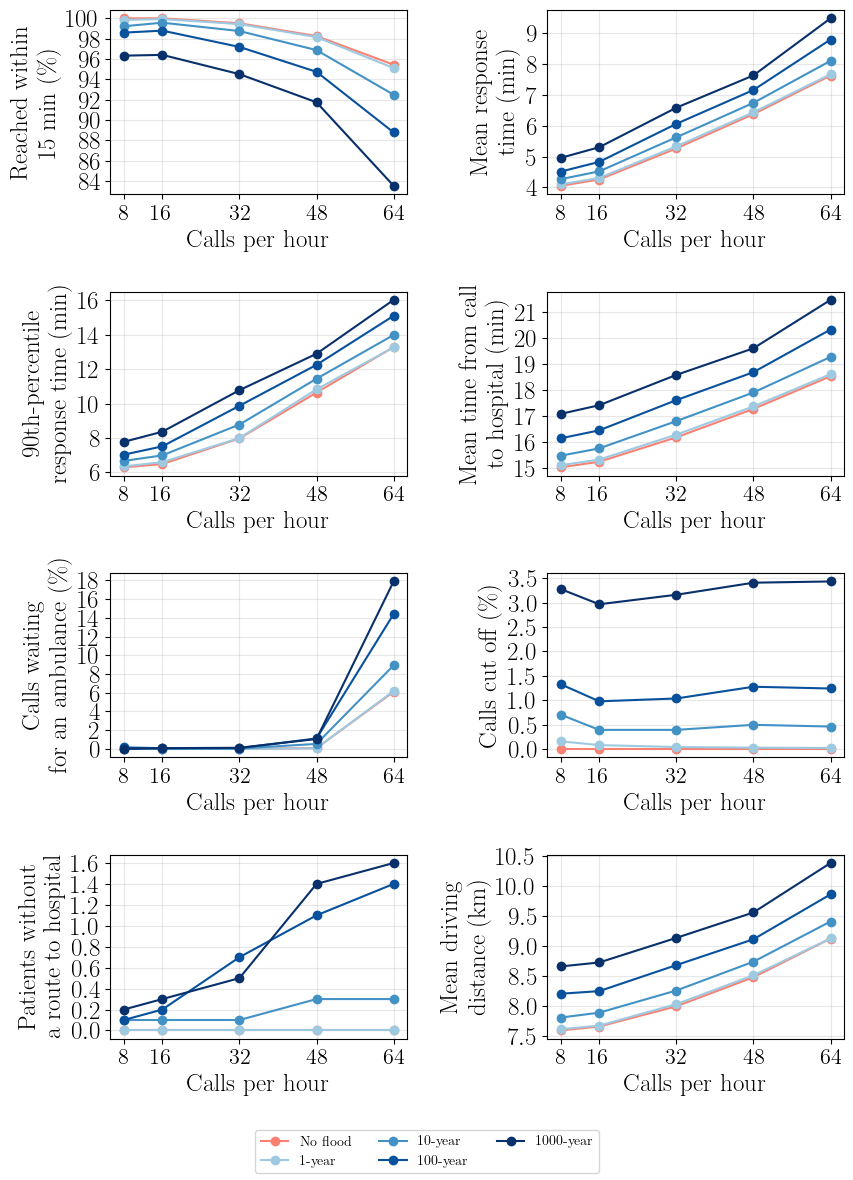}
    \caption{Emergency medical service performance in Copenhagen by demand level and rainfall event. Demand ranges from 8 to 64 emergency calls per hour.}
    \label{fig:results_by_demand_level}
\end{figure}

\autoref{fig:results_by_demand_level} shows the EMS performance for each of the different demand levels (8 to 64 calls per hour) across the various flooding scenarios. On the no-flood scenario, raising demand from 8 to 16 calls per hour produces little change in performance. Higher demand levels produce a moderate effect: as the nearest ambulances are often busier, emergency calls need to be served from farther away ambulances. This means that there is an increase in mean response times from 4.1 to 7.6 minutes and an increase in the share of calls that needed to wait for a free ambulance from 0\% to 6.1\% between the 8 and 64 calls per hour demand level.

When considering flooding, increasing the amount of emergency request worsens the EMS performance. For example, for a 1-year event, an increase in demand from 8 to 64 calls per hour corresponds to an increase in mean driving distance from 7.6 to 9.1 km and, consequently, the mean response time from 4.1 to 7.7 min (90th-percentile response time increases from 6.4 to 13.3 minutes). Requests need to wait for free ambulances in the 64 calls per hour demand level and as the fleet of ambulances nears its capacity, with 6.2\% of calls needing to wait for a free ambulance. For the most intense rainfall event, 1000-year, an increase in demand from 8 to 64 calls per hour equates to an increase in mean response times from 5 to 9.5 minutes and an increase from 0\% to 17.9\% in the share of calls that needed to wait for a free ambulance. Overall most of the trends are fairly consistent across indicators, flood scenarios and demand increases, still one phenomenon should be highlighted. There is a clear jump in calls waiting for an ambulance between 48 and 64 calls per hour, with the rainfall intensity only influencing the magnitude of this jump. This would suggest that increasing the number of ambulances may be effective in reducing the waiting time during the flooding event, if the flooding itself produces emergency requests beyond a certain threshold.

\subsection{Spillover road closures}

Until now, we have modelled travel impacts via the depth-disruption function by \citet{pregnolato2017impact} where travel speeds are decreased depending on water levels on the road until water levels reach 30cm, point at which the road becomes too flooded for vehicles to be able to pass through. In practice, however, drivers caught by rapidly rising water stall or abandon their vehicles, blocking roads beyond those initially flooded, as was evidenced in the 2011 Copenhagen Cloudburst event \citep{kobenhavns2011evalueringsrapport}. These spillover closures can lengthen ambulance routes or further cut off city areas or neighbourhoods. We now test such possible occurrence and assess EMS performance under such conditions.

\begin{figure}[t!]
    \centering
    \includegraphics[width=0.98\textwidth]{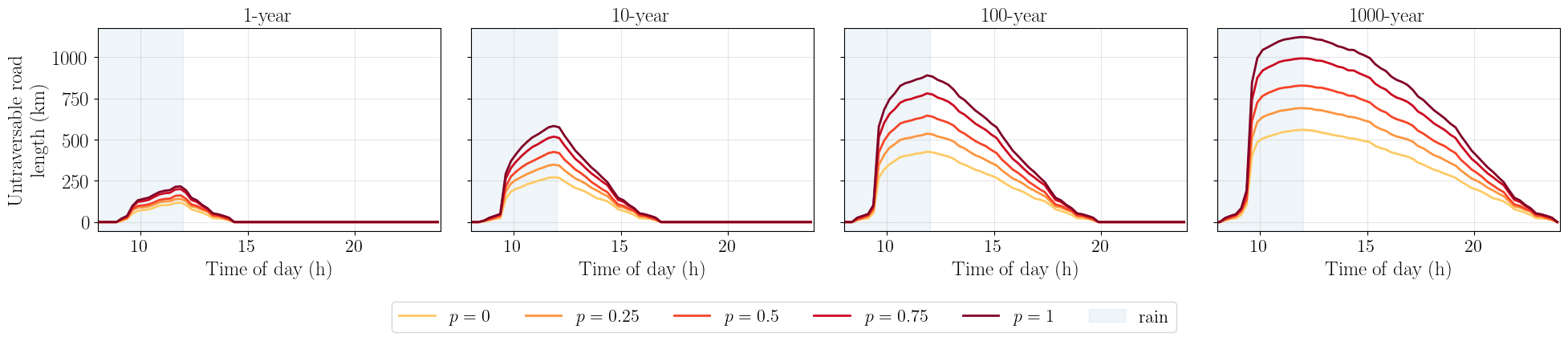}
    \caption{Total length of blocked roads due to spillover effects for different rainfall events (1-, 10-, 100-, and 1000-year) and values of $p$ (0, 0.25, 0.5, 0.75, 1).}
    \label{fig:spillover_untraversable_length}
\end{figure}

\begin{figure}[t!]
    \centering
    \begin{minipage}{0.49\textwidth}
        \centering 
        \includegraphics[trim={2.5cm 3cm 2.5cm 3.5cm},clip,width=\textwidth]{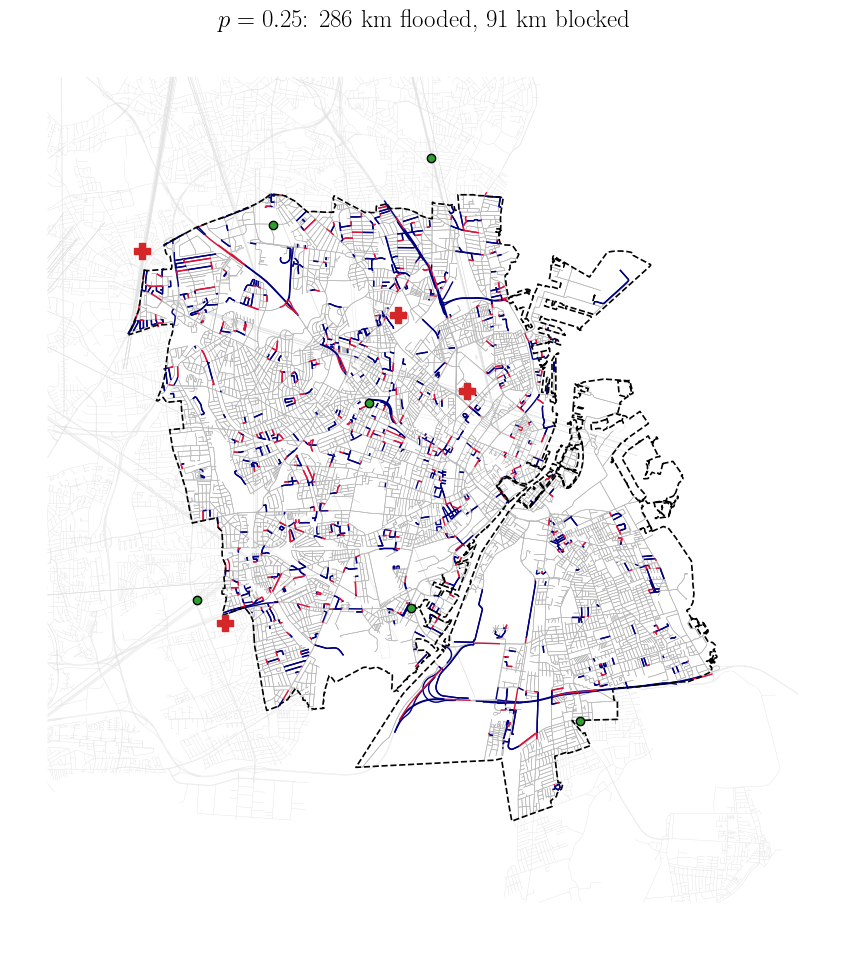}\\
        (a) $p=0.25$
    \end{minipage}
    \hfill
    \begin{minipage}{0.49\textwidth}
        \centering
        \includegraphics[trim={2.5cm 3cm 2.5cm 3.5cm},clip,width=\textwidth]{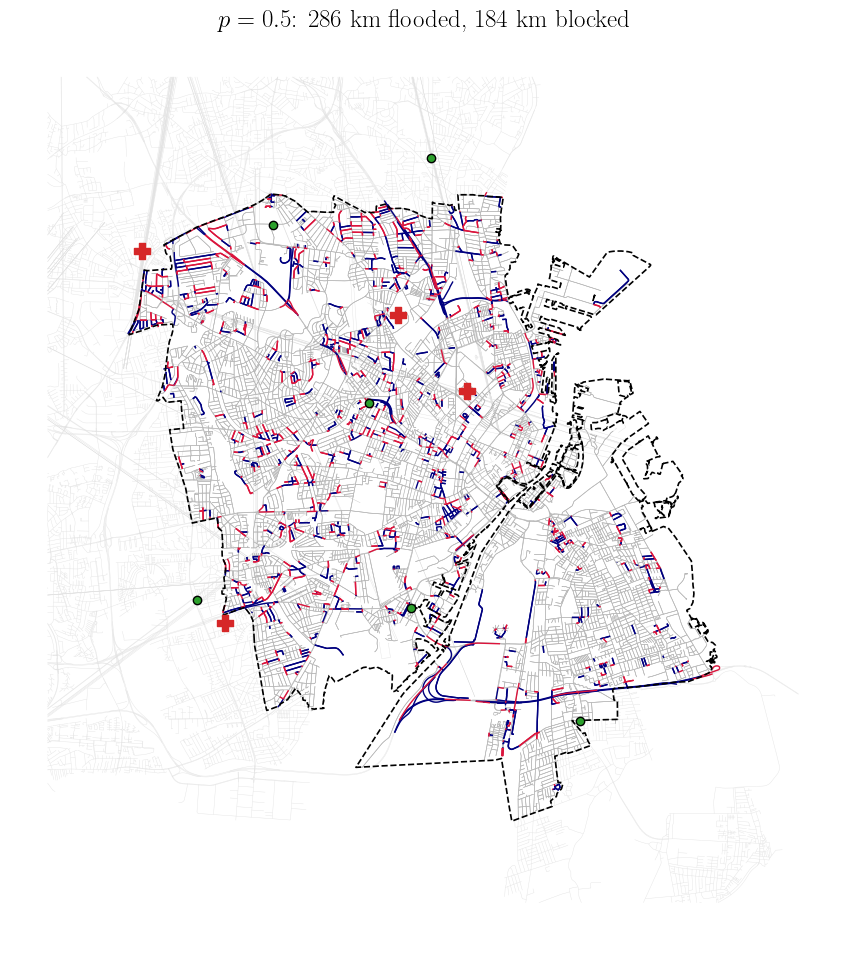}\\
        (b) $p=0.50$
    \end{minipage}
    \hfill
    \vspace{12pt}
    \begin{minipage}{0.49\textwidth}
        \centering
        \includegraphics[trim={2.5cm 3cm 2.5cm 3.5cm},clip,width=\textwidth]{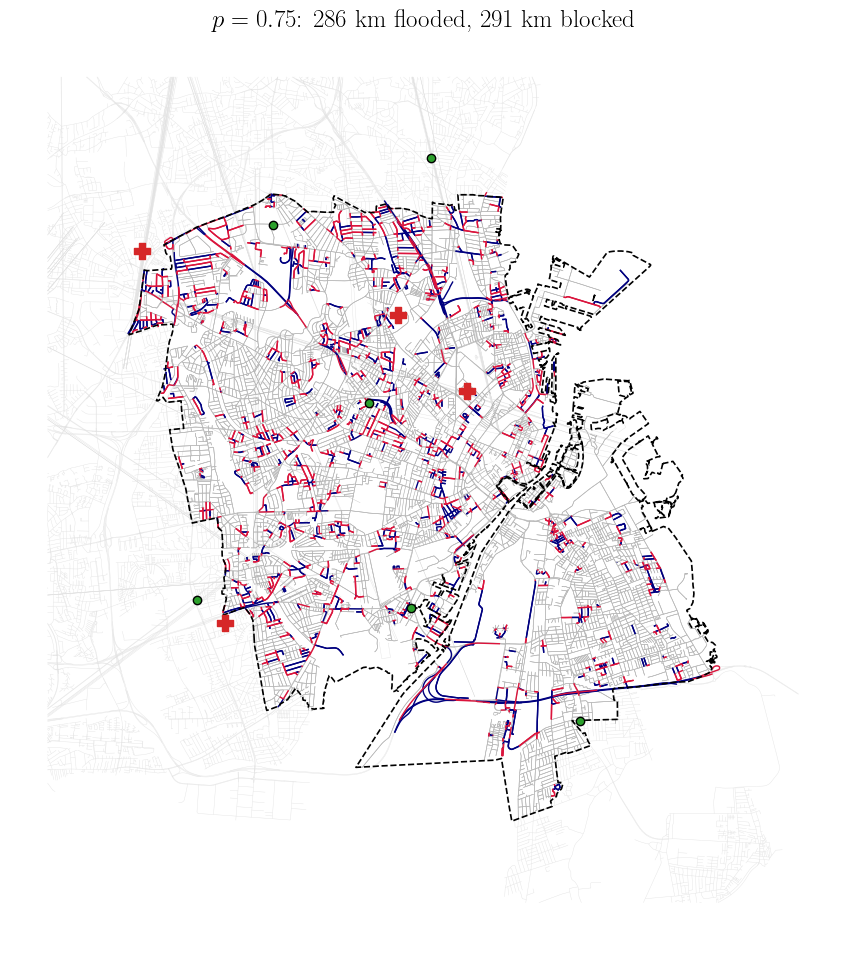}\\
        (c) $p=0.75$
    \end{minipage}
    \hfill
    \begin{minipage}{0.49\textwidth}
        \centering
        \includegraphics[trim={2.5cm 3cm 2.5cm 3.5cm},clip,width=\textwidth]{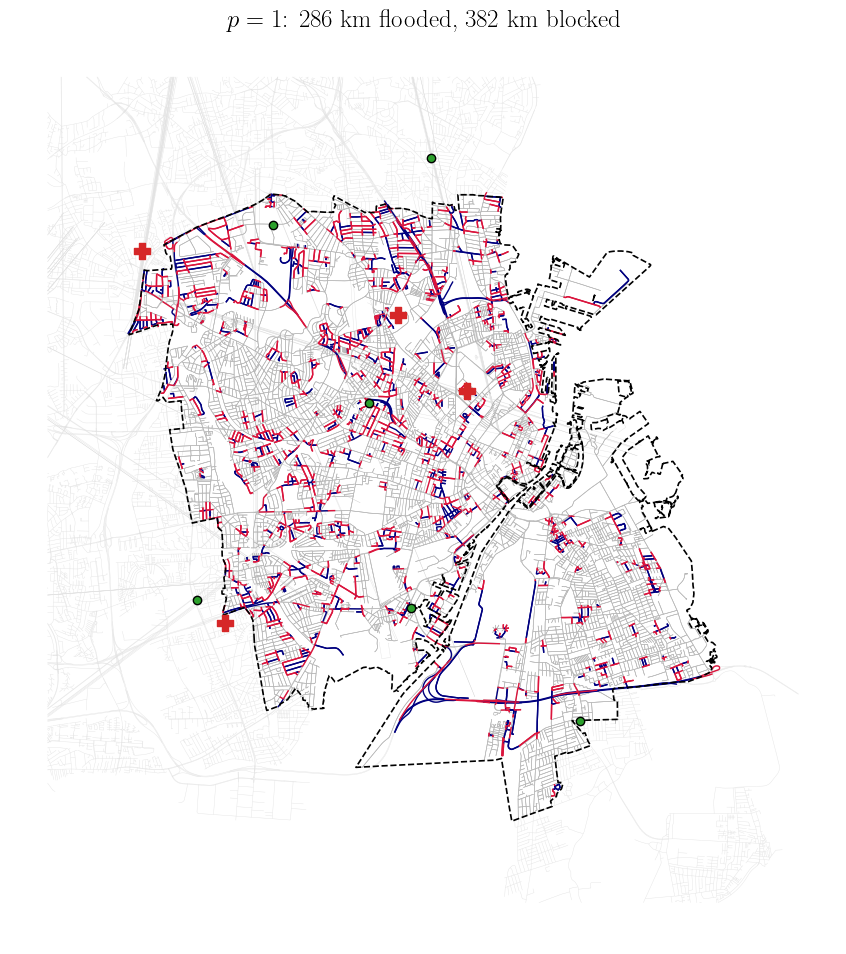}\\
        (d) $p=1.00$
    \end{minipage}\\
    \centering
    \includegraphics[trim={0cm 0cm 0cm 0cm},clip,width=.7\textwidth]{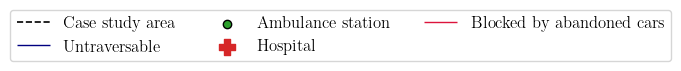}\\
    \caption{Effect of values of $p$ in the total length of roads untraversable either by direct flooding or via spillover blocks.}
    \label{fig:map_spillover_100-year}
\end{figure}

To simulate this, we began by looking at the road segments that are already untraversable due to flooding. We assume that roads connecting to already flooded segments are more likely to suffer from spillover closures and, thus, connecting segments to untraversable roads become candidates for a spillover closure. We consider that a share $p$ of these candidates is blocked, where $p$ is the probability that a road segment next to a flooded one is blocked by abandoned vehicles. Blocked segments recover together with the adjacent flooded segment. We vary $p$ from 0 (no spillover effect) to 1 (every segment adjacent to an untraversable road is blocked). \autoref{fig:spillover_untraversable_length} shows the total length of blocked roads for different values of $p$ and different rainfall events, and \autoref{fig:map_spillover_100-year} maps road closures for the 100-year rainfall event for different values of $p$.

Spillover blocking effects substantially extend the road closures caused by flooding. At the flood peak, directly flooded roads amount to 118, 272, 427 and 559 km of untraversable roads for the 1-, 10-, 100- and 1000-year events. At $p = 1$ (i.e., all connected segments to already flooded roads), the total length of untraversable roads nearly doubles to 217, 583, 890, and 1122 km. 
In practice, this creates a much more fragmented road network. For example, the amount of nodes that are unreachable rises from 0.2, 2.0, 4.9 and 7.0\% when $p=0$ to  2.3, 10.5, 26.0 and 33.3\% when $p=1$, a five to elevenfold increase for an equivalent twofold increase in total untraversable road length.

\begin{figure}[t!]
    \centering
    \includegraphics[width=0.8\textwidth]{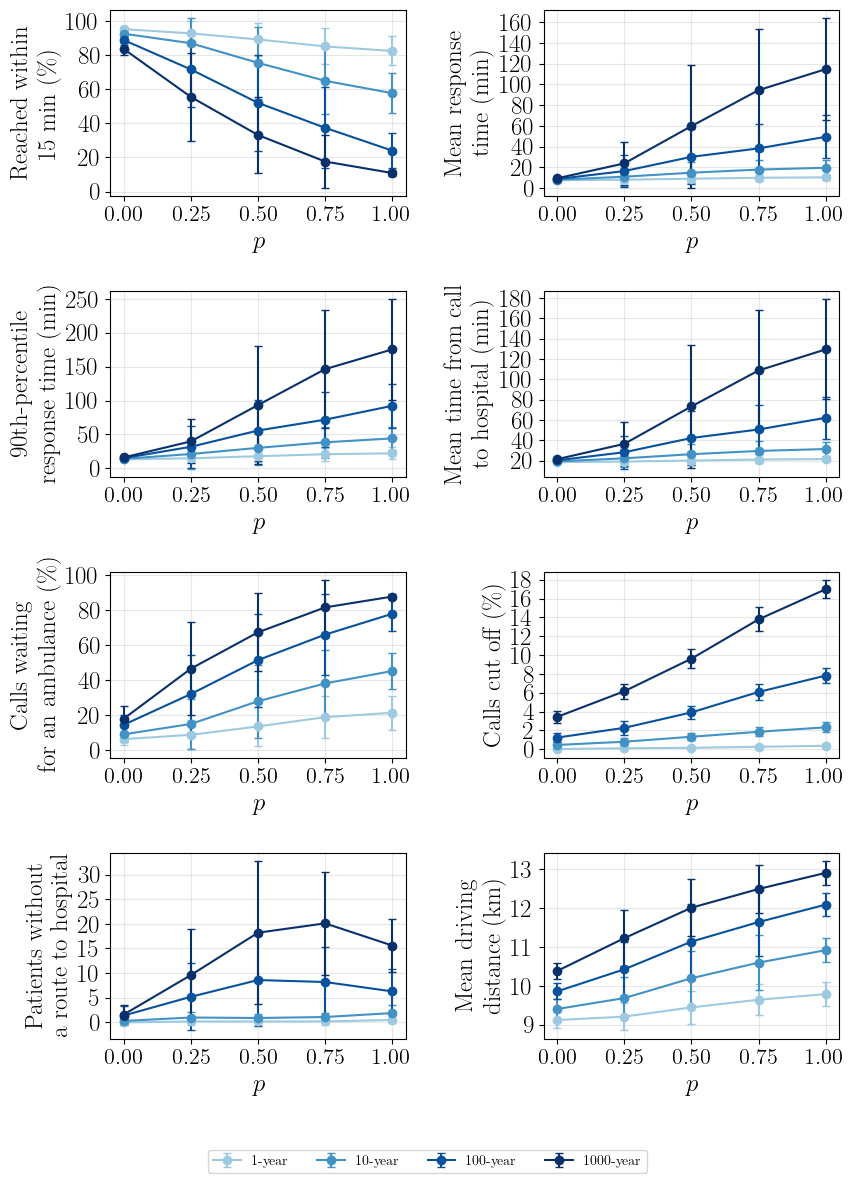}
    \caption{Emergency medical service performance against the share $p$ of road segments next to flooded roads that are blocked by abandoned vehicles, for the 1-, 10-, 100- and 1000-year events, at 64 emergency calls per hour. Values are means over ten runs; error bars show the standard deviation. }
    \label{fig:spillover_results_by_share}
\end{figure}

We now evaluate how these spillover effects translates into EMS system performance. \autoref{fig:spillover_results_by_share} shows the performance of EMS under different values of $p$ for a 64 average requests per hour for the four rainfall events (1-, 10-, 100-, and 1000-year). Overall, increasing the spillover effect considerably worsens EMS performance the more intense rainfall events are, possibly creating breakdown of the emergency medical service. Without the spillover effect, for a 1-year event, 95.1\% of calls are reached within the target operational threshold of 15 min, and, for a 1000-year event, 83.5\% of calls are reached within 15 min. Increasing the number of blocked roads lower the amount of calls that can be reached within 15 minutes considerably. For the 1- and 1000-year events, only 82.4 and 10.8\% of calls can be reached within 15 minutes with $p = 1$. Even at $p = 0.25$ (a slight spillover effect), only 71.5\% for the 100-year and 55.4\% for the 1000-year event can be reached within 15 minutes. At $p = 1$, 7.8 and 17\% of calls cannot be reached from any ambulance station during the 100- and 1000-year events. The share of calls that waits for a free ambulance also rises from 14.4 to 78\% (100-year) and from 17.9 to 87.9\% (1000-year). The mean response time grows from 8.8 to 49.5 min and from 9.5 to 114.7 min. Performance is thus greatly affected with blocked roads isolating locations, hospitals and ambulance stations, leaving ambulances unable to respond to incoming emergency requests and possibly stranded within hospitals and stations.

\subsection{Climate adaptation scenarios} \label{sec:actions_results}

Next, we look at how different adaptation scenarios would impact EMS performance. Here, we focus on three climate adaptation solutions: Bioretention planters (BP), Porous Asphalt (PA), and Pervious Concrete (PC). All three solutions are typically designed to capture runoff water and, therefore, decrease the amount of standing water on roads. Each solution has different characteristics and can only be applied to certain road typologies, as described in \autoref{app:adaptation_scenarios}. Using the adapted MAAT integrated simulator allows for adaptation solutions to be directly integrated within the flood-transport simulation, enabling the evaluation of the effects of mitigating actions on the EMS performance. As such, for each rainfall event, demand level, and adaptation scenario, we re-run our simulations and evaluate how the EMS performs across each scenario. Again, we run ten individual runs and report averaged results across the random seeds.

\begin{figure}[t!]
    \centering
    \begin{minipage}{0.49\textwidth}
        \centering 
        \includegraphics[trim={1cm 1cm 0.5cm 1cm},clip,width=\textwidth]{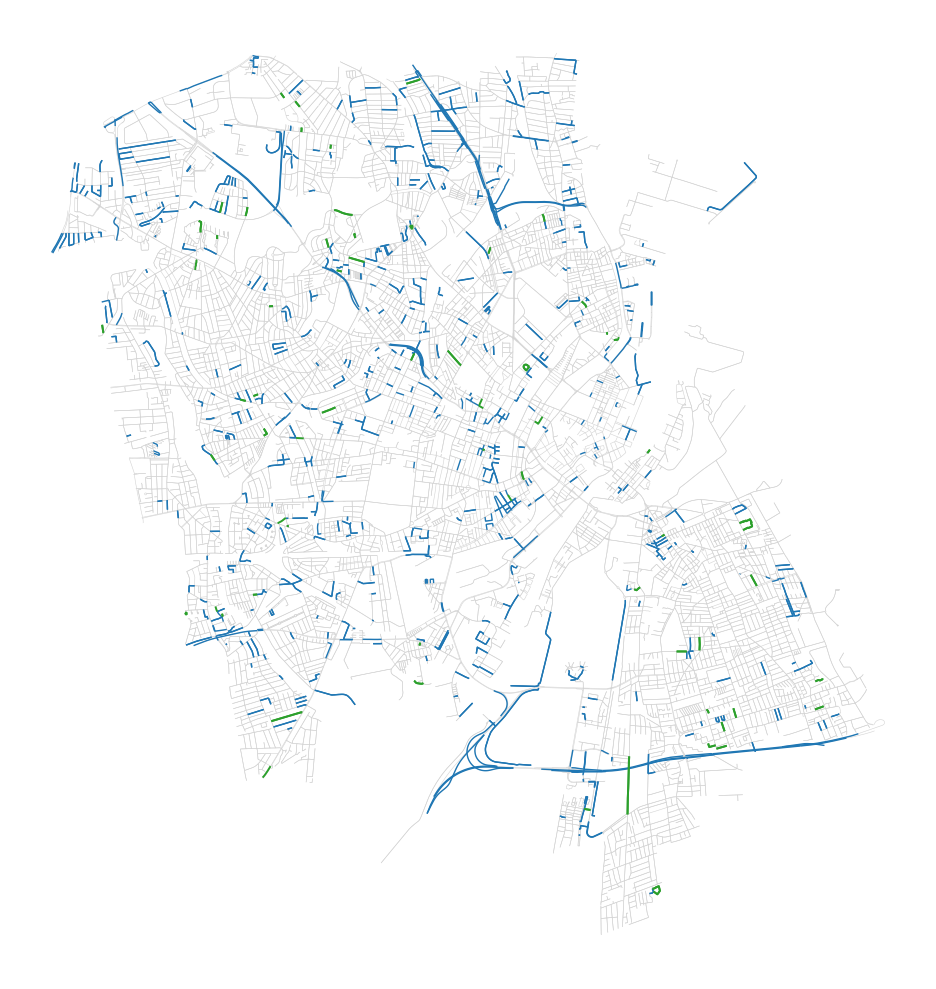}\\
        (a) BP
    \end{minipage}
    \hfill
    \begin{minipage}{0.49\textwidth}
        \centering
        \includegraphics[trim={1cm 1cm 0.5cm 1cm},clip,width=\textwidth]{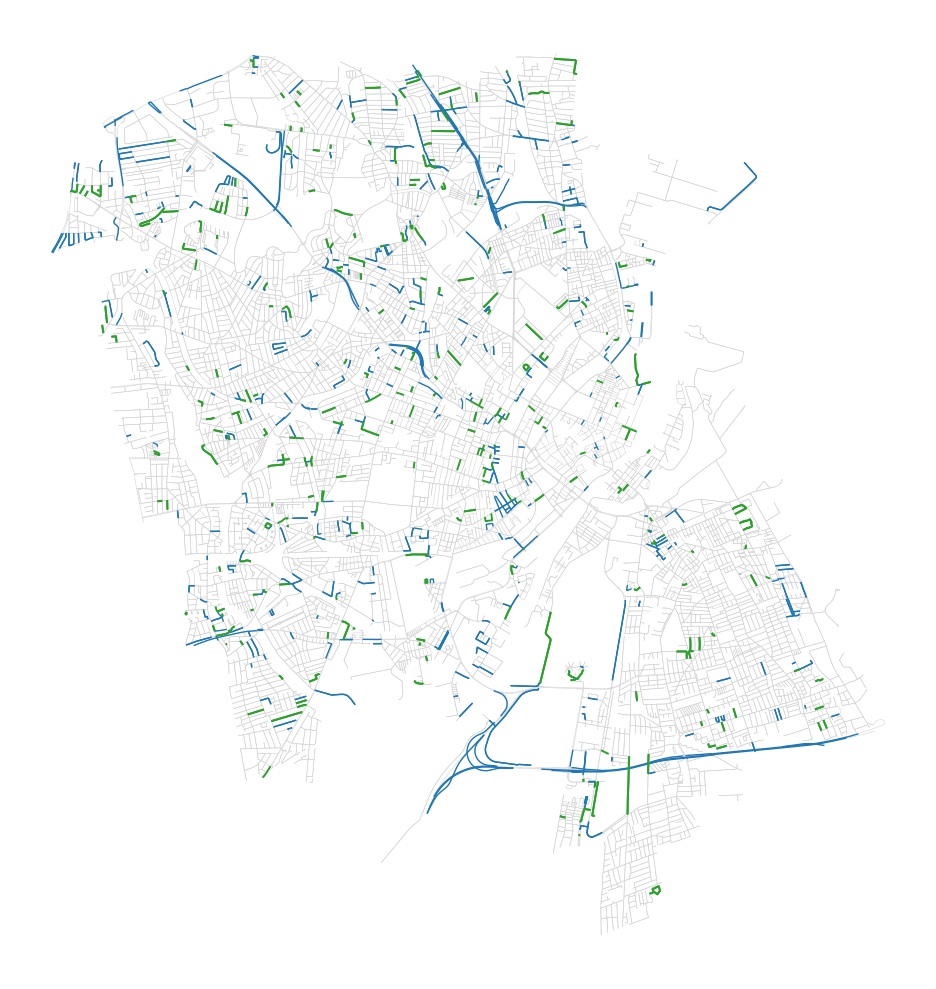}\\
        (b) PA
    \end{minipage}
    \hfill
    \vspace{12pt}
    \hfill
    \begin{minipage}{0.49\textwidth}
        \centering
        \includegraphics[trim={1cm 1cm 0.5cm 1cm},clip,width=\textwidth]{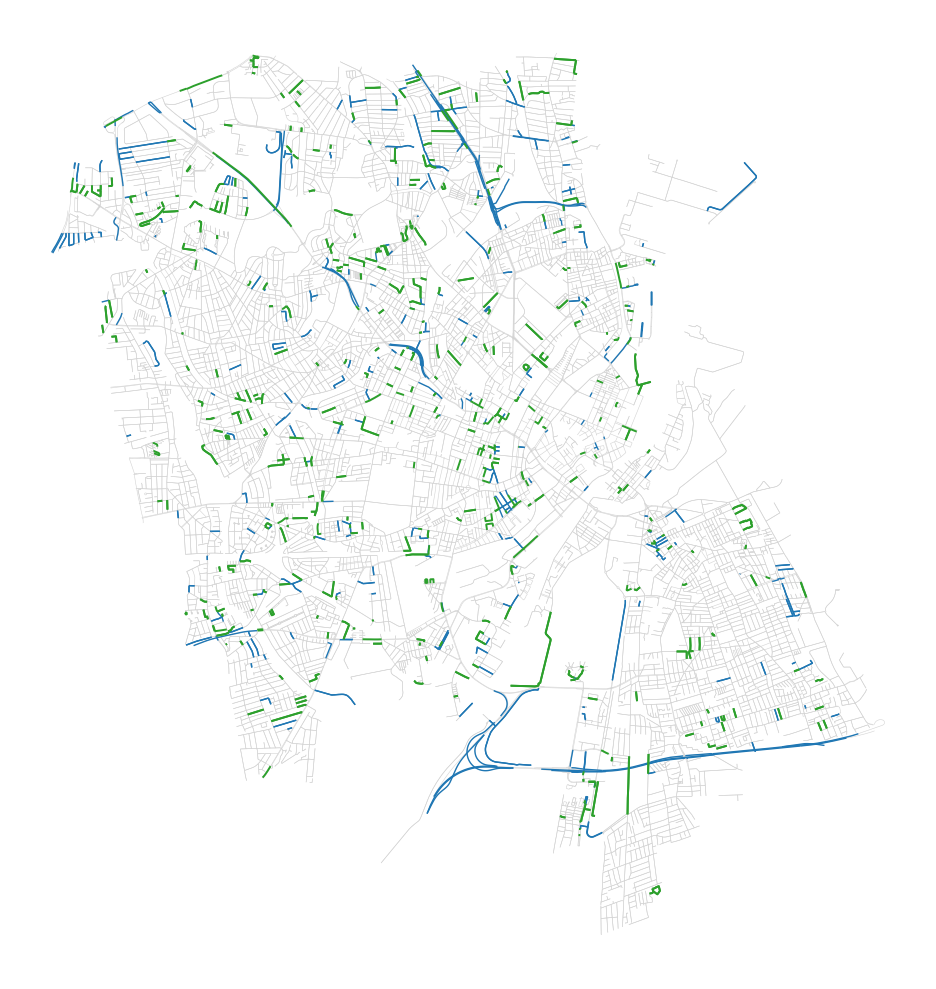}\\
        (c) PC
    \end{minipage}
    \hfill
    \centering
    \includegraphics[trim={0cm 0cm 0cm 0cm},clip,width=.7\textwidth]{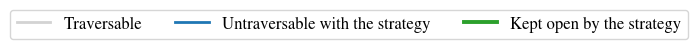}\\
    \caption{Untraversable roads (blue) that become passable (green) under different adaptation scenarios for a 100-year rainfall event.}
    \label{fig:adaptation_untraversable}
\end{figure}

\autoref{fig:adaptation_untraversable} shows the road segments that become traversable under each adaptation scenario for a 100-year event. For the BP scenario, 27.4 km of completely flooded roads become passable, with 114.9 and 173.1 km for the PA and PC, respectively. Again under a 100-year event, we see an absolute decrease in the number of road segments with any standing water from 7287, when no adaptation is considered, to 6286, 3858, and 3171 for BP, PA, and PC adaptation scenarios, meaning that adaptation not only reduces the number of roads with any standing water in them, but also enables ambulances to reach a greater geographic area and make use of passable roads.

These impacts translate into meaningful EMS performance increases compared to the no adaptation scenario as not only do more links become available for routing but also lower water levels correspond to shorter driving times across flooded links. \autoref{tab:adaptation_strategies} presents the EMS performance for the 1-, 10-, and 100-year events at an average of 64 requests per hour.
For the 1-year event, the 3 adaptation scenarios are identical to the no-flood and no-adaptation baselines, so the solutions make no measurable impact. However, with increasing rainfall intensity, the three adaptation scenarios begin to outperform the no-adaption scenario. For the 100-year event, the share of calls reached within 15 minutes falls from 95.4\,\% without flooding to 88.8\,\% without adaptation. With PC, 93.5\,\% of calls are reached within 15 minutes, compared to 91.6\,\% for PA and 89.8\,\% for BP. The mean response time follows the same order of improvement in performance for the three adaptation solutions: 8 min with PC, 8.3 min for PA, 8.6 min for BP, and 8.8 min without adaptation. As a whole, between the three adaptation measures, PC exhibits the highest improvement in EMS performance versus a no-adaptation scenario, followed by the PA and the BP. Trends are remarkably constant across indicators and adaptation scenario, with BP constantly underperforming PC and PA guaranteeing the lowest waiting time, cut offs and missing routes to the hospital. Still, \autoref{tab:adaptation_strategies} is again a snapshot of the whole day, with the flood peak hours expected to magnify these trends and the performance drops due to flooding. \autoref{tab:ems_strategies_10to14h} reports the same metrics between 10:00 and 14:00, during which already during the 1 year event small differences in EMS performance emerge. Still, PC again outperforms, guaranteeing performance indicators barely lower than achievable with no flood. For a 100-year event, for example, PC results in an increase in mean response time of 1.02 minutes (a 13\,\% increase against 40\,\% with no adaptation when compared to the not flooded baseline). The percentage of requests waiting for an ambulance is also greatly reduced with PC, reflecting the increased speed that the emergency vehicles can drive at. This is confirmed by the mean driving distance, that instead does not change as widely across scenarios. PC is also the only adaptation measure that results in no requests without a route to the hospital.

\begin{table}[tbp]
\centering
\caption{Emergency medical service performance under each adaptation strategy for rainfall events with 1-, 10-, and 100-year return periods. ``No flood'' corresponds to a scenario without rain. Values are means over 10 runs $\pm$ standard deviation.}
\label{tab:adaptation_strategies}
{\small
\begin{tabular}{lrrrrr}
\toprule
\textbf{Indicator} & \begin{tabular}[b]{@{}c@{}}\textbf{No}\\\textbf{flood}\end{tabular} & \begin{tabular}[b]{@{}c@{}}\textbf{No}\\\textbf{adaptation}\end{tabular} & \begin{tabular}[b]{@{}c@{}}\textbf{Bioretention}\\\textbf{planters}\end{tabular} & \begin{tabular}[b]{@{}c@{}}\textbf{Porous}\\\textbf{asphalt}\end{tabular} & \begin{tabular}[b]{@{}c@{}}\textbf{Pervious}\\\textbf{concrete}\end{tabular} \\
\midrule
\multicolumn{6}{l}{\textit{\textbf{1-year event}}} \\
Reached within 15 min (\%) & 95.44{\footnotesize\,$\pm$\,0.95} & 95.12{\footnotesize\,$\pm$\,1.14} & 95.22{\footnotesize\,$\pm$\,1.15} & 95.26{\footnotesize\,$\pm$\,0.98} & 95.43{\footnotesize\,$\pm$\,0.98} \\
Mean response time (min) & 7.63{\footnotesize\,$\pm$\,0.18} & 7.67{\footnotesize\,$\pm$\,0.20} & 7.63{\footnotesize\,$\pm$\,0.18} & 7.65{\footnotesize\,$\pm$\,0.20} & 7.61{\footnotesize\,$\pm$\,0.20} \\
P90 response time (min) & 13.28{\footnotesize\,$\pm$\,0.43} & 13.27{\footnotesize\,$\pm$\,0.42} & 13.17{\footnotesize\,$\pm$\,0.45} & 13.23{\footnotesize\,$\pm$\,0.41} & 13.13{\footnotesize\,$\pm$\,0.38} \\
Time from call to hospital (min) & 18.53{\footnotesize\,$\pm$\,0.26} & 18.61{\footnotesize\,$\pm$\,0.29} & 18.55{\footnotesize\,$\pm$\,0.27} & 18.56{\footnotesize\,$\pm$\,0.28} & 18.51{\footnotesize\,$\pm$\,0.27} \\
Waiting for an ambulance (\%) & 6.10{\footnotesize\,$\pm$\,3.49} & 6.19{\footnotesize\,$\pm$\,3.31} & 6.01{\footnotesize\,$\pm$\,3.32} & 6.20{\footnotesize\,$\pm$\,3.36} & 5.92{\footnotesize\,$\pm$\,3.30} \\
Cut off by flooding (\%) & 0.00{\footnotesize\,$\pm$\,0.00} & 0.02{\footnotesize\,$\pm$\,0.04} & 0.02{\footnotesize\,$\pm$\,0.04} & 0.02{\footnotesize\,$\pm$\,0.04} & 0.02{\footnotesize\,$\pm$\,0.04} \\
Without a route to hospital & 0.0{\footnotesize\,$\pm$\,0.0} & 0.0{\footnotesize\,$\pm$\,0.0} & 0.0{\footnotesize\,$\pm$\,0.0} & 0.0{\footnotesize\,$\pm$\,0.0} & 0.0{\footnotesize\,$\pm$\,0.0} \\
Mean driving distance (km) & 9.12{\footnotesize\,$\pm$\,0.20} & 9.12{\footnotesize\,$\pm$\,0.20} & 9.09{\footnotesize\,$\pm$\,0.19} & 9.11{\footnotesize\,$\pm$\,0.19} & 9.09{\footnotesize\,$\pm$\,0.19} \\
\midrule
\multicolumn{6}{l}{\textit{\textbf{10-year event}}} \\
Reached within 15 min (\%) & 95.44{\footnotesize\,$\pm$\,0.95} & 92.49{\footnotesize\,$\pm$\,2.07} & 92.99{\footnotesize\,$\pm$\,2.22} & 93.84{\footnotesize\,$\pm$\,1.71} & 94.84{\footnotesize\,$\pm$\,1.49} \\
Mean response time (min) & 7.63{\footnotesize\,$\pm$\,0.18} & 8.11{\footnotesize\,$\pm$\,0.34} & 8.08{\footnotesize\,$\pm$\,0.37} & 7.89{\footnotesize\,$\pm$\,0.32} & 7.77{\footnotesize\,$\pm$\,0.25} \\
P90 response time (min) & 13.28{\footnotesize\,$\pm$\,0.43} & 13.99{\footnotesize\,$\pm$\,0.68} & 13.98{\footnotesize\,$\pm$\,0.84} & 13.63{\footnotesize\,$\pm$\,0.65} & 13.37{\footnotesize\,$\pm$\,0.54} \\
Time from call to hospital (min) & 18.53{\footnotesize\,$\pm$\,0.26} & 19.27{\footnotesize\,$\pm$\,0.43} & 19.22{\footnotesize\,$\pm$\,0.43} & 18.94{\footnotesize\,$\pm$\,0.40} & 18.75{\footnotesize\,$\pm$\,0.33} \\
Waiting for an ambulance (\%) & 6.10{\footnotesize\,$\pm$\,3.49} & 8.92{\footnotesize\,$\pm$\,4.11} & 9.05{\footnotesize\,$\pm$\,4.51} & 7.48{\footnotesize\,$\pm$\,3.96} & 6.91{\footnotesize\,$\pm$\,3.60} \\
Cut off by flooding (\%) & 0.00{\footnotesize\,$\pm$\,0.00} & 0.46{\footnotesize\,$\pm$\,0.28} & 0.40{\footnotesize\,$\pm$\,0.25} & 0.21{\footnotesize\,$\pm$\,0.17} & 0.14{\footnotesize\,$\pm$\,0.13} \\
Without a route to hospital & 0.0{\footnotesize\,$\pm$\,0.0} & 0.3{\footnotesize\,$\pm$\,0.7} & 0.2{\footnotesize\,$\pm$\,0.4} & 0.2{\footnotesize\,$\pm$\,0.4} & 0.3{\footnotesize\,$\pm$\,0.5} \\
Mean driving distance (km) & 9.12{\footnotesize\,$\pm$\,0.20} & 9.40{\footnotesize\,$\pm$\,0.26} & 9.39{\footnotesize\,$\pm$\,0.24} & 9.26{\footnotesize\,$\pm$\,0.24} & 9.19{\footnotesize\,$\pm$\,0.22} \\
\midrule
\multicolumn{6}{l}{\textit{\textbf{100-year event}}} \\
Reached within 15 min (\%) & 95.44{\footnotesize\,$\pm$\,0.95} & 88.78{\footnotesize\,$\pm$\,3.17} & 89.84{\footnotesize\,$\pm$\,2.24} & 91.60{\footnotesize\,$\pm$\,1.92} & 93.48{\footnotesize\,$\pm$\,1.31} \\
Mean response time (min) & 7.63{\footnotesize\,$\pm$\,0.18} & 8.80{\footnotesize\,$\pm$\,0.41} & 8.60{\footnotesize\,$\pm$\,0.32} & 8.28{\footnotesize\,$\pm$\,0.37} & 8.00{\footnotesize\,$\pm$\,0.28} \\
P90 response time (min) & 13.28{\footnotesize\,$\pm$\,0.43} & 15.10{\footnotesize\,$\pm$\,1.11} & 14.75{\footnotesize\,$\pm$\,0.84} & 14.19{\footnotesize\,$\pm$\,0.83} & 13.69{\footnotesize\,$\pm$\,0.55} \\
Time from call to hospital (min) & 18.53{\footnotesize\,$\pm$\,0.26} & 20.33{\footnotesize\,$\pm$\,0.46} & 20.07{\footnotesize\,$\pm$\,0.37} & 19.60{\footnotesize\,$\pm$\,0.44} & 19.20{\footnotesize\,$\pm$\,0.37} \\
Waiting for an ambulance (\%) & 6.10{\footnotesize\,$\pm$\,3.49} & 14.40{\footnotesize\,$\pm$\,5.55} & 12.86{\footnotesize\,$\pm$\,4.76} & 11.48{\footnotesize\,$\pm$\,4.78} & 8.77{\footnotesize\,$\pm$\,4.02} \\
Cut off by flooding (\%) & 0.00{\footnotesize\,$\pm$\,0.00} & 1.24{\footnotesize\,$\pm$\,0.52} & 1.15{\footnotesize\,$\pm$\,0.51} & 0.68{\footnotesize\,$\pm$\,0.33} & 0.48{\footnotesize\,$\pm$\,0.27} \\
Without a route to hospital & 0.0{\footnotesize\,$\pm$\,0.0} & 1.4{\footnotesize\,$\pm$\,1.9} & 1.3{\footnotesize\,$\pm$\,1.8} & 0.8{\footnotesize\,$\pm$\,0.9} & 0.2{\footnotesize\,$\pm$\,0.4} \\
Mean driving distance (km) & 9.12{\footnotesize\,$\pm$\,0.20} & 9.86{\footnotesize\,$\pm$\,0.21} & 9.81{\footnotesize\,$\pm$\,0.22} & 9.64{\footnotesize\,$\pm$\,0.25} & 9.45{\footnotesize\,$\pm$\,0.25} \\
\bottomrule
\end{tabular}
}
\end{table}

\begin{table}[htbp]
\centering
\caption{
Emergency medical service performance under each adaptation strategy during the 10:00--14:00 period with 1-, 10-, and 100-year return periods. ``No flood'' corresponds to a scenario without rain. Values are means over 10 runs $\pm$ standard deviation.}
\label{tab:ems_strategies_10to14h}
{\small
\begin{tabular}{lrrrrr}
\toprule
\textbf{Indicator} & \begin{tabular}[b]{@{}c@{}}\textbf{No}\\\textbf{flood}\end{tabular} & \begin{tabular}[b]{@{}c@{}}\textbf{No}\\\textbf{adaptation}\end{tabular} & \begin{tabular}[b]{@{}c@{}}\textbf{Bioretention}\\\textbf{planters}\end{tabular} & \begin{tabular}[b]{@{}c@{}}\textbf{Porous}\\\textbf{asphalt}\end{tabular} & \begin{tabular}[b]{@{}c@{}}\textbf{Pervious}\\\textbf{concrete}\end{tabular} \\
\midrule
\multicolumn{6}{l}{\textit{\textbf{1-year event}}} \\
Reached within 15 min (\%) & 94.93{\footnotesize\,$\pm$\,2.53} & 93.19{\footnotesize\,$\pm$\,2.96} & 93.82{\footnotesize\,$\pm$\,2.59} & 94.23{\footnotesize\,$\pm$\,2.65} & 94.84{\footnotesize\,$\pm$\,2.53} \\
Mean response time (min) & 7.88{\footnotesize\,$\pm$\,0.69} & 8.16{\footnotesize\,$\pm$\,0.67} & 8.06{\footnotesize\,$\pm$\,0.59} & 7.94{\footnotesize\,$\pm$\,0.64} & 7.87{\footnotesize\,$\pm$\,0.62} \\
P90 response time (min) & 13.29{\footnotesize\,$\pm$\,1.24} & 13.70{\footnotesize\,$\pm$\,1.40} & 13.51{\footnotesize\,$\pm$\,1.27} & 13.39{\footnotesize\,$\pm$\,1.21} & 13.20{\footnotesize\,$\pm$\,1.14} \\
Time from call to hospital (min) & 18.79{\footnotesize\,$\pm$\,0.87} & 19.20{\footnotesize\,$\pm$\,0.83} & 19.07{\footnotesize\,$\pm$\,0.76} & 18.92{\footnotesize\,$\pm$\,0.81} & 18.82{\footnotesize\,$\pm$\,0.81} \\
Waiting for an ambulance (\%) & 8.65{\footnotesize\,$\pm$\,8.76} & 9.99{\footnotesize\,$\pm$\,9.21} & 9.67{\footnotesize\,$\pm$\,9.43} & 9.16{\footnotesize\,$\pm$\,9.85} & 8.49{\footnotesize\,$\pm$\,9.42} \\
Cut off by flooding (\%) & 0.00{\footnotesize\,$\pm$\,0.00} & 0.00{\footnotesize\,$\pm$\,0.00} & 0.00{\footnotesize\,$\pm$\,0.00} & 0.00{\footnotesize\,$\pm$\,0.00} & 0.00{\footnotesize\,$\pm$\,0.00} \\
Without a route to hospital & 0.0{\footnotesize\,$\pm$\,0.0} & 0.0{\footnotesize\,$\pm$\,0.0} & 0.0{\footnotesize\,$\pm$\,0.0} & 0.0{\footnotesize\,$\pm$\,0.0} & 0.0{\footnotesize\,$\pm$\,0.0} \\
Mean driving distance (km) & 9.23{\footnotesize\,$\pm$\,0.59} & 9.34{\footnotesize\,$\pm$\,0.57} & 9.27{\footnotesize\,$\pm$\,0.53} & 9.23{\footnotesize\,$\pm$\,0.56} & 9.18{\footnotesize\,$\pm$\,0.57} \\
\midrule
\multicolumn{6}{l}{\textit{\textbf{10-year event}}} \\
Reached within 15 min (\%) & 94.93{\footnotesize\,$\pm$\,2.53} & 85.12{\footnotesize\,$\pm$\,7.62} & 86.28{\footnotesize\,$\pm$\,7.26} & 89.92{\footnotesize\,$\pm$\,5.69} & 93.02{\footnotesize\,$\pm$\,3.83} \\
Mean response time (min) & 7.88{\footnotesize\,$\pm$\,0.69} & 9.62{\footnotesize\,$\pm$\,1.29} & 9.53{\footnotesize\,$\pm$\,1.30} & 8.79{\footnotesize\,$\pm$\,1.15} & 8.32{\footnotesize\,$\pm$\,0.90} \\
P90 response time (min) & 13.29{\footnotesize\,$\pm$\,1.24} & 15.66{\footnotesize\,$\pm$\,2.00} & 15.63{\footnotesize\,$\pm$\,2.01} & 14.45{\footnotesize\,$\pm$\,1.86} & 13.69{\footnotesize\,$\pm$\,1.56} \\
Time from call to hospital (min) & 18.79{\footnotesize\,$\pm$\,0.87} & 21.43{\footnotesize\,$\pm$\,1.45} & 21.25{\footnotesize\,$\pm$\,1.43} & 20.25{\footnotesize\,$\pm$\,1.30} & 19.50{\footnotesize\,$\pm$\,1.09} \\
Waiting for an ambulance (\%) & 8.65{\footnotesize\,$\pm$\,8.76} & 20.09{\footnotesize\,$\pm$\,15.24} & 20.41{\footnotesize\,$\pm$\,16.17} & 13.87{\footnotesize\,$\pm$\,13.02} & 11.94{\footnotesize\,$\pm$\,10.68} \\
Cut off by flooding (\%) & 0.00{\footnotesize\,$\pm$\,0.00} & 1.59{\footnotesize\,$\pm$\,0.99} & 1.43{\footnotesize\,$\pm$\,1.01} & 0.72{\footnotesize\,$\pm$\,0.66} & 0.52{\footnotesize\,$\pm$\,0.45} \\
Without a route to hospital & 0.0{\footnotesize\,$\pm$\,0.0} & 0.1{\footnotesize\,$\pm$\,0.3} & 0.0{\footnotesize\,$\pm$\,0.0} & 0.0{\footnotesize\,$\pm$\,0.0} & 0.2{\footnotesize\,$\pm$\,0.4} \\
Mean driving distance (km) & 9.23{\footnotesize\,$\pm$\,0.59} & 10.33{\footnotesize\,$\pm$\,0.80} & 10.29{\footnotesize\,$\pm$\,0.80} & 9.79{\footnotesize\,$\pm$\,0.70} & 9.49{\footnotesize\,$\pm$\,0.66} \\
\midrule
\multicolumn{6}{l}{\textit{\textbf{100-year event}}} \\
Reached within 15 min (\%) & 94.93{\footnotesize\,$\pm$\,2.53} & 76.39{\footnotesize\,$\pm$\,11.26} & 79.62{\footnotesize\,$\pm$\,8.48} & 83.97{\footnotesize\,$\pm$\,7.95} & 89.38{\footnotesize\,$\pm$\,5.22} \\
Mean response time (min) & 7.88{\footnotesize\,$\pm$\,0.69} & 11.02{\footnotesize\,$\pm$\,1.73} & 10.47{\footnotesize\,$\pm$\,1.28} & 9.70{\footnotesize\,$\pm$\,1.36} & 8.90{\footnotesize\,$\pm$\,1.02} \\
P90 response time (min) & 13.29{\footnotesize\,$\pm$\,1.24} & 17.73{\footnotesize\,$\pm$\,2.88} & 16.85{\footnotesize\,$\pm$\,2.45} & 15.95{\footnotesize\,$\pm$\,2.54} & 14.49{\footnotesize\,$\pm$\,1.75} \\
Time from call to hospital (min) & 18.79{\footnotesize\,$\pm$\,0.87} & 23.49{\footnotesize\,$\pm$\,1.84} & 22.84{\footnotesize\,$\pm$\,1.39} & 21.73{\footnotesize\,$\pm$\,1.52} & 20.66{\footnotesize\,$\pm$\,1.19} \\
Waiting for an ambulance (\%) & 8.65{\footnotesize\,$\pm$\,8.76} & 33.80{\footnotesize\,$\pm$\,22.74} & 28.61{\footnotesize\,$\pm$\,18.87} & 25.02{\footnotesize\,$\pm$\,19.09} & 18.12{\footnotesize\,$\pm$\,13.72} \\
Cut off by flooding (\%) & 0.00{\footnotesize\,$\pm$\,0.00} & 3.75{\footnotesize\,$\pm$\,1.46} & 3.48{\footnotesize\,$\pm$\,1.35} & 2.17{\footnotesize\,$\pm$\,0.98} & 1.55{\footnotesize\,$\pm$\,0.96} \\
Without a route to hospital & 0.0{\footnotesize\,$\pm$\,0.0} & 0.7{\footnotesize\,$\pm$\,1.3} & 0.6{\footnotesize\,$\pm$\,1.1} & 0.1{\footnotesize\,$\pm$\,0.3} & 0.0{\footnotesize\,$\pm$\,0.0} \\
Mean driving distance (km) & 9.23{\footnotesize\,$\pm$\,0.59} & 11.29{\footnotesize\,$\pm$\,0.72} & 11.17{\footnotesize\,$\pm$\,0.64} & 10.76{\footnotesize\,$\pm$\,0.76} & 10.26{\footnotesize\,$\pm$\,0.70} \\
\bottomrule
\end{tabular}
}
\end{table}

\section{Discussion}
\label{sec:discussion}
Our results show how an integrated simulation architecture such as MAAT can be used to evaluate the impact of rainfall flooding on EMS services and quantify the effects of climate adaptation solutions. None of the results reported in Section~\ref{sec:results} would be achievable without all the modeling elements reported in Fig.~\ref{fig:met_iam}. These results are of high relevance to policy-makers and public authorities as they allow one to estimate how current targets may be realized and for which type of events they may be maintained. For the Copenhagen region, for example, we see how return events of 10 years and above make the 95\% target (of requests reached within 15 min) that was set in 2021 \citep{region2021dk} not reachable with the current fleet (\autoref{tab:adaptation_strategies}) under increased demand levels. Likewise, our framework allows the analysis of which adaptation measure mitigates rainfall events more effectively, with the PC solution just a few percentage points short of the 95\% target for a 10 year return event and an average of 93.48\% requests reached within 15 minutes during a 100-year return event. Quantifying the provided performance metrics does not only allow to compare different adaptation measures, it allows one to carry out a proper cost benefit analysis aimed at selecting the right adaptation measure (or a mix of measures) and their placement across the network. It is intuitive in fact that, should one not have budgeting constraints, adopting PC across the network would yield the best results in terms of EMS performance. In real cases though, budget is a constraint and the design of the adaptation measure becomes crucial in deciding where to apply it. The provided results should allow this type of analysis.

It is also important to comment on the achieved results. The 15 minutes threshold is an operational upper boundary but the survival rate is tied to the response time and the time from call to the hospital. Thus, reducing these indicators while minimizing unreachable emergency requests has real world implications that go beyond the economic considerations. 

Aggregate statistics do not provide the full picture, as the results for Copenhagen include worst case scenarios such as routes blocked by abandoned vehicles, infrastructural damages and exogenous blockages (e.g., fallen trees). In these cases, up to 10 reachable requests could be physically separated from the hospitals in a 100-year return period rainfall event, with no route connecting them (\autoref{fig:spillover_results_by_share}). Similarly, these spillover effects may delay ambulance dispatching for nearly 40\% of emergency requests in a 10-year return event (calls waiting for an ambulance). The results from MAAT highlight another vulnerability as well, as from \autoref{fig:spillover_results_by_share} it appears that ignoring secondary closures triggered by the flooding events may lead to a severe underestimation of the EMS degradation. These results broadly align with the insight provided by \autoref{tab:adaptation_strategies} where response time and time to the hospital increase with driving distance, as delays are mostly caused by link closures and rerouting due to high water levels. This suggests that network connectivity may become a fundamental constraint, not captured without the joint simulation of flood propagation and graph connectivity. The persistence of unserved zones in flood-disconnected sub-networks and of overtime (>15 min) zones points to two further vulnerabilities related with the distribution of ambulance stations and the resilience of areas whose connectivity relies on few key road segments.

Altogether, these findings have direct policy relevance. Standard EMS literature has, for the most part, focused on dispatch algorithms and fleet sizing. The results here presented suggest that, under rainfall and consequent flood disruption, strategic station positioning and measures aimed at network resilience in peripheral areas may yield important improvements that cannot be resolved by pure dispatching improvements. 

Still, this work has some limitations that should be addressed in future work. First, the 15-minute temporal discretization offers a compromise balance between computational tractability and flood dynamics. However, it treats travel times as static within each 15-minute period and ignores possible congestion effects separated from the flooding effects. In addition, the proposed dispatching heuristic does not result in a global optimum as it assumes a minimum amount of information about future requests. Thus, the dispatching algorithm itself could be expanded to match with state-of-the-art MIP solutions or to include predictive relocation strategies, even though shorter service times may overestimate the performance of the real EMS services in Copenhagen \citep{region2021dk, benchmark2024dk}. Finally, the generation of secondary closures due to abandoned vehicles, damaged infrastructure or other exogenous causes, should be further explored and incorporated in the modeling framework, as the results suggest the distribution of $p$ road segments may yield the greatest influence on the EMS performance.

\section{Conclusions}
\label{sec:conclusions}
This paper presented an integrated simulation framework for ambulance dispatching under urban flooding, coupling a time-dependent flood simulator, transport simulator, and a MIP-inspired sequential dispatching heuristic. Applied to Copenhagen, the framework shows that the impact of pluvial flooding on EMS grows with rainfall intensity and concentrates in the peak flood hours. At current demand levels, the share of calls reached within 15 minutes during a 1000-year event falls from 100\% to 96.3\% over the day and to 91.8\% during peak flooding, with mean response times rising by about 40\% and remaining above baseline for up to eleven hours after the rain stops. Even at this demand, some requests are structurally cut off from the network (up to 7.3\% during the flood peak), a failure that neither additional ambulances nor improved dispatching can resolve. Under higher demand, the fleet approaches its capacity between 48 and 64 calls per hour, and flooding amplifies the share of calls waiting for a free ambulance (from 6.1\% to 17.9\% at 64 calls per hour in a 1000-year event).

Secondary closures caused by abandoned vehicles emerge as a critical source of vulnerability. Blocking roads adjacent to flooded segments nearly doubles the length of untraversable roads but increases the share of unreachable nodes five- to elevenfold, and can lead to a near breakdown of the service, with only 10.8\% of calls reached within 15 minutes in the most extreme scenario. Conversely, adaptation measures that reduce standing water on roads translate into measurable EMS improvements. From the analysed solutions, pervious concrete performs best, raising the share of calls reached within 15 minutes in a 100-year event from 88.8\% to 93.5\% over the day and from 76.4\% to 89.4\% during peak flooding. Together, these findings highlight a need to shift the focus from improving dispatching algorithms and fleet sizing towards network resilience, station placement, and flood mitigation policies.

Future work should (i) refine the temporal resolution of the simulation and account for traffic congestion alongside flood effects; (ii) benchmark the heuristic against optimisation-based dispatching and predictive relocation strategies; (iii) ground the modelling of secondary closures in empirical evidence, given their large influence on EMS performance; and (iv) couple the framework with cost-benefit analysis to optimise the type, mix, and placement of adaptation measures across the network.

\begin{creditsection}
\textbf{Yunxuan Li:} Conceptualization, Methodology, Software, Formal analysis, Investigation, Writing – original draft 
\textbf{Miguel Costa:} Data curation, Methodology, Software, Formal analysis, Investigation, Writing – review \& editing, Visualization 
\textbf{Serio Agriesti:}  Conceptualization, Methodology, Investigation, Writing – review \& editing, Supervision
\textbf{Francisco C. Pereira:}  Conceptualization, Supervision, Writing – review \& editing, Funding acquisition, Project administration.
\end{creditsection}

\begin{datasection}
All data, code, and materials are available at \textit{[Link to be added in camera-ready version]}.
\end{datasection}

\begin{conflitssection}
The authors declare that they have no known competing financial interests or personal relationships that could have appeared to influence the work reported in this paper.
\end{conflitssection}

\begin{acksection}
This work was supported by Villum Fonden grant VIL57387 and Novo Nordisk Foundation grant NNF23OC0085356.
\end{acksection}

\section*{Generative AI and AI-assisted technologies in the manuscript preparation process}
During the preparation of this submission, the authors used Claude (Sonnet 4.6) to assist in improving readability and language and Claude Code (Opus 5.5) to assist in coding part of the experiments. The authors reviewed the results and take full responsibility for the content.

\bibliographystyle{apalike}
\bibliography{references}

@unpublished{costa2024maat,
    author = {Costa, M. and Petersen, M. W. and Vandervoort, A. and Drews, M. and Morrissey, K. and Pereira, F. C.},
    title = {{Climate Adaptation with Reinforcement Learning: Experiments with Flooding and Transportation in Copenhagen}},
    note = {https://arxiv.org/abs/2409.18574},
    year = {2024}
}

@misc{region2021dk,
    author       = {{Region Hovedstaden}},
    title        = {M{\o}de i Regionsr{\aa}det den 22. juni 2021},
    year         = {2021},
    howpublished = {\url{https://www.regionh.dk/politik/nye-moeder/Sider/Moede_i_regionsraadet_den_22.juni_2021.aspx}},
    note         = {Meeting of the Regional Council of the Capital Region of Denmark, 22 June 2021. Accessed 31 October 2026}
}

@misc{benchmark2024dk,
    author       = {{Beredskabsinfo}},
    title        = {Ambulancernes responstider i 4. kvartal 2024},
    year         = {2024},
    howpublished = {\url{https://www.beredskabsinfo.dk/praehospital/ambulancernes-responstider-i-4-kvartal-2024/}},
    note         = {Ambulance response times in Q4 2024}
}

@article{watson2022systematic,
    author  = {Watson, Grace and Ahn, Jeong Eun},
    title   = {A Systematic Review: To Increase Transportation Infrastructure Resilience to Flooding Events},
    journal = {Applied Sciences},
    volume  = {12},
    number  = {12331},
    year    = {2022},
    doi     = {10.3390/app122312331}
}

@article{Becker2023DynamicRelocation,
  author  = {Becker, Julia and Kurland, Lisa and H{\"o}glund, Erik and Hugelius, Karin},
  title   = {Dynamic ambulance relocation: a scoping review},
  journal = {BMJ Open},
  year    = {2023},
  volume  = {13},
  number  = {12},
  pages   = {e073394},
  doi     = {10.1136/bmjopen-2023-073394}
}

@misc{CEMS2024,
  author = {{Capital Region of Denmark}},
  title  = {Copenhagen Emergency Medical Services},
  year   = {2024},
  note   = {Accessed: 27 January 2026. \url{https://www.regionh.dk/english/healthcare-services/emergency-medical-services/copenhagen-emergency-medical-services/pages/copenhagen-emergency-medical-services.aspx}}
}

@article{miller2017impacts,
  title={{The impacts of urbanisation and climate change on urban flooding and urban water quality: A review of the evidence concerning the United Kingdom}},
  author={Miller, James D and Hutchins, Michael},
  journal={{Journal of Hydrology: Regional Studies}},
  volume={12},
  pages={345--362},
  year={2017},
  publisher={Elsevier}
}

@article{salvo2025enhancing,
  title={Enhancing urban resilience: Managing flood-induced disruptions in road networks},
  author={Salvo, Giuseppe and Karakikes, Ioannis and Papaioannou, Georgios and Polydoropoulou, Amalia and Sanfilippo, Luigi and Brignone, Alberto},
  journal={Transportation Research Interdisciplinary Perspectives},
  volume={31},
  pages={101383},
  year={2025},
  publisher={Elsevier}
}

@techreport{he2022mobility,
  title={Mobility and resilience: A global assessment of flood impacts on road transportation networks},
  author={He, Yiyi and Maruyama Rentschler, Jun Erik and Avner, Paolo and Gao, Jianxi and Yue, Xiangyu and Radke, John},
  year={2022},
  institution={The World Bank}
}

@misc{costa2026artificial,
      title={Artificial Intelligence for Climate Adaptation: Reinforcement Learning for Climate Change-Resilient Transport}, 
      author={Miguel Costa and Arthur Vandervoort and Carolin Schmidt and João Miranda and Morten W. Petersen and Martin Drews and Karyn Morrissey and Francisco C. Pereira},
      year={2026},
      eprint={2603.06278},
      archivePrefix={arXiv},
      primaryClass={cs.AI},
      url={https://arxiv.org/abs/2603.06278}, 
}

@misc{scalgo,
  author = {SCALGO},
  title = {{SCALGO Live}},
  year  = {2024},
  url   = {https://scalgo.com/live/denmark},
  note = {{Accessed: 2024-06-07}},
}

@article{pregnolato2017impact,
    title = {The impact of flooding on road transport: A depth-disruption function},
    journal = {Transportation Research Part D: Transport and Environment},
    volume = {55},
    pages = {67-81},
    year = {2017},
    issn = {1361-9209},
    doi = {https://doi.org/10.1016/j.trd.2017.06.020},
    url = {https://www.sciencedirect.com/science/article/pii/S1361920916308367},
    author = {Maria Pregnolato and Alistair Ford and Sean M. Wilkinson and Richard J. Dawson},
}

@article{liang2025emsflooding,
    author = {Jun Liang and Mingyu Liu and Zongjia Zhang and Lili Yang},
    title = {Shortest path planning and dynamic rescue forces dispatching for urban flood disasters},
    journal = {Scientific Reports},
    volume = {15},
    number = {1},
    pages = {23643},
    year = {2025}
}

@inproceedings{yan2020rl,
    author = {Li Yan and Shohaib Mahmud and Haiying Shen and Natasha Z. Foutz and Joshua Anton},
    title = {{MobiRescue}: Reinforcement learning based rescue team dispatching in a flooding disaster},
    booktitle = {2020 IEEE 40th International Conference on Distributed Computing Systems (ICDCS)},
    pages = {111-121},
    year = {2020}
}

@article{yi2026pois,
    author = {Fan Yi and Hao Jia and Changyu Liang and Qifei Zhang and Yanmei Wang and Yafei Wang and Hui Zhang},
    title = {Analyzing Emergency Service Performance and Fastest Rescue Routes to Vulnerable Population Places Under Compound Pluvial Flooding and Traffic Congestion},
    journal = {Water},
    volume = {18},
    number = {6},
    pages = {736},
    year = {2026}
}

@article{tsang2020calgary,
    author = {Michele Tsang and Darren M. Scott},
    title = {{An integrated approach to modeling the impact of floods on emergency services: a case study of Calgary, Alberta}},
    journal = {Journal of Transport Geography},
    volume = {86},
    pages = {102774},
    year = {2020}
}

@article{wang2023dl,
    author = {Yuewei Wang and Xiaodao Chen and Lizhe Wang},
    title = {Deep reinforcement learning-based rescue resource distribution scheduling of storm surge inundation emergency logistics},
    journal = {IEEE Transactions on Industrial Informatics},
    volume = {19},
    number = {10},
    pages = {10004-10013},
    year = {2023}
}

@article{adrang2020optimization,
    author = {Hesam Adrang and Ali Bozorgi-Amiri and Kaveh Khalili-Damghani and Reza Tavakkoli-Moghaddam},
    title = {Planning for medical emergency transportation vehicles during natural disasters},
    journal = {Journal of Optimization in Industrial Engineering},
    volume = {13},
    number = {2},
    pages = {185-197},
    year = {2020}
}

@article{koks2019global,
    author = {Koks, E. E. and Rozenberg, J. and Zorn, C. and Tariverdi, M. and Vousdoukas, M. and Fraser, S. A. and Hall, J.W. and Hallegatte, S.},
    title = {A global multi-hazard risk analysis of road and railway infrastructure assets},
    journal = {{Nature Communications}},
    volume = {10},
    number = {1},
    pages = {2677},
    year = {2019}
}

@article{yin2016shangai,
    author = {Yin, J. and Yu, D. and Yin, Z. and Liu, M. and He, Q.},
    title = {{Evaluating the impact and risk of pluvial flash flood on intra-urban road network: A case study in the city center of Shanghai, China}},
    journal = {{Journal of Hydrology}},
    volume ={537},
    pages = {138-145},
    year = {2016}
}

@article{pell2001effect,
  title={Effect of reducing ambulance response times on deaths from out of hospital cardiac arrest: cohort study},
  author={Pell, Jill P and Sirel, Jane M and Marsden, Andrew K and Ford, Ian and Cobbe, Stuart M},
  journal={BMJ},
  volume={322},
  number={7299},
  pages={1385--1388},
  year={2001},
  publisher={British Medical Journal Publishing Group}
}

@article{GLENIS2018272,
title = {A fully hydrodynamic urban flood modelling system representing buildings, green space and interventions},
journal = {Environmental Modelling \& Software},
volume = {109},
pages = {272-292},
year = {2018},
issn = {1364-8152},
doi = {https://doi.org/10.1016/j.envsoft.2018.07.018},
url = {https://www.sciencedirect.com/science/article/pii/S1364815217310009},
author = {V. Glenis and V. Kutija and C.G. Kilsby},
}

@article{pregnolato2016assessing,
    author = {Pregnolato, Maria and Ford, Alistair and Robson, Craig and Glenis, Vassilis and Barr, Stuart and Dawson, Richard},
    title = {Assessing urban strategies for reducing the impacts of extreme weather on infrastructure networks},
    journal = {Royal Society Open Science},
    volume = {3},
    number = {5},
    pages = {160023},
    year = {2016},
    month = {05},
    issn = {2054-5703},
    doi = {10.1098/rsos.160023},
    url = {https://doi.org/10.1098/rsos.160023},
    eprint = {https://royalsocietypublishing.org/rsos/article-pdf/doi/10.1098/rsos.160023/226743/rsos.160023.pdf},
}

@misc{dmi2023klimaatlas,
  title={Klimaatlas},
  author={{Danmarks Meteorologiske Institut}},
  year={2023},
  url = {https://www.dmi.dk/klima-atlas/data-i-klimaatlas},
  note = {{Accessed: 2024-08-26}},
}

@techreport{scalgoRainfallRunoffModelFlood2023,
    title = {The {Rainfall}-{Runoff} {Model} in the {Flood} {Map} in {SCALGO} {Live} {Denmark}},
    author = {SCALGO},
    year = {2023},
}

@misc{danishelevationmodel,
  title = {Danmarks Højdemodel},
  author = {{Styrelsen for Dataforsyning og Infrastruktur}},
  year = {2024},
  howpublished = {\url{https://sdfi.dk/data-om-danmark/vores-data/danmarks-hoejdemodel}},
  note = {Accessed: 2024-06-07},
}

@article{barrington2017world,
  title={The world’s user-generated road map is more than 80\% complete},
  author={Barrington-Leigh, Christopher and Millard-Ball, Adam},
  journal={{PloS one}},
  volume={12},
  number={8},
  pages={e0180698},
  year={2017},
  publisher={Public Library of Science San Francisco, CA USA}
}

@article{boeing2024modeling,
  title={Modeling and Analyzing Urban Networks and Amenities with OSMnx},
  author={Boeing, Geoff},
  year={2024},
  publisher={Working paper. URL: \url{https://geoffboeing.com/publications/osmnx-paper/}},
}

@article{serdar2023resilience,
  title={Resilience-oriented recovery of flooded road networks during mega-sport events: a novel framework},
  author={Serdar, Mohammad Zaher and Al-Ghamdi, Sami G},
  journal={Frontiers in Built Environment},
  volume={9},
  pages={1216919},
  year={2023},
  publisher={Frontiers Media SA}
}

@article{wu2023transportation,
  title={Transportation resilience modeling and bridge reconstruction planning based on time-evolving travel demand during post-earthquake recovery period},
  author={Wu, Yangyang and Chen, Suren},
  journal={Sustainability},
  volume={15},
  number={17},
  pages={12751},
  year={2023},
  publisher={MDPI}
}

@article{keifer1957synthetic,
  title={Synthetic Storm Pattern for Drainage Design},
  author={Keifer, Clint J and Chu, Henry Hsien},
  journal={Journal of the Hydraulics Division},
  volume={83},
  number={4},
  pages={1332--1},
  year={1957},
  publisher={American Society of Civil Engineers}
}

@techreport{udvalget2010status,
  author      = {{Udvalget om det pr{\ae}hospitale akutberedskab}},
  title       = {{Status for udvalget om det pr{\ae}hospitale akutberedskabs arbejde. Bilag 1: Beskrivelse af regionernes indsats og planer p{\aa} det pr{\ae}hospitale omr{\aa}de}},
  institution = {Udvalget om det pr{\ae}hospitale akutberedskab},
  year        = {2010},
  month       = nov,
  url         = {https://www.ism.dk/Media/3/9/statusrapport_praehospital_og_akut.pdf},
  urldate     = {2026-10-23},
  note        = {Accessed: 2026-10-23}
}

@techreport{regionh2015ambulance,
  author      = {{Region Hovedstaden, Akutberedskabet}},
  title       = {{Analyse af k{\o}rselsaktivitet p{\aa} ambulanceomr{\aa}det 2011--2014}},
  institution = {Region Hovedstaden, Akutberedskabet},
  address     = {Ballerup},
  year        = {2015},
  month       = apr,
  type        = {Bilag 1 til sp{\o}rgsm{\aa}l nr. 122-15 fra Regionsr{\aa}det},
  url         = {https://www.regionh.dk/politik/spoergsmaal-fra-regionsraadet-til-administrationen/Documents/2015/Bilag%201%20til%20spml%20122-15%20-%20%20ambulancer.pdf},
  urldate     = {2026-10-23},
  note        = {Accessed: 2026-10-23}
}

@misc{dr2011skybrud,
  author       = {{DR}},
  title        = {{Skybrud var det v{\ae}rste m{\aa}lt i K{\o}benhavn}},
  howpublished = {DR Nyheder},
  year         = {2011},
  month        = jul,
  day          = {8},
  url          = {https://www.dr.dk/nyheder/indland/skybrud-var-det-vaerste-maalt-i-koebenhavn},
  urldate      = {2026-10-26},
  note         = {In Danish. Accessed 26 October 2026},
  language     = {danish}
}

@techreport{kobenhavns2011evalueringsrapport,
  author      = {{K{\o}benhavns Brandv{\ae}sen}},
  title       = {Evalueringsrapport -- Skybruddet den 2. juli 2011},
  institution = {K{\o}benhavns Kommune},
  year        = {2011},
  type        = {Evaluation Report},
  address     = {Copenhagen, Denmark},
  url         = {https://www.kk.dk/sites/default/files/agenda/c96851c6-0cc8-41e1-a87f-0c06ddbe7af5/5fdcf724-12a7-41af-bf46-efec3641c85c-bilag-1.pdf}
}

@mastersthesis{cuaran2015design,
  author  = {Cuaran Bermudez, Andres Felipe and Lundberg, Linnea},
  title   = {Design of Bioretention Planters for Stormwater Flow control and removal of Toxic Metals and Organic Contaminants},
  school  = {Department of Energy and Environment, Chalmers University of Technology},
  year    = {2015}
}

@article{stovinRetrofitSuDSCost2007,
	title = {Retrofit {SuDS}—cost estimates and decision-support tools},
	volume = {160},
	issn = {1741-7589, 1751-7729},
	url = {https://www.icevirtuallibrary.com/doi/10.1680/wama.2007.160.4.207},
	doi = {10.1680/wama.2007.160.4.207},
	language = {en},
	number = {4},
	urldate = {2025-06-13},
	journal = {Proceedings of the Institution of Civil Engineers - Water Management},
	author = {Stovin, V. R. and Swan, A. D.},
	month = dec,
	year = {2007},
	pages = {207--214},
}

@inproceedings{permeable2015permeable,
  title={Permeable pavements},
  author={{Permeable Pavements Task Committee}},
  year={2015},
  organization={American Society of Civil Engineers}
}

@article{dong2020integrated,
  author  = {Dong, Shangjia and Esmalian, Amir and Farahmand, Hamed and Mostafavi, Ali},
  title   = {An integrated physical-social analysis of disrupted access to critical facilities and community service-loss tolerance in urban flooding},
  journal = {Computers, Environment and Urban Systems},
  volume  = {80},
  pages   = {101443},
  year    = {2020},
  doi     = {10.1016/j.compenvurbsys.2019.101443}
}

@article{kasmalkar2020floods,
  author  = {Kasmalkar, Indraneel G. and Serafin, Katherine A. and Miao, Yufei and Bick, I. Avery and Ortolano, Leonard and Ouyang, Derek and Suckale, Jenny},
  title   = {When floods hit the road: Resilience to flood-related traffic disruption in the {San Francisco Bay Area} and beyond},
  journal = {Science Advances},
  volume  = {6},
  number  = {32},
  pages   = {eaba2423},
  year    = {2020},
  doi     = {10.1126/sciadv.aba2423}
}

@article{moller2015,
  title={Why and when citizens call for emergency help: an observational study of 211,193 medical emergency calls},
  author={M{\o}ller, Thea Palsgaard and Ersb{\o}ll, Annette Kj{\ae}r and Tolstrup, Janne Schurmann and {\O}stergaard, Doris and Viereck, S{\o}ren and Overton, Jerry and Folke, Fredrik and Lippert, Freddy},
  journal={Scandinavian Journal of Trauma, Resuscitation and Emergency Medicine},
  volume={23},
  number={1},
  pages={88},
  year={2015},
  publisher={Springer}
}

@article{schmid2010ambulance,
    title = {Ambulance location and relocation problems with time-dependent travel times},
    journal = {European Journal of Operational Research},
    volume = {207},
    number = {3},
    pages = {1293-1303},
    year = {2010},
    issn = {0377-2217},
    doi = {https://doi.org/10.1016/j.ejor.2010.06.033},
    url = {https://www.sciencedirect.com/science/article/pii/S0377221710004728},
    author = {Verena Schmid and Karl F. Doerner},
}

@article{jagtenberg2015efficient,
    title = {An efficient heuristic for real-time ambulance redeployment},
    journal = {Operations Research for Health Care},
    volume = {4},
    pages = {27-35},
    year = {2015},
    issn = {2211-6923},
    doi = {https://doi.org/10.1016/j.orhc.2015.01.001},
    url = {https://www.sciencedirect.com/science/article/pii/S2211692314200075},
    author = {C.J. Jagtenberg and S. Bhulai and R.D. {van der Mei}},
}

@article{pesaresiAdvancesGlobalHuman2024,
  title = {Advances on the {{Global Human Settlement Layer}} by Joint Assessment of {{Earth Observation}} and Population Survey Data},
  author = {Pesaresi, Martino and Schiavina, Marcello and Politis, Panagiotis and Freire, Sergio and Krasnodębska, Katarzyna and Uhl, Johannes H. and Carioli, Alessandra and Corbane, Christina and Dijkstra, Lewis and Florio, Pietro and Friedrich, Hannah K. and Gao, Jing and Leyk, Stefan and Lu, Linlin and Maffenini, Luca and Mari-Rivero, Ines and Melchiorri, Michele and Syrris, Vasileios and Van Den Hoek, Jamon and Kemper, Thomas},
  date = {2024-08-30},
  year = {2024},
  journal = {International Journal of Digital Earth},
  journaltitle = {International Journal of Digital Earth},
  shortjournal = {Int. J. Digit. Earth},
  volume = {17},
  number = {1},
  pages = {2390454},
  publisher = {Taylor \& Francis},
  issn = {1753-8947},
  doi = {10.1080/17538947.2024.2390454},
  url = {https://doi.org/10.1080/17538947.2024.2390454},
  urldate = {2026-11-24},
}

\newpage
\appendix
\renewcommand{\thetable}{\Alph{section}.\arabic{table}}

\section{Rainfall and flood modelling details}
\label{app:rainfall_flooding_details}
\setcounter{table}{0}

To model how emergency response evolves during and after a rainfall event, we build flood scenario for each return period (\autoref{fig:rainfall_flood_modelling}). Each event is represented by a 4-hour Chicago design storm \citep{keifer1957synthetic} starting at 08:00, rain peaking at 37.5\% of the storm duration and with total depths of 20, 40, 64 and 96 mm, corresponding to the 1-, 10-, 100- and 1000-year return period events in Copenhagen. While raining, water on the surface corresponds to the rain fallen so far. After it stops raining, the accumulated water is assumed to drain at a constant rate of 8 mm/h, roughly the rainfall intensity above which Danish sewer systems start to overflow \citep{scalgoRainfallRunoffModelFlood2023}. At each 15-minute step, water depth on each road segment is interpolated from the retrieved SCALGO flood maps for the current stored water.

\begin{figure}[h]
    \centering
    \includegraphics[width=\textwidth]{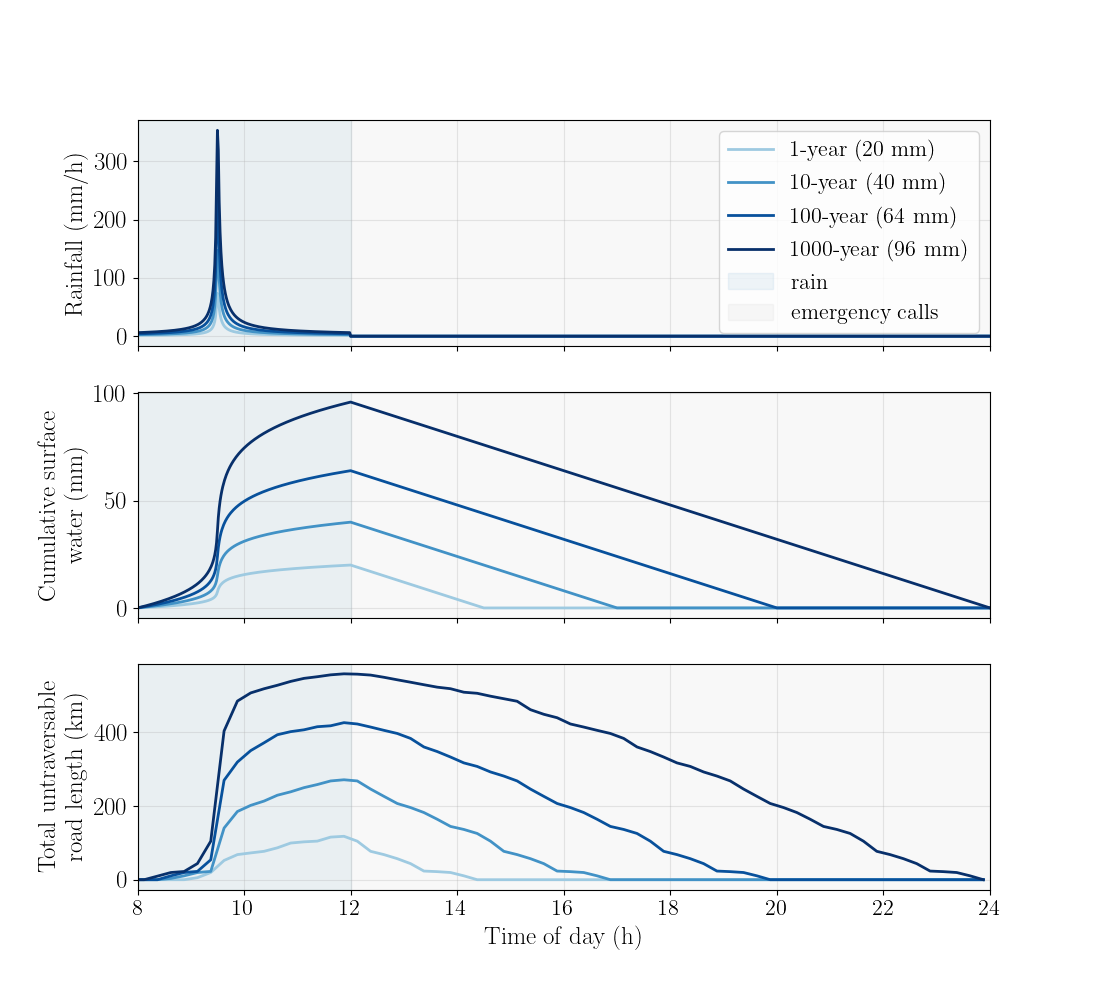}
    \caption{Flood dynamics of the four rainfall events without adaptation measures. Top: rainfall intensity of the 4-hour Chicago design storms. Middle: water accumulated on the surface, equal to the rain fallen during the storm and then draining at a rate of 8 mm/h. Bottom: length of untraversable roads (water depth above 30 cm). The blue-shaded area marks the period of rainfall (08:00--12:00).}
    \label{fig:rainfall_flood_modelling}
\end{figure}

\section{Details of adaptation scenarios}
\label{app:adaptation_scenarios}
\setcounter{table}{0}

\begin{table}[H]
\centering
\caption{Adaptation measure details used in our framework.}
\label{tab:app_action_details}
\footnotesize
\setlength{\tabcolsep}{5pt}
\begin{threeparttable}
\begin{tabular}{p{3.2cm} p{1.8cm} p{1.8cm} r p{2.4cm} p{2.2cm} p{1.2cm}}
\toprule
\textbf{Adaptation\newline Solution}
  & \textbf{{Unit\newline Capacity}}
  & \textbf{Application Density\tnote{a}}
  & \textbf{\pbox{3.5cm}{Equivalent\\Capacity\\per road (m$^{3}$)\tnote{b}}}
  & \textbf{\pbox{3.5cm}{Equivalent Costs\\per road\\(DKK)\tnote{b}}}
  & \textbf{Lifetime\newline (years)} \\
\hline\hline
Bioretention planter (BP)
  & 2\,m$^{3}$ per planter
  & 1 per 30\,m of road
  & 6
  & 42 936
  & 40 \\[4pt]
 
Porous asphalt (PA)
  & 0.30\,m design storage depth\tnote{c}
  & Full road replacement
  & 180
  & 597 462
  & 30 \\[4pt]
 
Pervious concrete (PC)
  & 0.45\,m design storage depth\tnote{c}
  & Full road replacement
  & 270
  & 719 886
  & 30 \\[4pt]
  
\bottomrule
\end{tabular}
\begin{tablenotes}[htbp]
\footnotesize
\item[a] Application depends on solution type, with solutions being applied 
         once every $x$ meters of road or by replacing the existing pavement type. 
\item[b] Assumes a road width of 6\,m and a 100\,m reference segment length 
         to allow direct comparison of hydraulic capacity across solution types.
\item[c] Effective water storage depth within the pavement-subbase void 
         structure.
\end{tablenotes}
\end{threeparttable}
\end{table}

\clearpage

\section{Dispatch algorithm}
\label{app:dispatch_algorithm}
\begin{algorithm}[H]
\caption{EMS dispatching algorithm}
\label{alg:dispatch}
\footnotesize
\begin{algorithmic}[1]
\footnotesize
\Require Requests $i \in R$ \chg{issued at times $t_i$ and nodes $n_i$}; ambulances $V$ with home stations ($\eta_{v,s}$); \chg{receiving} hospitals $H$; \chg{arc travel times $T_{u,w}(\theta)$}; $T^{\mathrm{service}} = T^{\mathrm{handover}} = 300$\,s; \chg{$T^{\mathrm{int}} = 180$\,s; $T^{\mathrm{cut}} = 900$\,s; $\Delta = 15$\,min}
\Ensure \chg{Dispatch decisions $x_{i,v}$ and outcomes $y_i$}
\State \textbf{Initialise:} $n_v \gets s$ with $\eta_{v,s}=1$, \ \chg{$t^{\mathrm{free}}_v \gets 0$, no return route} \ $\forall v \in V$; \ \chg{$\mathcal{Q} \gets \emptyset$}
\While{\chg{requests remain or $\mathcal{Q} \neq \emptyset$}}
    \State \chg{$t \gets$ time of the next event: a new call, an ambulance becoming free, a slot change while $\mathcal{Q} \neq \emptyset$, or a cut-off deadline}
    \If{\chg{new call $i$ at $t = t_i$}}
        \If{\chg{\textbf{not} \Call{SendNearest}{$i, t$}}} \Comment{\chg{queueing policy}}
            \State \chg{$\mathcal{Q} \gets \mathcal{Q} \cup \{i\}$}
            \If{\chg{$\delta^{\mathrm{base}}_i(t) = 0$}} \chg{deadline$_i \gets t + T^{\mathrm{cut}}$} \Comment{\chg{cut-off rule}} \EndIf
        \EndIf
    \ElsIf{\chg{ambulance $v$ becomes free at $t = t^{\mathrm{free}}_v$}}
        \State \chg{$i \gets$ oldest $i \in \mathcal{Q}$ with $T^{A}_{i,v}(t) < \infty$; if one exists: \Call{Send}{$v, i, t$}; $\mathcal{Q} \gets \mathcal{Q} \setminus \{i\}$}
    \ElsIf{\chg{slot change at $t = (\theta(t)+1)\Delta$}}
        \ForAll{\chg{$i \in \mathcal{Q}$, oldest first}}
            \If{\chg{\Call{SendNearest}{$i, t$}}} \chg{$\mathcal{Q} \gets \mathcal{Q} \setminus \{i\}$}
            \ElsIf{\chg{deadline$_i$ and $\delta^{\mathrm{base}}_i(t) = 1$}} \chg{remove deadline$_i$}
            \EndIf
        \EndFor
    \Else \Comment{\chg{deadline reached}}
        \State \chg{$\forall i$ with deadline$_i \le t$: $\mathcal{Q} \gets \mathcal{Q} \setminus \{i\}$, \ $y_i \gets$ no route to scene}
    \EndIf
\EndWhile
\State \chg{$y_i \gets$ no route to scene \ $\forall i \in \mathcal{Q}$}
\Statex
\Function{\chg{SendNearest}}{\chg{$i, t$}} \Comment{\chg{nearest-ambulance rule}}
    \State $V(t) \gets \{ v \in V : t \ge t^{\mathrm{free}}_v \}$ \Comment{availability at dispatch time}
    \State \chg{$T^{A}_{i,v} \gets \lambda_v(t) + d_{\theta(t)}(n_v(t), n_i)$ \ $\forall v \in V(t)$} \Comment{\chg{\Call{Position}{$v,t$} gives $n_v, \lambda_v$}}
    \If{\chg{$V(t) = \emptyset$ \textbf{or} $\min_v T^{A}_{i,v} = \infty$}} \Return \chg{false} \EndIf
    \State \chg{\Call{Send}{$\arg\min_{v} T^{A}_{i,v},\ i,\ t$}}; \Return \chg{true}
\EndFunction
\Statex
\Procedure{\chg{Send}}{\chg{$v, i, t$}}
    \State \chg{$x_{i,v} \gets 1$; \ $t^{\mathrm{disp}}_i \gets t$; \ $t^{\mathrm{scene}}_i \gets t + T^{A}_{i,v}$; \ $t^{\mathrm{leave}}_i \gets t^{\mathrm{scene}}_i + T^{\mathrm{service}}$} \Comment{segment A}
    \State \chg{$T^{B}_{i,h} \gets d_{\theta(t^{\mathrm{leave}}_i)}(n_i, h) + a_h$ \ $\forall h \in H$} \Comment{segment B}
    \If{\chg{$\min_h T^{B}_{i,h} < \infty$}}
        \State \chg{$h^* \gets \arg\min_h T^{B}_{i,h}$; \ $t^{\mathrm{hosp}}_i \gets t^{\mathrm{leave}}_i + T^{B}_{i,h^*}$; \ $t^{\mathrm{free}}_v \gets t^{\mathrm{hosp}}_i + T^{\mathrm{handover}}$; \ $y_i \gets$ served}
    \Else
        \State \chg{$h^* \gets n_i$; \ $t^{\mathrm{free}}_v \gets t^{\mathrm{leave}}_i$; \ $y_i \gets$ no route to hospital}
    \EndIf
    \If{\chg{$d_{\theta(t^{\mathrm{free}}_v)}(h^*, s) < \infty$ for the home station $s$}} \Comment{segment C}
        \State \chg{plan the fastest return route $P^{C}_v$: $h^* \to s$, with node times $t_{v,m}$ from $t^{\mathrm{free}}_v + a_{h^*}$; set $t^{\mathrm{return}}_v$}
    \Else
        \State \chg{no return route: $v$ waits at $h^*$}
    \EndIf
\EndProcedure
\Statex
\Function{\chg{Position}}{\chg{$v, t$}}
    \If{\chg{no return route \textbf{or} $t \ge t^{\mathrm{return}}_v$}} \Return \chg{(station node, $a_s$), or ($h^*$, $a_{h^*}$) if $v$ waits at a hospital} \EndIf
    \State \chg{$m \gets$ first node of $P^{C}_v$ with $t_{v,m} \ge t$; \ $\rho_v \gets \mathbf{1}(t > t^{\mathrm{free}}_v)$}
    \State \Return \chg{$(m,\ t_{v,m} - t + \rho_v T^{\mathrm{int}})$}
\EndFunction
\end{algorithmic}
\end{algorithm}

\clearpage
\section{Poisson-based distribution of requests}
\label{app:poisson_distribution}

We now model emergency call arrivals as a Poisson process in which call rates vary with the hour of the day. For this, we follow a call rate similar to that of \citet{moller2015}, where the call rate is highest around midday and lowest in the early morning. We thus consider the call rate in hour $h$ to be 
\begin{equation}
  \lambda_h = \bar{\lambda}\, r_h ,
  \label{eq:hourly_rate}
\end{equation}
where the demand level $\bar{\lambda}$ is the 24-hour mean call rate and $r_h$ a multiplier to adjust for hourly differences. The call rate is thus piecewise constant within each clock hour (\autoref{tab:hourly_rate}). The highest demand hours, 10:00--15:00 ($r_h \geq 1.35$), coincide with the second half of the four-hour storm (08:00--12:00) and the first hours of recovery.

\begin{table}[htbp]
  \centering
  \caption{Hour-of-day call rate in the call window. $r_h$ corresponds to the adjusted multiplier of the call rate relative to its 24-hour mean and $\lambda_h$ to the average number of calls per hour at the reference demand level ($\bar{\lambda} = 8$) and the highest demand level ($\bar{\lambda} = 64$).}
  \label{tab:hourly_rate}
  \begin{tabular}{lrrr}
    \toprule
    Clock hour & $r_h$ & $\lambda_h$ ($\bar{\lambda} = 8$) & $\lambda_h$ ($\bar{\lambda} = 64$) \\
    \midrule
    08:00--09:00 & 1.165 &  9.32 & 74.6 \\
    09:00--10:00 & 1.306 & 10.45 & 83.6 \\
    10:00--11:00 & 1.371 & 10.97 & 87.7 \\
    11:00--12:00 & 1.347 & 10.78 & 86.2 \\
    12:00--13:00 & 1.379 & 11.03 & 88.3 \\
    13:00--14:00 & 1.359 & 10.87 & 87.0 \\
    14:00--15:00 & 1.357 & 10.86 & 86.8 \\
    15:00--16:00 & 1.297 & 10.38 & 83.0 \\
    16:00--17:00 & 1.239 &  9.91 & 79.3 \\
    17:00--18:00 & 1.239 &  9.91 & 79.3 \\
    18:00--19:00 & 1.188 &  9.50 & 76.0 \\
    19:00--20:00 & 1.131 &  9.05 & 72.4 \\
    20:00--21:00 & 1.034 &  8.27 & 66.2 \\
    21:00--22:00 & 0.981 &  7.85 & 62.8 \\
    22:00--23:00 & 0.895 &  7.16 & 57.3 \\
    23:00--24:00 & 0.794 &  6.35 & 50.8 \\
    \bottomrule
  \end{tabular}
\end{table}

Again, we draw 10 independent call sets for each configuration and report the mean over the call sets. We compare the results under this temporally adjusted call distribution against the constant rate presented in the main text.

\autoref{tab:ems_base_case_hourly_uniform} shows the EMS performance with hour of day adjusted call rates at $\bar{\lambda} = 8$ and $\bar{\lambda} = 64$ calls per hour, respectively. 
At the reference demand level ($\bar{\lambda} = 8$), results remain similar between the two sampling strategies. For example, in the 1000-year event, the share of calls reached within 15 minutes drops by 3.3\% with the hour-of-day strategy against 3.7\% with a constant strategy while the mean response time is about 1.1 versus 0.9 minutes between the two sampling strategies.
At the highest demand level ($\bar{\lambda} = 64$), the hour-of-day adjusted distribution increases impacts on EMS performance. For example, in the 100-year event, the share of calls reached within 15 minutes drops by 20.4\% against 6.7\% with a constant sampling rate. For the 1000-year event, it remains at 70.2\% versus 88.1\% with the constant strategy. In terms of mean response time, we see an increase to 5 minutes with hourly adjusted sampling compared to 1.9 minutes with the constant sampling. The amount of cut off requests remains the same between the two sampling strategies.
As a whole, these findings suggest that a constant call rate has similar performance to an hourly-adjusted call rate at the baseline demand while being a conservative estimate of flood impacts at higher demand levels. At the same time, because the hours of the day with higher call rates coincide with the flood's peak impacts, the real impact on a busy EMS system is likely larger.

\begin{table}[t!]
\centering
\caption{Emergency medical service performance by rainfall events with hour of the day adjusted sampling, at a daily average of 8 and 64 calls per hour. Values are means over 10 runs $\pm$ standard deviation.}
\label{tab:ems_base_case_hourly_uniform}
\begin{tabular}{lrrrrr}
\toprule
 & \multicolumn{5}{c}{\textbf{Rainfall event}} \\
\cmidrule(lr){2-6}
\textbf{Indicator} & \textbf{No flood} & \textbf{1-year} & \textbf{10-year} & \textbf{100-year} & \textbf{1000-year} \\
\midrule
\textbf{$\pmb{\bar{\lambda} = 8}$}\\
Reached within 15 min (\%) & 100.00{\footnotesize\,$\pm$\,0.00} & 100.00{\footnotesize\,$\pm$\,0.00} & 99.77{\footnotesize\,$\pm$\,0.38} & 98.83{\footnotesize\,$\pm$\,0.76} & 96.72{\footnotesize\,$\pm$\,2.04} \\
Mean response time (min) & 4.01{\footnotesize\,$\pm$\,0.12} & 4.06{\footnotesize\,$\pm$\,0.14} & 4.28{\footnotesize\,$\pm$\,0.19} & 4.62{\footnotesize\,$\pm$\,0.23} & 5.11{\footnotesize\,$\pm$\,0.29} \\
P90 response time (min) & 6.14{\footnotesize\,$\pm$\,0.17} & 6.25{\footnotesize\,$\pm$\,0.18} & 6.61{\footnotesize\,$\pm$\,0.23} & 7.15{\footnotesize\,$\pm$\,0.42} & 7.91{\footnotesize\,$\pm$\,0.46} \\
Time from call to hospital (min) & 14.76{\footnotesize\,$\pm$\,0.34} & 14.86{\footnotesize\,$\pm$\,0.36} & 15.36{\footnotesize\,$\pm$\,0.39} & 16.12{\footnotesize\,$\pm$\,0.52} & 17.08{\footnotesize\,$\pm$\,0.59} \\
Waiting for an ambulance (\%) & 0.00{\footnotesize\,$\pm$\,0.00} & 0.00{\footnotesize\,$\pm$\,0.00} & 0.00{\footnotesize\,$\pm$\,0.00} & 0.16{\footnotesize\,$\pm$\,0.33} & 0.08{\footnotesize\,$\pm$\,0.25} \\
Cut off by flooding (\%) & 0.00{\footnotesize\,$\pm$\,0.00} & 0.00{\footnotesize\,$\pm$\,0.00} & 0.16{\footnotesize\,$\pm$\,0.33} & 0.94{\footnotesize\,$\pm$\,0.81} & 2.81{\footnotesize\,$\pm$\,1.92} \\
Patients without a route to hospital & 0.0{\footnotesize\,$\pm$\,0.0} & 0.0{\footnotesize\,$\pm$\,0.0} & 0.0{\footnotesize\,$\pm$\,0.0} & 0.1{\footnotesize\,$\pm$\,0.3} & 0.2{\footnotesize\,$\pm$\,0.4} \\
Mean driving distance (km) & 7.37{\footnotesize\,$\pm$\,0.26} & 7.41{\footnotesize\,$\pm$\,0.28} & 7.69{\footnotesize\,$\pm$\,0.30} & 8.11{\footnotesize\,$\pm$\,0.37} & 8.61{\footnotesize\,$\pm$\,0.42} \\
\midrule
\textbf{$\pmb{\bar{\lambda} = 64}$}\\
Reached within 15 min (\%) & 92.16{\footnotesize\,$\pm$\,2.07} & 90.97{\footnotesize\,$\pm$\,2.22} & 84.74{\footnotesize\,$\pm$\,3.98} & 71.80{\footnotesize\,$\pm$\,10.59} & 62.33{\footnotesize\,$\pm$\,10.64} \\
Mean response time (min) & 8.26{\footnotesize\,$\pm$\,0.32} & 8.43{\footnotesize\,$\pm$\,0.34} & 9.49{\footnotesize\,$\pm$\,0.59} & 11.76{\footnotesize\,$\pm$\,1.93} & 13.30{\footnotesize\,$\pm$\,2.49} \\
P90 response time (min) & 14.33{\footnotesize\,$\pm$\,0.69} & 14.64{\footnotesize\,$\pm$\,0.72} & 16.83{\footnotesize\,$\pm$\,1.70} & 22.18{\footnotesize\,$\pm$\,5.33} & 24.10{\footnotesize\,$\pm$\,5.35} \\
Time from call to hospital (min) & 19.13{\footnotesize\,$\pm$\,0.31} & 19.34{\footnotesize\,$\pm$\,0.36} & 20.67{\footnotesize\,$\pm$\,0.60} & 23.34{\footnotesize\,$\pm$\,1.93} & 25.37{\footnotesize\,$\pm$\,2.53} \\
Waiting for an ambulance (\%) & 16.95{\footnotesize\,$\pm$\,4.21} & 18.11{\footnotesize\,$\pm$\,4.39} & 27.10{\footnotesize\,$\pm$\,5.68} & 39.75{\footnotesize\,$\pm$\,8.73} & 48.37{\footnotesize\,$\pm$\,11.65} \\
Cut off by flooding (\%) & 0.00{\footnotesize\,$\pm$\,0.00} & 0.05{\footnotesize\,$\pm$\,0.07} & 0.40{\footnotesize\,$\pm$\,0.15} & 1.36{\footnotesize\,$\pm$\,0.40} & 3.43{\footnotesize\,$\pm$\,0.43} \\
Patients without a route to hospital & 0.0{\footnotesize\,$\pm$\,0.0} & 0.0{\footnotesize\,$\pm$\,0.0} & 0.5{\footnotesize\,$\pm$\,0.5} & 1.1{\footnotesize\,$\pm$\,1.0} & 2.0{\footnotesize\,$\pm$\,0.9} \\
Mean driving distance (km) & 9.37{\footnotesize\,$\pm$\,0.11} & 9.42{\footnotesize\,$\pm$\,0.14} & 9.87{\footnotesize\,$\pm$\,0.15} & 10.42{\footnotesize\,$\pm$\,0.24} & 11.07{\footnotesize\,$\pm$\,0.35} \\
\bottomrule
\end{tabular}
\end{table}

\section{Population-based distribution of requests}
\label{app:population_distribution}

We now compare a different approach of how emergency requests are spatially sampled. Past work explored EMS demand based on where people live \citep{schmid2010ambulance, jagtenberg2015efficient}, so we draw call locations in proportion to the residential population.
We use the GHS-POP R2023A population grid for 2025 \citep{pesaresiAdvancesGlobalHuman2024}, which gives the number of residents in cells of 3 arc-seconds. We keep only the points inside the case study area (about 0.92 million residents). Each point is then assigned to its nearest node in the network. The probability of a call at node $j$ is
\begin{equation}
  w_j = \frac{P_j}{\sum_{k} P_k} ,
  \label{eq:population_weight}
\end{equation}
where $P_j$ is the population assigned to node $j$. Nodes without residents nearby, for instance in industrial areas or along motorways, receive no calls.

Similar to before, we run our experiments with ten independent seeds and report the mean over the runs. We compare the results under this spatially adjusted call distribution against the uniform sampling presented in the main text.

\autoref{tab:ems_base_case_population} presents the EMS performance with population-weighted call locations at 8 and 64 calls per hour.
Population-weighted call locations lie closer to the ambulance bases and hospitals. Without rain and at 8 calls per hour, the mean driving distance per call is 6.90~km, against 7.59~km with uniform call locations. The time from call to hospital is 14.15 against 15.02 minutes. Flooding cuts off almost the same share of calls under both schemes:
1.2\% (population) against 1.3\% (uniform) in the 100-year event, and 3.1--3.2\% against 3.3--3.4\% in the
1000-year event, at both demand levels. 

At the reference demand level (8 calls/hour), the two sampling schemes are similarly affected by flooding. In the 1000-year event, the share of calls reached within 15 minutes drops to 96.5\% with population-weighted call locations versus 96.3\% with uniform sampling. 
At the highest demand level (64 calls/hour), population-weighted call locations exhibit smaller flood impacts. In the 1000-year event,
the share of requests reached within 15 minutes is 93.2\%, against 88.1\% with uniform sampling. Similarly, the share of calls that need to wait for a free ambulance increases from 5.5 (population-weighted) to 11.8\% (uniform). Cut-off calls remain similar between the two sampling strategies. Overall, differences arise from different trip lengths, with population-weighted call locations meaning shorter trips, keeping ambulances busy for less time.

\begin{table}[t!]
\centering
\caption{Emergency medical service performance by rainfall events, at 8 and 64 emergency calls per hour, with population-weighted call locations. Values are means over 10 runs $\pm$ standard deviation.}
\label{tab:ems_base_case_population}
\begin{tabular}{lrrrrr}
\toprule
 & \multicolumn{5}{c}{Rainfall event} \\
\cmidrule(lr){2-6}
Indicator & No flood & 1-year & 10-year & 100-year & 1000-year \\
\midrule
\textbf{\textit{8 calls/hour}}\\
Reached within 15 min (\%) & 100.00{\footnotesize\,$\pm$\,0.00} & 99.84{\footnotesize\,$\pm$\,0.33} & 99.53{\footnotesize\,$\pm$\,0.66} & 98.52{\footnotesize\,$\pm$\,1.01} & 96.48{\footnotesize\,$\pm$\,1.66} \\
Mean response time (min) & 3.93{\footnotesize\,$\pm$\,0.11} & 3.99{\footnotesize\,$\pm$\,0.13} & 4.17{\footnotesize\,$\pm$\,0.14} & 4.48{\footnotesize\,$\pm$\,0.27} & 4.94{\footnotesize\,$\pm$\,0.27} \\
P90 response time (min) & 6.10{\footnotesize\,$\pm$\,0.22} & 6.18{\footnotesize\,$\pm$\,0.22} & 6.42{\footnotesize\,$\pm$\,0.23} & 6.93{\footnotesize\,$\pm$\,0.43} & 7.61{\footnotesize\,$\pm$\,0.46} \\
Time from call to hospital (min) & 14.15{\footnotesize\,$\pm$\,0.20} & 14.25{\footnotesize\,$\pm$\,0.21} & 14.64{\footnotesize\,$\pm$\,0.25} & 15.21{\footnotesize\,$\pm$\,0.38} & 16.04{\footnotesize\,$\pm$\,0.41} \\
Waiting for an ambulance (\%) & 0.00{\footnotesize\,$\pm$\,0.00} & 0.00{\footnotesize\,$\pm$\,0.00} & 0.00{\footnotesize\,$\pm$\,0.00} & 0.00{\footnotesize\,$\pm$\,0.00} & 0.16{\footnotesize\,$\pm$\,0.34} \\
Cut off by flooding (\%) & 0.00{\footnotesize\,$\pm$\,0.00} & 0.16{\footnotesize\,$\pm$\,0.33} & 0.47{\footnotesize\,$\pm$\,0.66} & 1.25{\footnotesize\,$\pm$\,0.84} & 3.12{\footnotesize\,$\pm$\,1.38} \\
Patients without a route to hospital & 0.0{\footnotesize\,$\pm$\,0.0} & 0.0{\footnotesize\,$\pm$\,0.0} & 0.0{\footnotesize\,$\pm$\,0.0} & 0.3{\footnotesize\,$\pm$\,0.5} & 0.2{\footnotesize\,$\pm$\,0.4} \\
Mean driving distance (km) & 6.90{\footnotesize\,$\pm$\,0.18} & 6.95{\footnotesize\,$\pm$\,0.18} & 7.16{\footnotesize\,$\pm$\,0.20} & 7.49{\footnotesize\,$\pm$\,0.24} & 7.89{\footnotesize\,$\pm$\,0.24} \\
\midrule
\textbf{\textit{64 calls/hour}}\\
Reached within 15 min (\%) & 97.91{\footnotesize\,$\pm$\,0.61} & 97.71{\footnotesize\,$\pm$\,0.60} & 96.44{\footnotesize\,$\pm$\,1.16} & 94.09{\footnotesize\,$\pm$\,1.72} & 91.14{\footnotesize\,$\pm$\,1.21} \\
Mean response time (min) & 7.02{\footnotesize\,$\pm$\,0.18} & 7.08{\footnotesize\,$\pm$\,0.17} & 7.29{\footnotesize\,$\pm$\,0.20} & 7.75{\footnotesize\,$\pm$\,0.36} & 8.16{\footnotesize\,$\pm$\,0.27} \\
P90 response time (min) & 11.39{\footnotesize\,$\pm$\,0.55} & 11.45{\footnotesize\,$\pm$\,0.59} & 11.87{\footnotesize\,$\pm$\,0.54} & 12.74{\footnotesize\,$\pm$\,0.88} & 13.28{\footnotesize\,$\pm$\,0.59} \\
Time from call to hospital (min) & 17.31{\footnotesize\,$\pm$\,0.24} & 17.40{\footnotesize\,$\pm$\,0.23} & 17.81{\footnotesize\,$\pm$\,0.28} & 18.55{\footnotesize\,$\pm$\,0.44} & 19.33{\footnotesize\,$\pm$\,0.35} \\
Waiting for an ambulance (\%) & 3.08{\footnotesize\,$\pm$\,2.36} & 3.07{\footnotesize\,$\pm$\,2.30} & 4.27{\footnotesize\,$\pm$\,3.09} & 7.57{\footnotesize\,$\pm$\,5.14} & 8.58{\footnotesize\,$\pm$\,3.39} \\
Cut off by flooding (\%) & 0.00{\footnotesize\,$\pm$\,0.00} & 0.02{\footnotesize\,$\pm$\,0.04} & 0.44{\footnotesize\,$\pm$\,0.17} & 1.29{\footnotesize\,$\pm$\,0.28} & 3.18{\footnotesize\,$\pm$\,0.40} \\
Patients without a route to hospital & 0.0{\footnotesize\,$\pm$\,0.0} & 0.1{\footnotesize\,$\pm$\,0.3} & 0.1{\footnotesize\,$\pm$\,0.3} & 1.2{\footnotesize\,$\pm$\,1.2} & 1.3{\footnotesize\,$\pm$\,1.1} \\
Mean driving distance (km) & 8.04{\footnotesize\,$\pm$\,0.19} & 8.05{\footnotesize\,$\pm$\,0.17} & 8.21{\footnotesize\,$\pm$\,0.20} & 8.56{\footnotesize\,$\pm$\,0.23} & 8.90{\footnotesize\,$\pm$\,0.24} \\
\bottomrule
\end{tabular}
\end{table}

\end{document}